%% file: main.tex
\documentclass{article}
\usepackage[margin=1in]{geometry}
\usepackage{amssymb}
\usepackage{amsmath}
\usepackage{dsfont}
\usepackage{xcolor}
\usepackage{tikz}
\usepackage{booktabs}
\usepackage{float}
\usepackage[table]{xcolor}

\usepackage{titlesec}
\titleformat*{\section}{\large\bfseries}
\titleformat*{\subsection}{\normalsize\bfseries}

\usepackage{amsthm}
\usepackage[hidelinks]{hyperref}
\usepackage[nameinlink]{cleveref}

\usepackage[
    backend=biber,
    style=numeric,
    sorting=nyt
]{biblatex}

\newtheoremstyle{ass}
  {\topsep}
  {\topsep}
  {\normalfont}
  {0pt}
  {}
  { }
  { }
  {\thmnumber{(A#2)}\textit{\thmnote{ #3.}}}

\theoremstyle{ass}
\newtheorem{ass}{Assumption}

\crefname{ass}{assumption}{assumptions}
\Crefname{ass}{Assumption}{Assumptions}
\creflabelformat{ass}{#2(A#1)#3}

\theoremstyle{plain}
\newtheorem{thm}{Theorem}[section]

\newtheorem{lem}{Lemma}[section]

\theoremstyle{remark}
\newtheorem{rmk}{Remark}[section]
\newtheorem*{mnot}{Notation}

\theoremstyle{definition}

\theoremstyle{remark}

\theoremstyle{remark}

\makeatletter
\newcommand{\mytag}[2]{%
  \text{#1}%
  \@bsphack
  \begingroup
    \@onelevel@sanitize\@currentlabelname
    \edef\@currentlabelname{%
      \expandafter\strip@period\@currentlabelname\relax.\relax\@@@%
    }%
    \protected@write\@auxout{}{%
      \string\newlabel{#2}{%
        {#1}%
        {\thepage}%
        {\@currentlabelname}%
        {\@currentHref}{}%
      }%
    }%
  \endgroup
  \@esphack
}
\makeatother

\newcommand{\indep}{\perp\!\!\!\!\perp} 
\newcommand{\E}{\mathbb{E}}
\renewcommand{\P}{\mathbb{P}}
\newcommand{\R}{\mathbb{R}}
\newcommand{\Pn}{\mathbb{P}_n}
\newcommand{\Qn}{\mathbb{Q}_n}
\newcommand{\Y}{\mathbf{Y}}
\newcommand{\y}{\mathbf{y}}

\newcommand{\Var}{\operatorname{Var}}

\newcommand{\ATT}[2]{\operatorname{ATT}(#1,#2)}
\newcommand{\ATTny}[1]{\psi^{ny}_{t,g,\delta}{#1}}
\newcommand{\ATTnev}[1]{\psi^{nev}_{t,g,\delta}{#1}}
\newcommand{\ATTastny}[1]{\psi^{\ast,ny}_{t,g,\delta}{#1}}
\newcommand{\ATTastnev}[1]{\psi^{\ast, nev}_{t,g,\delta}{#1}}
\newcommand{\ATTastnyhat}{\widehat{\psi}^{\ast, ny}_{t,g,\delta}}
\newcommand{\ATTastnevhat}{\widehat{\psi}^{\ast, nev}_{t,g,\delta}}
\newcommand{\ATTnyhat}{\widehat{\psi}^{ny}_{t,g,\delta}}
\newcommand{\ATTnevhat}{\widehat{\psi}^{nev}_{t,g,\delta}}
\newcommand{\F}[1]{\mathcal{F}_{#1}(Z)}
\newcommand{\Fz}[1]{\mathcal{F}_{#1}(z)}
\newcommand{\U}[1]{\mathcal{U}_{#1}(Z)}
\newcommand{\Uz}[1]{\mathcal{U}_{#1}(z)}
\newcommand{\Fr}{\mathcal{F}_r}
\newcommand{\Ur}{\mathcal{U}_r}
\newcommand{\comp}{\mathsf{c}}
\newcommand{\C}{\mathcal{C}}

\newcommand{\Ytgdelta}{Y_t-Y_{g-\delta-1}}

\newcommand{\Kr}[2]{\varpi\left({#1},\F{#1}#2\right)}
\newcommand{\Krhat}[1]{\widehat{\varpi}\left({#1},\F{#1}\right)}
\newcommand{\Krz}[1]{\varpi\left(#1,\Fz{#1}\right)}
\newcommand{\deriv}{\frac{\partial}{\partial\varepsilon}}
\newcommand{\IFastny}[2]{\varphi^{*,ny}_{t,g,\delta}(Z;#1,#2)}
\newcommand{\IFastnev}[2]{\varphi^{*,nev}_{t,g,\delta}(Z;#1,#2)}

\newcommand{\IFcheckastnev}[1]{\check{\varphi}^{*,nev}_{t,g,\delta}(Z;#1)}
\newcommand{\IFcheckastny}[1]{\check{\varphi}^{*,ny}_{t,g,\delta}(Z;#1)}
\newcommand{\IFny}[2]{\varphi^{ny}_{t,g,\delta}\left(\C,\F{\C};#1,#2\right)}
\newcommand{\IFnev}[2]{\varphi^{nev}_{t,g,\delta}\left(\C,\F{\C};#1,#2\right)}
\newcommand{\seqregrD}[3]{\widehat{\mathbf{Q}}^{D}_{#1,#2}\left[#3\right]\left(\mathcal{F}_{#1}\right)}
\newcommand{\seqregD}[2]{\widehat{\mathbf{Q}}^{D}_{#1}\left[#2\right]\left(\mathcal{F}_{2}\right)}
\newcommand{\seqregr}[3]{\widehat{\mathbf{Q}}_{#1,#2}\left[#3\right]\left(\mathcal{F}_{#1}\right)}

\newcommand{\barG}{\overline{\mathcal{G}}^e_\delta}
\newcommand{\A}{\sum_{h\in\barG}G_h}
\newcommand{\betaast}[1]{\beta^\ast_{e,g}#1}
\newcommand{\betaobs}[1]{\beta_{e,g}#1}
\newcommand{\betahat}{\widehat{\beta}_{e,g}}
\newcommand{\ATTi}{\psi^{\ast,i}_{g+e,g,\delta}}
\newcommand{\ATTihat}{\widehat{\psi}^{\ast,i}_{g+e,g,\delta}}
\newcommand{\ATTiobs}{\psi_{g+e,g,\delta}^{i}}
\newcommand{\ATTiobshat}{\widehat{\psi}_{g+e,g,\delta}^i}
\newcommand{\Q}{\mathbb{Q}}

\newcommand{\IFobsbeta}[1]{\Phi_{e,g}\left(\C,\F{\C};\Q,#1\right)}
\newcommand{\IFdaggerobsbeta}[2]{\Phi^\dagger_{e,g}\left(\C,\F{\C};#1,#2\right)}
\newcommand{\IFdaggerobs}[2]{\varphi^\dagger\left(\C,\F{\C};#1,#2\right)}

\usepackage[english]{babel}
\usepackage{datetime2}

\DTMnewdatestyle{monthyear}{%
}

\title{Semiparametrically Efficient Difference-in-Differences Estimation with Multiple Time Points under Right 
Censoring}
\author{Emilie Wessel, Frank Eriksson \& Helene Charlotte Wiese Rytgaard}
\date{\today}

\begin{document}
\DTMsetdatestyle{monthyear}

\maketitle

\begin{abstract}
In this article, we provide Difference-in-Differences (DiD) methods that accommodate right-censoring under sequential missingness at random. We provide identification, efficient influence functions, and estimators under a nonparametric model, enabling valid inference.
This contribution is important because DiD is a widely used causal inference design for evaluating policy interventions, and recent advances -- most notably by Callaway and Sant’Anna (2021) -- extend the classical two-period DiD to settings with multiple time periods and staggered treatment adoption, targeting group-time average treatment effects and aggregations to summarize or highlight treatment effect heterogeneity. In applied work, the choice of time scale is central: we clarify how the interpretation of aggregated estimands depends on the chosen time scale, highlighting that both identification assumptions and target parameters are inherently time-scale dependent. In many applications, scientifically appropriate time scales imply unequal follow-up lengths across units and thus induce right-censoring. By addressing right-censoring within the DiD framework, our methods allow researchers to choose time scales that better align with their scientific questions and underlying confounding structure.
\end{abstract}

\section{Introduction}
In a recent study, we set out to examine the individual and societal costs of divorce among families in Denmark. Assessing such costs is a multi-step process, which faces the main challenge that it is not random who divorces \cite{Heinesen2019}. As in many observational settings, identifying the causal effect of divorce requires a credible counterfactual: what would the outcomes of individuals who divorce have been had they remained married? Yet, the counterfactual to a divorce is not easily defined, since divorce is not an isolated event, but rather the culmination of a sequence of events affecting both the state of the relationship and future health and economical outcomes. Consequently, we cannot draw causal conclusions by observing simple before-and-after changes in outcomes, as other factors than the act of divorce itself may influence the outcome over time.

Recent advances in the Difference-in-Differences (DiD) literature provide a natural framework for addressing precisely this type of problem. A growing field of work has considered DiD designs with staggered treatment adoption and heterogeneous treatment effects, offering alternatives to parameters associated with the standard TWFE linear regression, which can be difficult to interpret in such settings (\cite{CallawaySantAnna2021}, \cite{SantAnnaZhao2020}, \cite{AtheyImbens2022}, \cite{SunAbraham2021}, \cite{Chaisemartin2020}, \cite{GoodmanBacon2021}, \cite{Imai2023}, \cite{Borusyak2024}). These contributions suggest estimators with transparent causal interpretations and well-defined target parameters.
In particular, Callaway and Sant’Anna \cite{CallawaySantAnna2021} separate the task of identification, aggregation and estimation through the introduction of the \textit{group-time average treatment effects} -- the average treatment effects of the treated comparing the average of the outcome that one would have observed at time $t$ had one been treated first time at time $g$, to that of the outcome one would have observed at time $t$ had one never been divorced -- by comparing outcomes for individuals who divorce at time $g$ with those who are never divorced or have not yet been divorced. In our divorce application, this framework allows us to construct a theoretically appealing counterfactual by extending the trajectory individuals were following prior to divorce and comparing it with the evolution of outcomes among observationally comparable control units.

The framework of Callaway and Sant’Anna \cite{CallawaySantAnna2021} builds upon the semiparametric DiD methods initiated by Abadie \cite{Abadie2005}. While Abadie considered the canonical two-period DiD setting, Callaway and Sant'Anna extend semiparametric identification and estimation strategies to settings with multiple periods and variation in treatment timing, allowing for identification under conditional parallel trends assumptions based on either never-treated or not-yet-treated units. These methods enable estimation using outcome regression, inverse probability weighting, or doubly robust approaches, and have become widely used in applied empirical work.

Despite this methodological progress, these methods suffer from a critical limitation: existing DiD methods do not accommodate right-censored outcomes. This limitation is notable because censoring is present in longitudinal data, where individuals are often observed for different lengths of time. While recent DiD literature has made substantial progress in developing doubly robust and semiparametrically efficient estimation for various complex settings, few manage to address the challenge of data that are missing at random. Roth et al. \cite{Roth2023}, for example, provide a comprehensive overview of the modern DiD literature, yet issues related to missing-at-random and censoring are barely mentioned. A few notable exceptions exist. Botosaru and Gutierrez \cite{Botosaru2018} provide point identification of the average treatment effect of the treated (ATT) in a setting with repeated cross-sectional data where treatment is only observed in one period, either before or after the implementation of a program, while \cite{Kennedy2025} develop semiparametrically efficient estimators for a two-period DiD design, in which either or both of the pre- or post-treatment outcomes may be missing at random. To our best knowledge, no existing approach simultaneously accommodates multiple time periods, staggered treatment adoption, and right-censoring.
Our work fills this gap by combining insights from the modern DiD literature with the semiparametric missing-data literature (\cite{Laan2003}, \cite{Robins1994}, \cite{Robins1995}, \cite{Bang2005}, \cite{Seaman2013}). Specifically, we develop identification and estimation strategies for DiD settings with staggered treatment adoption and right-censoring arising from unequal follow-up lengths. Such censoring naturally emerges when researchers choose scientifically meaningful time scales, such as duration of marriage, rather than calendar time. In this setting, both outcomes and treatment status may be missing at random.

This challenge is not unique to our motivating application, but arises broadly in empirical work in health economics, labor economics, and demographic research. Existing approaches typically force researchers to either discard censored observations, set a fixed follow-up time to avoid censoring or to adopt a time scale—often calendar time—that avoids censoring by construction. All three strategies are problematic: dropping censored units can introduce selection bias and reduce efficiency, and changing the follow-up time discards valuable information, while several potential issues may arise from choosing an inappropriate time scale. 
More fundamentally, the choice of time scale can directly affect both identification and interpretation in DiD designs.

First of all, many of the assumptions that are required, e.g., identification assumptions, depend heavily on the choice of time scale. For example, if the assumption that no one is treated in the first time period is satisfied with one choice of time scale, it is not likely to be justifiable on another time scale as well. Moreover, the parallel trends assumptions, which require that, in the absence of treatment, the average potential outcomes for treatment group $g$ and control groups would have followed parallel trends over time, also rely heavily on the choice of time scale, and thus, researchers should be able to choose the time scale for which they believe parallel trends to be most appropriate. For our application, we found it more justifiable to expect parallel trends over time of marriage, that is, in the absence of divorce, the average outcomes of those divorced say 10 years into marriage and those who never divorced or were not yet divorced would have followed parallel trends. This contrasts to assuming that the average outcomes for those divorced in calendar year 2016 and the control group (never divorced or not yet divorced) would have followed parallel trends over calendar time in the absence of divorce. Second, and importantly, the choice of time scale also affects the interpretation of the control group. The group time average treatment effects compare post- and pre-treatment differences for group treated at time $g$ and the control group, which under one version of parallel trends, are the “not-yet-treated”; depending on the choice of time scale we could have a scenario, where this group used for control includes individuals who are not even eligible for treatment at the time point, thus incomparable to the treated individuals and not well-suited as controls. In our application, the control group would thus include individuals not even married and therefore not at risk of being divorced. Whether this is problematic depends on the application, but it clearly affects the interpretation of the target parameter when treated and control units differ systematically in treatment eligibility.

Our paper makes three contributions to the DiD literature. First, we develop methods that accommodate right-censored outcomes within multi-period DiD designs. Second, we discuss the importance of the choice of time scale and clarify how the interpretation of aggregated treatment effect estimands depends fundamentally on the chosen time scale. Third, we suggest a version of the conditional parallel trends assumption for “not-yet-treated” units (a natural extension of the proposal of \cite{MarcusSantAnna2021}) that does not impose restrictions on observed pre-treatment trends and derive the corresponding efficient influence functions in a fully nonparametric model.

Our primary methodological contribution is the introduction of a DiD framework that properly accounts for right-censoring. We are not aware of any existing method that accommodates censoring for DiD with multiple time points and staggered treatment adoption. The central challenge is that scientifically meaningful time scales often generate right-censoring, yet existing DiD methods do not accommodate censoring in settings with staggered treatment adoption. As a result, researchers are frequently forced to choose between a meaningful time scale and a feasible estimation strategy.
We address this limitation by formulating identification and estimation under sequential missingness at random -- that is, right-censoring that occurs independently of the future given the past -- allowing valid inference without the need to artificially truncate follow-up, discard censored observations or choose time scales only for the sake of avoiding censoring. Crucially, this methodological advancement allows researchers to more freely choose the time scale that best aligns with their scientific question and underlying confounding structure, rather than being constrained to default choices such as calendar time. Extensive literature on time-to-event analysis emphasizes that the choice of time scale can have major implications: using an inappropriate scale can induce bias, distort the estimand, and compromise interpretability. A common recommendation is to choose the time scale that has the strongest confounding effect for the outcome of interest \cite{Cheung2025}. We propose estimators for the nuisance parameters using sequential regression methods in order to construct estimators that use all of the available observed data while not relying on the estimation of the survival censoring function.

We contribute with a discussion of time scales and the interpretation of aggregated estimands. When estimating the group-time average treatment effects, it is natural to wish to aggregate and summarize them into an overall treatment effect. Callaway and Sant'Anna \cite{CallawaySantAnna2021} propose various aggregated estimands that can be used to highlight treatment effect heterogeneity as well as summarizing the overall treatment effects across groups. We focus on the exposure aggregated estimands, defined as the average effects of participating in the treatment $e$ time periods after the treatment was adopted across all groups that are observed to have participated in the treatment for exactly $e$ time periods. We found the interpretation of these aggregated estimands questionable in many applications; even though the aggregated estimand does not depend directly on the choice of time scale, the group-time average treatment effects as well as the identification assumptions such as parallel trends certainly do. 

Beyond the issue of censoring, identification often relies on the assumption of parallel trends based on the “not-yet-treated” group when few or no never-treated units are available. However, this assumption will often impose restrictions on observed pre-treatment trends across groups: This is the case with the suggestion of \cite{CallawaySantAnna2021}, as is discussed in their work. In fact, as a result, the influence function may not be efficient. In particular, assumptions which put restrictions on the observed data should be used to gain efficiency, however, deriving the efficient influence function under such restrictive models is a non-trivial task.
We suggest an irrefutable parallel trends assumption for the not yet treated, suitable for settings with few or no “never-treated”. We focus on imposing only nonrestrictive assumptions and derive the efficient influence functions within the nonparametric model. This leads to the suggestion of a natural extension of Assumption 8 from Marcus and Sant'Anna \cite{MarcusSantAnna2021}, allowing for a version of conditional parallel trends with anticipation, and we prove that this assumption does not impose restrictions on the pre-treatment periods. Within this framework, we provide identification and estimation of the target parameter using either the “never-treated” or “not-yet-treated” groups, and we derive the corresponding efficient influence function. While this irrefutable parallel trends assumption is broadly useful in settings where information on never-treated units is limited, it is particularly relevant in the presence of censoring -- where such units are often insufficiently observed.

We illustrate the proposed methods through a simulation study and apply them to our motivating application study examining the individual and societal costs of divorce among families in Denmark.

\section{Identification}\label{sec:identification}
In this section, we present the setup, identification assumptions, and prove identification of the group-time average treatment effect parameter with and without right-censoring. We first consider the setup without censoring and introduce censoring later.
\subsection{Setup}
This section and the following two sections follow the definitions and notations of Callaway and Sant'Anna \cite{CallawaySantAnna2021} with the distinction of the never-treated indicator, which we have decided to denote $B$ instead of $C$, to avoid confusion later on when we will introduce censoring. 
We consider the full data, $Z=(X,D_1,Y_1,\dots,D_\tau,Y_\tau)$, with $\tau$ time periods, $t\in\{1,\dots,\tau\}$, where $X$ denotes baseline covariates, $D$ denotes a binary treatment indicator, and $Y$ denotes the outcome for each time period. We assume that the full sample $\{Z_i\}_{i=1}^n$ is distributed according to some unknown probability distribution, $\P$, which is assumed to belong to some statistical model, $\mathcal{P}$. We will use the notation $\E_P$ for an expectation taken with respect to an arbitrary distribution $P\in\mathcal{P}$. We will often omit the subscripts when the distribution is clear from the context, or when the expectation is taken with respect to the true distribution $\P$.

We consider a research design with staggered treatment adoption, that is, units adopt treatment at different times. We will impose a standard random sampling assumption.

\begin{ass}[Random sampling]\label{ass:random}
    $\{Z_i\}_{i=1}^n=\{Y_{i,1},\dots,Y_{i,\tau},X_i,D_{i,1},\dots,D_{i,\tau}\}_{i=1}^n$ is independent and identically distributed.
\end{ass}

We will assume that no one is treated at time $t=1$, and that once a unit is treated, they will remain treated in the next period.
\begin{ass}[Irreversibly of treatment]\label{ass:irreversibility} $D_1 =0$ a.s., and $D_{t-1}=1$ implies $D_{t}=1$ a.s., for all $t\in\{2,\dots,\tau\}.$
\end{ass}
    

We define $G$ to be the time period where a unit is first treated, $G_g$ to a binary indicator of whether a unit is first treated in time period $g$, and $B$ a binary indicator of whether a unit is never treated (in the $\tau$ time periods). More formally, we define
\begin{alignat*}{2}
    G&=\inf\{t\in\{2,\dots,\tau\}\mid D_t = 1\}&&\text{(time of treatment)}\\
    G_g &= \mathds{1}(G=g) = (1-D_{g-1})D_g\hspace{10mm}&&\text{(first treated at time }g)\\
    B &= \mathds{1}(G=\infty) = 1-D_\tau.&&\text{(never treated)}
\end{alignat*}
Following Rubin and Heckman (\cite{Rubin1974}, \cite{Heckman1990}), the target effect parameter will be defined in terms of potential outcomes.
We define potential outcomes, $Y_t(g)$ for $g\in\{2,\dots,\tau\}$ and $Y_t(0)$, as the outcome one would have observed at time $t$ had one been treated first at time $g$, and the outcome one would have observed had one never been treated, respectively. The following assumption relates the observed and potential outcomes.
\begin{ass}[Consistency] \label{ass:consistency} A unit's potential outcome under their observed exposure history is the outcome they would actually be observed to have, i.e.,
    \begin{align}
    Y_t=Y_t(0)+\sum_{g=2}^\tau(Y_t(g)-Y_t(0))G_g\label{potentialoutcome}
\end{align}
\end{ass}
\subsection{The Group-Time Average Treatment Effect Parameter}
The target parameter we wish to identify and estimate is the \textit{group-time average treated effect of the treated}, that is, the average treatment effect for group $g$ at time $t$, comparing the outcome one would have observed at time $t$ had one been first time treated at time $g$ to the outcome one would have observed at time $t$ had one remained untreated throughout the study. This is defined by
\begin{align}
    \ATT{t}{g}=\E\left[Y_{t}(g)-Y_{t}(0) \mid G_{g}=1\right].\label{ATT}
\end{align}
This target parameter answers the question: Within the subpopulation that were first time treated at $g$, what is the average treatment effect at time $t$?

\subsection{Identifying Assumptions}
In this subsection, we present identifying assumptions for the group-time average treatment effect to be nonparametrically point-identified assuming we have access to the full data. We present and discuss the assumption of limited treatment anticipation and different versions of the parallel trends assumption which allow us to identify $\E\left[Y_{t}(0) \mid X, G_{g}=1\right]$ for time points $g-\delta \leq t$, before the last treated group effectively starts treatment. 

Let $\text{support}(G)=\{g:\Pr(G=g)>0\}$ and define $\bar g=\max\{\text{support}(G)\}$ to be the maximum of the support of the treatment variable, $G$. We then let $\mathcal{G}=\text{support}(G)\setminus\{\bar g\}$ be the support of $G$ excluding $\bar g$. When a never-treated group is available, $\mathcal{G}$ will exclude only this group, whereas when there are no never-treated units, $\mathcal{G}$ excludes the latest-treated group since there is no valid untreated comparison group. With this notation, we can identity the group-time average treatment effects up to time points $t\leq \tau - \delta$ whenever there is a never-treated group, and $t<\bar g - \delta$ when there is not.

We impose the assumption of limited anticipation, which allows for some anticipation of being treated, e.g., in the case where units themselves ``choose'' their treatment status, as long as we have some upper limit of the anticipation period. This assumption might be relevant for our application, as divorce is to some extent self-chosen and not something that happens overnight, thus, you may imagine some anticipation effect before the actual divorce date.
\begin{ass}[Limited treatment anticipation]\label{ass:anticipation}
There exists a known parameter, $\delta \geq 0$, the anticipation parameter, such that
$$
\E\left[Y_{t}(g) \mid X, G_{g}=1\right]=\E\left[Y_{t}(0) \mid X, G_{g}=1\right] \text { a.s. }\forall t<g-\delta. $$
\end{ass}
\begin{rmk}\label{rmk:anticipation}
Note that the assumption of limited treatment anticipation, \labelcref{ass:anticipation}, implies that $\operatorname{ATT}(t, g)=0$ whenever $t<g-\delta$. We also note that by \cref{ass:consistency}, $\E\left[Y_{t} \mid X, G_{g}=1\right]=\E\left[Y_{t}(g) \mid X, G_{g}=1\right]$, hence this assumption allows us to identify $\E\left[Y_{t}(0) \mid X, G_{g}=1\right]$ whenever $t<g-\delta$.
\end{rmk}
When there are never-treated units available, it is possible to rely on conditional parallel trends based on the ``never-treated group'', stated as follows. Let $\Delta Y_t(0)=Y_t(0)-Y_{t-1}(0)$.
\begin{ass}[Conditional parallel trends based on the ``never-treated group'']\label{ass:nev}
    Let $\delta>0$ be the known anticipation parameter from before. For all $g,t\in\{2,\dots,\tau\}$ such that $g-\delta\leq t\leq \tau-\delta$,
$$
\E\left[\Delta Y_t(0)\mid X, G_{g}=1\right]=\E\left[\Delta Y_t(0) \mid X, B=1\right] \text { a.s.}
$$
\end{ass} 
\begin{rmk} In \cref{ass:nev}, we require $t\leq\tau-\delta$ to ensure access to untreated potential outcomes for the never-treated group ($G=\infty$), which we conceptualize as being (potentially) treated at time $\tau+1$. 
By \cref{ass:consistency,ass:anticipation}, the untreated potential outcomes for group $G=\tau+1$ are observed exactly for $t\leq\tau-\delta$. This restriction reflects the need for a $\delta$-period ``grace window'', since treatment effects may arise up to $\delta$ periods prior to treatment initiation.
\end{rmk}
    
When there are no never-treated units, Callaway and Sant'Anna \cite{CallawaySantAnna2021} suggest the following conditional parallel trends assumption based on a ``not-yet-treated'' group.
\begin{ass}[Callaway and Sant'Anna's conditional parallel trends based on the ``not-yet-treated'']\label{ass:CSny}
    $\forall g \in \mathcal{G}, s, t \in\{2, \ldots, \tau\}$ s.t. $g-\delta\leq t\leq s<\bar{g}-\delta$,
\begin{align}
    \E\left[\Delta Y_t(0)\mid X, G_{g}=1\right]=\E\left[\Delta Y_t(0)\mid X, D_{s+\delta}=0\right] \text { a.s. }\label{eq:CSny}
\end{align}
\end{ass}
Although Callaway and Sant'Anna \cite{CallawaySantAnna2021} in particular recommend this assumption when there are no never-treated units, it is not restricted to this case. This is in contrast to \cref{ass:nev} which is only applicable when a never-treated group is available.
The assumption of parallel trends based on the not-yet-treated is based on a larger group of individuals compared to the assumption of parallel trends based on the never-treated, hence applying this assumption we will use more of the available data. This is also the case for the following extension of Assumption 8 of Marcus and Sant'Anna \cite{MarcusSantAnna2021} to conditional parallel trends with anticipation.
\begin{ass}[Conditional parallel trends based on the ``not-yet-treated group'']\label{ass:ny}
$\forall g \in \mathcal{G}, t \in\{2, \ldots, \tau\}$ s.t. $g-\delta\leq t < \bar{g}-\delta$,
\begin{align}
    \E\left[\Delta Y_t(0) \mid X, G_{g}=1\right]=\E\left[\Delta Y_t(0) \mid X, D_{t+\delta}=0\right] \text { a.s. }\label{eq:ny}
\end{align}
\end{ass}
Whereas \cref{ass:CSny} is the assumption of conditional parallel trends based on the not-yet-treated by time $s$ for all $s\geq t+\delta$, \cref{ass:ny} is based on the not-yet-treated by time $t+\delta$. 

\begin{rmk}\label{rmk:restricted_pretrends}
Although \cref{ass:CSny,ass:ny} appear similar at first glance, there are several important differences. Intuitively, it is difficult to justify \cref{ass:ny} without also accepting \cref{ass:CSny}, and because \cref{ass:CSny} has the advantage of exploiting more data compared to \cref{ass:ny}, this assumption may seem favorable. However, as pointed out and illustrated with an example in Marcus and Sant'Anna \cite{MarcusSantAnna2021}, \cref{ass:CSny} restricts the observed trends prior to treatment anticipation. Consequently, \cref{ass:CSny} has testable implications, whereas \cref{ass:ny} does not. This distinction in restriction on observable data is easy to see: The key observation is that \cref{ass:CSny} equates the same unobservable object to multiple observable quantities, while \cref{ass:ny} equates unobservable objects to only one observable one. The right-hand-side of \labelcref{eq:CSny,eq:ny}, respectively, is observable as
$$\E\left[\Delta Y_t(0)\mid X, D_s=0\right]=\E\left[\Delta Y_t\mid X, D_s=0\right],$$
for any $s\geq t+\delta$ by the consistency \cref{ass:consistency} (See the proof of \Cref{thm:identification:censoring} in the Appendix for the full argument). Under \cref{ass:CSny},
\begin{align}
    &\E\left[\Delta Y_t(0)\mid X, G_2=1\right]=\cdots=\E\left[\Delta Y_t(0)\mid X, G_t=1\right]\label{eq:LHS_CSny}\\=\hspace{1mm}&\E\left[\Delta Y_t\mid X, D_{t+\delta}=0\right]=\cdots=\E\left[\Delta Y_t\mid X, D_{\bar g - 1}=0\right].\label{eq:RHS_CSny}
\end{align}
The quantities \eqref{eq:LHS_CSny} involve untreated potential outcomes of the treated units, which are never observed.
However, the quantities \eqref{eq:RHS_CSny} are observable, and thus \Cref{ass:CSny} requires these observable quantities to coincide, thereby imposing restrictions on the observed distribution. In contrast, under \cref{ass:ny}, 
\begin{align}
    &\E\left[\Delta Y_t(0)\mid X, G_2=1\right]=\cdots=\E\left[\Delta Y_t(0)\mid X, G_t=1\right]\label{eq:LHS_ny}\\=\hspace{1mm}&\E\left[\Delta Y_t\mid X, D_{t+\delta}=0\right].\label{eq:RHS_ny}
\end{align}
Since each unobservable quantity $\E[\Delta Y_t(0)\mid X,G_g=1]$ corresponds to a different subpopulation and is never observed, these can be assigned independently to match the same observable quantity $\E[\Delta Y_t\mid X,D_{t+\delta}=0]$, without imposing restrictions on the observable distribution. 

From a semiparametric perspective, this distinction is consequential. Because \cref{ass:CSny} restricts the observable distribution, those restrictions can be exploited to improve efficiency. On the other hand, \cref{ass:ny} leaves the observable distribution unrestricted, which substantially simplifies the derivation of the efficient influence function.
\end{rmk}


\begin{rmk}
    The parallel trends assumptions are in fact time scale dependent. The assumption states that: In the absence of treatment, the average outcomes for treatment group $g$ and control groups (never-treated or not-yet-treated by time $t+\delta$) would have followed parallel trends \textit{over time}. There is a fundamental difference between assuming that, in the absence of divorce, the average outcomes of divorce group $g$ and the control groups would have followed parallel trends over calendar time versus assuming that they would have followed parallel trends over time since marriage.
\end{rmk}

\subsection{Sequential Missingness at Random}
In this section, we will introduce censoring and consider observed right-censored data. The section is inspired by \cite{Tsiatis2006} and to some extent, follows the notation. 

We consider the observed data $Z^O=\left(X, C_{1}, C_{1} D_{1}, C_{1} Y_{1}, \ldots, C_{\tau}, C_{\tau} D_{\tau}, C_{\tau} Y_{\tau}\right)$, where for each time point $r=1,\dots,\tau$, $C_r$ is a binary variable that indicates whether a unit is not-yet-censored by time $r$ or not ($C_r=1$ if not-yet-censored, $C_r=0$ if censored). We assume that no one is censored in the first time period and that the coarsening is monotone. 
\begin{ass}[Monotone coarsening]\label{ass:monotonecensoring}
    $C_{1}=1$ a.s., and $C_{r}=0$ implies $C_{r+1}=0$ a.s., for all $r\in\{2,\dots,\tau\}$.
\end{ass}
Let $\mathcal{C}$ denote the coarsening variable, representing the (possibly infinite) time of censoring, $$\C=\begin{cases}
    \infty,&C_\tau=1\\
    \sum_{r=2}^\tau r\cdot C_{r-1}(1-C_{r}),&\text{otherwise}
\end{cases}.$$
Thus, censoring occurs at time $r$ whenever $(\mathcal{C}=r)=(C_{r-1}\left(1-C_{r}\right)=1)$, which corresponds to observing
$$
\F{r}=\left(X, D_{1}, Y_{1}, \ldots, D_{r-1}, Y_{r-1}\right),
$$
where $Z=\left(X, D_{1}, Y_{1}, \ldots, D_{\tau}, Y_{\tau}\right)$ are the full data. We refer to the situation where the full data is observed as a complete case corresponding to $(\mathcal{C}=\infty)$. The observed data can also be written as $(\mathcal{C},\F{\mathcal{C}})$, and we will generally use this notation. We will also use the notation $\U{r}=Z\setminus\F{r}=\left(D_r,Y_r,\dots,D_\tau,Y_\tau\right)$ to denote the unobserved part of the data when $\C=r$. Finally, we let $Z^\comp=(Z,\C)$ denote the complete data, which includes both the full data and the censoring information. 

Let $\R$ denote the true unknown conditional distribution of $\C$ given $Z$, which is assumed to lie in some statistical model, $\mathcal{R}$, i.e., $\C\mid Z\sim\R\in\mathcal{R}$. Then the complete data $Z^\comp=(Z,\C)$ are distributed according to the product measure $\P\times\R\in\mathcal{P}\times\mathcal{R}$. Since the observed data are a known mapping of the complete data, the distribution of $(\C,\F{\C})$ is induced by the distribution of $(\C,Z)$, and we will write that
$$(\C,\F{\C})\sim\Q_{\P,\R}\in\mathcal{Q}=\{Q_{P,R}:P\in\mathcal{P},R\in\mathcal{R}\}.$$
\begin{mnot}
     We will often omit the subscripts and write $Q=Q_{P,R}$ for an arbitrary probability distribution in $\mathcal{Q}$ and $\Q=\Q_{\P,\R}$ for the truth which is assumed to belong to $\mathcal{Q}$, but we will consistently use $P$ to denote probability distributions of the full data, and $Q$ for that of the observed data. Moreover, we will use the notation $\E_{\P,\R}$ to denote expectations taken with respect to the true observed data distribution, and $\E_{P,R}$ for expectations taking with respect to an arbitrary $Q_{P,R}\in\mathcal{Q}$, although we will sometimes omit the subscript for simplicity. We are well aware of the unfortunate collision with the reals when using $\mathbb{R}$, however, we will rarely use this notation and the meaning will always be clear from context.
\end{mnot}

We will restrict the model $\mathcal{P}\times\mathcal{R}$ by requiring that censoring is independent of the future given the past, which is also referred to as sequential missingness at random. Thus, the tangent set for the complete data $(Z,\mathcal{C})$ is smaller than nonparametric, however, without further restrictions, the tangent set for the observed data $(\C,\F{\C})$ actually remains the nonparametric set \cite{vanderVaart2000}.
\begin{ass}[Independent censoring]\label{ass:indepcensoring}
    Assume $C_{r} \indep \left(Y_{r}, D_{r}, \ldots, Y_{\tau}, D_{\tau}\right) \mid C_{r-1}=1, \F{r}.$
\end{ass}
\begin{rmk}\label{rmk:indepcensoring} The assumption of independent censoring implies that
\begin{align*}
\Pr\left(C_{r}=0 \mid C_{r-1}=1, Z\right)&=\Pr\left(C_{r}=0 \mid C_{r-1}=1, \F{r}\right),
\end{align*}
equivalently,
\begin{align*}
    \Pr\left(\mathcal{C}=r \mid \mathcal{C} \geq r, Z\right) &= \Pr\left(\mathcal{C}=r \mid \mathcal{C} \geq r, \F{r}\right),
\end{align*}
where we note that $\mathds{1}(\mathcal{C}\geq r)=C_{r-1}$, i.e., this indicates that a unit is not yet censored by time $r-1$.
\end{rmk}
We let
$\lambda\left(r,\F{r}\right)=\Pr\left(\mathcal{C}=r \mid \mathcal{C} \geq r, Z\right)$ be the discrete censoring hazard function, which by \cref{ass:indepcensoring} depends on observed data alone. By \cref{ass:indepcensoring}, for all $k\geq r$, we have
\begin{align*}
\E\left[C_{r} \mid C_{r-1}=1,\F{k}\right] 
&=\E\left[C_{r} \mid C_{r-1}=1,\F{r}\right],
\end{align*}
and so the censoring survival function is
\begin{align}
 \Pr(\mathcal{C}>r \mid Z)=\E\left[C_{r} \mid Z\right]&=\prod_{i=2}^r \E\left[C_{i} \mid C_{i-1}=1, Z\right]=\prod_{i=2}^r \E\left[C_{i} \mid C_{i-1}=1, \F{r}\right]\notag\\&=\E\left[C_{r} \mid \F{r}\right]=\varpi(r,\F{r}),\label{eq:censoring_surv}
\end{align}
where we observe that this is a function of observed data only, i.e., the probability of censoring depends on the full data only as a function of the observed data.
\begin{mnot}
    In the above, $\varpi(r,\F{r})$ denotes the true censoring survival function, however, we will also use the notation $\varpi_R\left(r,\F{r}\right)=\E_R\left[C_r\mid \F{r}\right]$ to denote the censoring survival function with respect to an arbitrary distribution $R\in\mathcal{R}$. Similarly, we will write $\lambda_R(r,\F{r})$ when we wish to emphasize this dependence.
\end{mnot}
\subsection{Nonparametric Identification of the Group-Time Average Treatment Effects}
In this section, we show that the target parameter, \eqref{ATT}, is nonparametrically point-identified under \cref{ass:anticipation,ass:consistency,ass:irreversibility}, sequential missingness at random \labelcref{ass:indepcensoring} and either of the parallel trends assumptions, \cref{ass:nev,ass:ny}, respectively.

\begin{thm}\label{thm:identification:censoring} Let \cref{ass:anticipation,ass:consistency,ass:irreversibility,ass:indepcensoring} be satisfied. Let $g\in\mathcal{G}_\delta=\mathcal{G}\cap\{2+\delta,3+\delta,\dots,\tau\}$.
\begin{itemize}
    \item[(i)] Under \cref{ass:nev}, for all $g-\delta\leq t \leq \tau - \delta$, we have $\ATT{t}{g}=\ATTastnev{(P)}=\ATTnev{(Q_{P,R})}$, where
    \begin{align}
        \ATTastnev{(P)}=\E_P\big[Y_{t}-Y_{g-\delta-1}-m_{t, g, \delta}^{n e v}(X)\mid G_{g}=1\big],\label{estimand:nev}
    \end{align}
    with $m_{t, g, \delta}^{n e v}(X;P)=\E_P\left[Y_{t}-Y_{g-\delta-1} \mid X, B=1\right]$, and where
    \begin{align}
\ATTnev{(Q_{P,R})}=\frac{\E_{P,R}\left[\frac{C_mG_g\left(\Ytgdelta\right)}{\varpi_R(m,\F{m})}\right]}{\E_{P,R}\left[\frac{C_gG_g}{\varpi_R(g,\F{g})}\right]}-\E_{P,R}\left[\frac{\frac{C_gG_g}{\varpi_R(g,\F{g})}}{\E_{P,R}\left[\frac{C_gG_g}{\varpi_R(g,\F{g})}\right]}\frac{\E_{P,R}\left[\frac{C_\tau B\left(\Ytgdelta\right)}{\varpi_R(\tau,\F{\tau})}\mid X\right]}{\E_{P,R}\left[\frac{C_\tau B}{\varpi_R(\tau,\F{\tau})}\mid X\right]}\right],\label{estimandC:nev}
    \end{align}
    where $m=\max(t,g)$.
    \item[(ii)] Under \cref{ass:ny}, for all $g-\delta\leq t<\bar{g}-\delta$, we have $\ATT{t}{g}=\ATTastny{(P)}=\ATTny{(Q_{P,R})}$, where
    \begin{align}
        \ATTastny{(P)} =\E_P\big[Y_{t}-Y_{g-\delta-1}-\sum_{s=g-\delta}^tm_{s, \delta}^{n y}(X) \mid G_{g}=1\big],\label{estimand:ny}
    \end{align}
    with $m_{s, \delta}^{n y}(X;P)=\E_P\left[\Delta Y_s \mid X, D_{s+\delta}=0\right],$ and where
    \begin{align}
\ATTny{(Q_{P,R})}=\hspace{1mm}&\frac{\E_{P,R}\left[\frac{C_mG_g\left(\Ytgdelta\right)}{\varpi_R(m,\F{m})}\right]}{\E_{P,R}\left[\frac{C_gG_g}{\varpi_R(g,\F{g})}\right]}-\hspace{-2mm
}\sum_{s=g-\delta}^t\hspace{-1mm}\E_{P,R}\left[\frac{\frac{C_gG_g}{\varpi_R(g,\F{g})}\E_{P,R}\left[\frac{C_{s+\delta}(1-D_{s+\delta})\Delta Y_s}{\varpi_R(s+\delta,\F{s+\delta})}\mid X\right]}{\E_{P,R}\left[\frac{C_gG_g}{\varpi_R(g,\F{g})}\right]\E_{P,R}\left[\frac{C_{s+\delta}(1-D_{s+\delta})}{\varpi_R(s+\delta,\F{s+\delta})}\mid X\right]}\right]\hspace{-1mm}.\label{estimandC:ny}
    \end{align}
\end{itemize}
\end{thm}

\begin{mnot}
    The estimands are functionals of probability distributions $P\in\mathcal{P}$ or $Q_{P,R}\in\mathcal{Q}$, which we denote by $\psi^\ast(P)$ and $\psi(Q_{P,R})$, and we will use $\psi^\ast=\psi^\ast(\P)$ and $\psi=\psi(\Q)$ when evaluated at the truth.
\end{mnot}
\begin{rmk}
    Under \cref{ass:ny}, we are only able to identify $\operatorname{ATT}(t, g)$ for $t<\bar g - \delta$, that is, for the time periods before the last treated group anticipates treatment.
\end{rmk}
\begin{rmk}
\Cref{thm:identification:censoring} identifies the two estimands, $\ATTnev{}$, and $\ATTny{}$, under use of either one of the parallel trends assumptions, \cref{ass:nev,ass:ny}. The superscripts are used to denote if we are relying on parallel trends based on the \textit{nev}er-treated, or that based on the \textit{n}ot-\textit{y}et-treated. Moreover, we will use the asterisk symbol in the superscript to denote estimands (and later on influence functions) of the full data distribution.
\end{rmk}
\begin{rmk}\label{rmk:indepcensoring}
    The identifiability of the estimand using the observed data distribution relies on the observation that under the sequential missingness at random \cref{ass:indepcensoring} we have
    \begin{align*}
\E_P\left[f\left(\F{r+1}\right)\right]=\E_{P,R}\left[\frac{\mathds{1}\left(\C>r\right)f\left(\F{r+1}\right)}{R\left(\mathcal{C}>r\mid Z\right)}\right],
    \end{align*}
    for any function $f\left(\F{r+1}\right)$ depending only on data up to time $r$.
\end{rmk}

\section{Exposure-Aggregated Estimand}
\label{sec:agg}
Suppose we wish to highlight treatment effect heterogeneity with respect to exposure time, $e=t-g$ and examine how treatment effects vary with exposure time, or that we are interested in the treatment effect after a fixed exposure time. Following \cite{CallawaySantAnna2021}, we suggest summarizing the average treatment effect after $e$ periods of exposure across those who are observed to have been treated for $e$ time periods. We do so by aggregating the group-time treatment effects in the following way:
\begin{align}
    \operatorname{aggATT}\left(e\right)&=\E\Big[\ATT{G+e}{G}\mid G\in\overbrace{\mathcal{G}\cap\left\{2+\delta,\dots,\bar g - 1 - \delta - e\right\}}^{=:\barG}\Big]\notag\\&=\sum_{g\in\barG}\Pr(G=g\mid G\in \barG)\ATT{g+e}{g},\label{theta_estimand}
\end{align}
where we redefine $\bar g$ such that $\bar g = \tau + 1$, whenever there is a never-treated group. Under this definition, the set $\barG$ includes groups up to $e$ time periods prior to when the last group ``effectively'' (potentially) initiates treatment. Specifically, this corresponds to $\tau - 1 - \delta - e$ when the last group is treated at time $\tau$, and $\tau - \delta - e$ when there is a never-treated group, which we conceptualize as potentially receiving treatment at time $\tau + 1$.
The conditioning set, $G \in \barG$, is constructed to ensure that we average precisely over those groups for which $\ATT{g+e}{g}$ is identifiable, in accordance with \Cref{thm:identification:censoring}, as $g\in\barG$ implies $g\in\mathcal{G}_\delta$ and $g+e<\bar g -\delta$.
We observe that we may rewrite the probability weights,
\begin{align*}
    \Pr(G=g\mid G\in \barG)&=\Pr\bigg(G_g = 1\mid \sum_{h\in\barG}G_{h}=1\bigg)\\
    &=\E\bigg[G_g\mid \sum_{h\in\barG}G_{h}
    =1\bigg]=\frac{\E\left[G_g\A\right]}{\E\left[\A\right]},
\end{align*}
hence we obtain the following expression for the estimand.
\begin{align*}
    \operatorname{aggATT}\left(e\right)&=\E\Big[\ATT{G+e}{G}\mid G\in\barG\Big]\\&=\sum_{g\in\barG}\frac{\E\left[G_g\A\right]}{\E\left[\A\right]}\ATT{g+e}{g}\\&=\sum_{g\in\barG}\frac{\E\left[G_g\right]}{\sum_{h\in\barG}\E\left[G_h\right]}\ATT{g+e}{g},
\end{align*}
since for $g\in\barG$, we have $G_g\A=G_g$. We will in general assume that $2+\delta < \bar g$, otherwise, estimation is impossible. We observe that the estimand is well-defined for all $e\in\{-\delta,\dots,\bar g - 2(\delta +1) -1\}$, which ensures that $2 + \delta <\bar g - \delta - e$ so that $\barG$ is well-defined and non-empty. However, when $e=\bar g - 2(\delta +1) -1$, we have $\bar g - 1- \delta - e=2+\delta$, in which case $\operatorname{aggATT}(e)=\ATT{2+\delta+e}{2+\delta}$, i.e., the estimand just returns the group time treatment effect for group $2+\delta$ at time $2+\delta + e$, since this is the only group observed to have been treated for $e$ time periods. Thus, we will focus on $e\in\{-\delta,\dots,\bar g - 2(\delta +2)\}$ to ensure an actual aggregation.

This estimand, which we will refer to as the \textit{exposure-aggregated estimand} is also sometimes in the literature called the event study estimand.
The exposure-aggregated estimand is the average treatment effect after $e$ time periods across all units who were \textit{observed} to participate in treatment for $e$ periods.
This estimand can be interpreted as an answer to the question: \textit{What is the overall cumulative effect of treatment e periods after adoption among those who were treated?} To understand this interpretation, it can be helpful to observe that in settings with no group heterogeneity, that is, the treatment effect is homogenous across treatment groups, so that $\operatorname{ATT}(g+e,g)=\operatorname{ATT}(g'+e,g'),$ $\forall g\neq g'$,
we recover this treatment effect; otherwise, the estimand behaves as a weighted average of the group-time treatment effects. 

As noted in the introduction, the aggregated estimand itself does not directly depend on the choice of time scale. However, the identification assumptions and the interpretation of the group-time treatment effects being averaged do. In particular, group heterogeneity will depend on the chosen grouping mechanism. For example, there might not be heterogeneity when grouping divorce by calendar year, while there may be when grouping by the total length of marriage. This reflects the issue of time-scale confounding. The recommended practice is to select the time scale that induces the strongest confounding between treatment and outcome, and following this recommendation increases the likelihood of observing group heterogeneity.

\subsection{Identification}
We identify the exposure-aggregated estimand both in the absence and presence of right-censoring. Identification follows directly from \Cref{thm:identification:censoring}, which establishes that, for the group-time treatment effect parameter,
$$\ATT{g+e}{e}=\ATTi{(P)}=\ATTiobs(Q_{P,R}).$$
The aggregation weights,
$$\betaast{(P)}:=\E_P\left[G_g\mid \A=1\right]$$
are identified from the full data distribution, as they do not involve any potential outcomes and thus only depend on observable data. With right-censoring, identification follows from the assumption of sequential missingness at random \cref{ass:indepcensoring}.
Hence, the aggregated estimand is identified as follows.

\begin{thm}\label{thm:identification_agg_censoring}
    Let \cref{ass:irreversibility,ass:random,ass:anticipation,ass:indepcensoring} be satisfied. For all $g\in\barG=\mathcal{G}\cap\{2+\delta,\dots,\bar g - 1 - \delta -e\}$ and $e\in\{0,\dots,\bar g - 2(\delta +1)-1\}$, and $i\in\{nev,ny\}$,
     \begin{align}
\theta^{\ast,i}_e(P)=\operatorname{aggATT}(e)=\theta^{i}_e(Q_{P,R}),
\label{theta:nev_and_ny}
    \end{align}
    where 
    \begin{align*}
        \theta^{\ast,i}_e(P)&:=\sum_{g\in\barG}\betaast(P)\ATTi{(P)}\\
        \theta^{i}_e(Q_{P,R})&:=\sum_{g\in\barG}\betaobs(Q_{P,R})\ATTiobs(Q_{P,R}),
    \end{align*}
    and where
    \begin{align*}
        \betaobs(Q_{P,R}):=\E_{P,R}\left[\frac{C_{\tau - e}G_g}{\varpi_R\left(\tau-e,\F{\tau-e}\right)\E_{P,R}\left[\frac{C_{\tau - e}\A}{\varpi_R\left(\tau-e,\F{\tau-e}\right)}\right]}\right].
    \end{align*}
\end{thm}

\section{Estimation and Inference}
\subsection{The Observed Data Influence Function}\label{sec:EstwithCensoring}
We demonstrate how the framework of sequential missingsness at random, in particular, independent censoring, enables efficient estimation based on influence functions dependent on the observed data. 

We derive the efficient influence functions of the estimands \eqref{estimandC:nev} and \eqref{estimandC:ny} under the nonparametric model, which imposes no restrictions on the observed data distribution. Following \cite{Kennedy2020}, we calculate pathwise derivatives to obtain these functions. In the nonparametric setting, there exists at most one influence function -- namely, the efficient one. This makes deriving estimators under saturated models particularly appealing, as identifying the efficient influence function becomes a more straightforward task.

Let $\psi_t^*(P)$ denote an estimand defined on the full data, $Z$, which depends on the full data distribution, $P$, and a time point, $t$. We will assume that we are able to identify the estimand using observed data, i.e., there exists $\psi_t\colon\mathcal{Q}\rightarrow\mathbb{R}$ such that $\psi_t(Q_{P,R})=\psi_t^*(P)$. Under the saturated nonparametric model, the observed data efficient influence function of the estimand, $\psi_t^*(P)$, with full data efficient influence function, $\varphi_t^*(Z;P,\psi^*_t)$, is given by 
\begin{align}
    \varphi_t\left(\C,\F{\C}; Q_{P,R}, \psi_t\right)=\hspace{1mm}&\frac{\mathds{1}\left(\C=\infty\right)}{\varpi_R(\tau,\F{\tau})}\varphi_t^*(Z;P,\psi_t)\notag\\&+\sum_{r=2}^{\tau}\frac{\mathds{1}\left(\C=r\right)-\lambda\left(r,\F{r}\right)\mathds{1}\left(\C\geq r\right)}{\varpi_R(r,\F{r})}P_{\U{r}\mid \F{r}}\left[\varphi^*_t(Z;P,\psi_t)\right]
,\label{Tsiatis:obsIF}
\end{align}
where
\begin{align}
P_{\U{r}\mid\F{r}}\left[\varphi^*_t(Z;P^\prime,\psi_t)\right]&=\int\varphi^*_t(z;P^\prime,\psi_t)dP_{\U{r}\mid\F{r}}({\Uz{r}\mid\Fz{r}})=P\left[\varphi^*_t(Z;P^\prime,\psi_t)\mid \F{r}\right],\label{eq:P_UF}
\end{align}
i.e., this is the conditional expectation of $\varphi^*_t(Z;P^\prime,\psi_t)$ with respect to the distribution of $\U{r}\mid\F{r}$, the unobserved data given the observed data when $\C=r$. We will also write $P_{\Ur\mid\Fr}=P_{\U{r}\mid\F{r}}$ for short.

\begin{mnot}
    In accordance with the notation above, we will in general use the notation $\P\left[f(Z)\right]=\int f(z)d\P(z)$ to mean that we average over $Z$, but not any possible randomness in $f$ (or an estimator $\widehat f)$.
\end{mnot}

We will obtain the result \eqref{Tsiatis:obsIF} by deriving the pathwise derivative $\frac{\partial}{\partial\varepsilon}\psi_t(Q_\varepsilon)\big|_{\varepsilon=0}$ for a parametric submodel $\{Q_\varepsilon\}_{\varepsilon\in\mathbb{R}}$ with $Q_\varepsilon\big|_{\varepsilon=0}=\Q_{\P,\R}$.
\begin{rmk}
Although the full data influence function in \eqref{Tsiatis:obsIF} depends on $Z$, every occurrence of the full data appears together with an indicator of being observed. Consequently, the influence function depends only on the observed data. Nevertheless, the full data influence function in \eqref{Tsiatis:obsIF} still depends on the full data distribution $P$, as it typically involves nuisance functions defined in terms of the full data distribution. Of course, we do not have access to the full data distribution, therefore the nuisance function need be estimated using observed data only. The assumption of independent censoring \cref{ass:indepcensoring} ensures that all components of the full data influence function can be identified from the observed data distribution, in the same way that the estimand can be identified from $Q_{P,R}$. Similarly, the conditional expectation \eqref{eq:P_UF} depends on the distribution $P_{\U{r}\mid \F{r}}$, which is, in general, unknown and must be estimated using only the observed data. In \Cref{sec:Fr,sec:Qr} we return to the issue of estimating the conditional expectation of the full data influence function conditional on $\F{r}$, as well as the nuisance functions appearing in the full data influence function, using observed data only.
\end{rmk}

We define the generalized propensity scores,
\begin{align*}
    p_{g,s}(X)&=\E[G_g\mid X, \overbrace{G_g + (1-D_s)(1-G_g)=1}^{\text{first treated at }g\text{ or not-yet-treated at }s}]\\
    p_{g}(X)&=\E[G_g\mid X, \underbrace{G_g + B=1}_{\text{first treated at }g\text{ or never-treated}}].
\end{align*}
Here, $p_{g,s}(X)$ is the probability of being in group $g$, i.e., being first time treated at time $g$, conditional on baseline covariates, $X$, and on either being first treated at time $g$ or not-yet-treated by time $s$. Note that whenever $s\geq g$, we have $(1-D_s)(1-G_g)=1-D_s$, since $D_s=0$ implies $G_g=0$. Similarly, $p_{g}(X)$ is the probability of being in group $g$, conditional on baseline covariates and on either being first treated at time $g$ or never-treated, where we observe that we can define this in terms of the generalized propensity score of the not-yet-treated by time $\tau$, that is, $p_{g}(X)=p_{g,\tau}(X)$. 
We assume that a positive fraction of the population starts treatment at a given time point, $g\in\mathcal{G}$, and that for all $g$ and $t$, the generalized propensity score is bounded away from one.
\begin{ass}[Positivity on treatment and propensity score]\label{ass:positivity} For each $t\in\{2,\dots,\tau\}$, $g\in\mathcal{G}$, there exists some $\varepsilon>0$ such that $\E[G_g]>\varepsilon$ and $p_{g,t}(X)<1-\varepsilon$ a.s.
\end{ass}
We furthermore assume positivity on the censoring survival function.
\begin{ass}[Positivity on censoring probability]\label{ass:pos_censoring} For each $r\in\{2,\dots,\tau\}$, there exists some $\varepsilon>0$ such that $\Kr{r}{}>\varepsilon$ a.s.
\end{ass}

\begin{thm}\label{thm:EIFcensoring}
Let \cref{ass:positivity,ass:pos_censoring} be satisfied. Assume independent right-censoring, i.e., the sequential missing at random \cref{ass:indepcensoring}.
\begin{itemize}
    \item[(i)] Under the nonparametric model, the observed data efficient influence function of the estimand \eqref{estimand:nev} is
    \begin{align}
    \IFnev{Q_{P,R}}{\ATTnev{}} = 
    &\frac{C_\tau}{\varpi_R(\tau,\F{\tau})}\IFastnev{P}{\ATTnev{}}\notag\\
    &-\sum_{r=2}^{\tau}\frac{C_r-\left(1-\lambda(r,\F{r})\right)C_{r-1}}{\varpi_R(r,\F{r})}P\left[\IFastnev{P}{\ATTnev{}}\mid \F{r}\right],\label{EIFobs:nev}
    \end{align}
    where 
    \begin{align}
    \IFastnev{P}{\ATTastnev{}}=\frac{1}{\E_P\left[G_{g}\right]}\underbrace{\left(G_{g}-\omega_g^{n e v}(Z;P)\right)\left(\Ytgdelta-m_{t,g,\delta}^{n e v}(X;P)\right)}_{=:\IFcheckastnev{P}}-\frac{G_{g}}{\E_P\left[G_{g}\right]} \ATTastnev{},\label{EIFfull:nev}
        \end{align}
        with $\omega_g^{n e v}(Z;P)=\frac{p_{g}(X) B}{1-p_{g}(X)}$, is the full data influence function.
    \item[(ii)] Under the nonparametric model, the observed data efficient influence function of the estimand \eqref{estimand:ny} is
\begin{align}
    \IFny{Q_{P,R}}{\ATTny{}} = 
    &\frac{C_{t+\delta}}{\varpi_R(t+\delta,\F{t+\delta})}\IFastny{P}{\ATTny{}}\notag\\
    &-\sum_{r=2}^{t+\delta}\frac{C_r-\left(1-\lambda(r,\F{r})\right)C_{r-1}}{\varpi_R(r,\F{r})}P\left[\IFastny{P}{\ATTny{}}\mid \F{r}\right],\label{EIFobs:ny}
\end{align} where
\begin{align}
    \IFastny{P}{\ATTastny{}}=\frac{1}{\E_P\left[G_{g}\right]}\underbrace{\sum_{s=g-\delta}^t\left(G_g-\omega_{s,g,\delta}^{n y}(Z;P)\right)\left(\Delta Y_s- m_{s,\delta}^{n y}(X;P)\right)}_{=:\IFcheckastny{P}}-\frac{G_g}{\E_P\left[G_g\right]}\ATTastny{},\label{EIFfull:ny}
\end{align}
with
$\omega_{s,g,\delta}^{n y}(Z;P)=\frac{p_{g,s+\delta}(X)(1-D_{s+\delta})}{1-p_{g,s+\delta}(X)}$, is the full data influence function.
\end{itemize}
\end{thm}

\begin{rmk} In the influence functions above we use the notation, $m(X;P)$, and $\omega(Z;P)$ to emphasize that these nuisance functions depend on the full data distribution $P\in\mathcal{P}$ through the conditional means or generalized propensity scores, respectively. We will make this explicit whenever there is ground for confusion, however, we will often omit the $P$'s when it is clear from context, and we will write $m(X)=m(X;\P)$ and $\omega(Z)=\omega(Z;\P)$ when evaluated at the true $\P.$ The reader might notice that we present the influence functions in \Cref{thm:EIFcensoring} in a formulation that differs slightly from that of Callaway and Sant'Anna \cite{CallawaySantAnna2021}; this is done to simplify the remainder term calculations.
\end{rmk}
\begin{mnot}
    The functions $\IFcheckastnev{P}$ and
$\IFcheckastny{P}$ denote the corresponding uncentered and unweighted influence functions, introduced here for notational convenience.
\end{mnot}

Since the efficient influence functions of \Cref{thm:EIFcensoring} involve unknown nuisance functions, we suggest to substitute the unknown quantities of the observed data influence functions with consistent estimators and consider the estimators, $\ATTnevhat$, and $\ATTnyhat$, defined as the solutions, in $\ATTnev{}$, respectively, $\ATTny{}$, to the following estimating equations. The power hereof is that this suggestion ensures the asymptotic behavior provided that the consistent estimators have sufficiently fast convergence rates. The details are clarified in \Cref{sec:inference}.
\begin{align*}
&0=\Qn\left[\IFnev{\widehat\Q}{\ATTnev{}}\right]=\\
    &\Qn\Bigg[\frac{C_\tau}{\Krhat{\tau}{}}\IFastnev{\widehat\Q}{\ATTnev{}}-\sum_{r=2}^{\tau}\frac{C_r-\left(1-\widehat\lambda(r,\F{r})\right)C_{r-1}}{\Krhat{r}{}}\widehat\P\left[\IFastnev{\widehat\Q}{\ATTnev{}}\mid \F{r}\right]\Bigg],
\end{align*}
where
\begin{align*}
    \IFastnev{\widehat\Q}{\ATTnev{}}
    &=\frac{1}{\widehat\Q\left[G_g\right]}\left\{\check\varphi^{\ast,nev}_{t,g,\delta}(Z;\widehat\Q)-G_g\ATTnev{}\right\}
\end{align*} is the estimated full data influence function, and $\widehat\Q$ denotes the estimated observed data distribution, which contains the empirical distribution, $\Q_n$, as well as estimates of the censoring survival function, nuisance functions of the full data influence function, $\E\left[G_g\right]$, $\omega(Z)$ and $m(X)$, estimated using observed data only, and the conditional expectation of the full data influence function given $\F{r}$. 
We will use the notation $\widehat\P\left[\hspace{1mm}\cdot\hspace{1mm}\right]$ as a general notation for an estimator of $\P\left[\hspace{1mm}\cdot\hspace{1mm}\right]$.

We observe that
\begin{align*}
    \P\left[\IFastnev{\widehat{\Q}}{\ATTnev{}}\mid \F{r}\right]=\frac{1}{\widehat\Q\left[G_g\right]}\left\{\P\left[\check\varphi^{\ast,nev}_{t,g,\delta}(Z;\widehat\Q)\mid \F{r}\right]-\P\left[G_g\mid\F{r}\right]\ATTnev{}\right\},
\end{align*}
so we will propose estimators, $\widehat\P\left[\check\varphi^{\ast,nev}_{t,g,\delta}(Z;\widehat\Q)\mid \F{r}\right]$ and $\widehat\P\left[G_g\mid\F{r}\right]$. We will return to these in \Cref{sec:Fr}. 
This leads to the estimator defined by
\begin{align}
    \ATTnevhat=\frac{\Qn\left[\frac{C_\tau}{\Krhat{\tau}{}}\check\varphi^{\ast,nev}_{t,g,\delta}(Z;\widehat\Q)-\sum_{r=2}^{\tau}\frac{C_r-\left(1-\widehat\lambda(r,\F{r})\right)C_{r-1}}{\Krhat{r}{}}\widehat\P\left[\check\varphi^{\ast,nev}_{t,g,\delta}(Z;\widehat\Q)\mid \F{r}\right]\right]}{\Qn\left[\frac{C_\tau}{\Krhat{\tau}{}}G_g-\sum_{r=2}^{\tau}\frac{C_r-\left(1-\widehat\lambda(r,\F{r})\right)C_{r-1}}{\Krhat{r}{}}\widehat\P\left[G_g\mid \F{r}\right]\right]},\label{esteq:nevobs}
\end{align}
where we observe that we may write $g$ in lieu of $\tau$ in the denominator, since $G_g$ is fully observed at time $g$, referring to the result of \Cref{lem:obsIFinfo} in the Appendix. 
Similarly,
\begin{align*}
0=\hspace{1mm}&\Qn\left[\IFny{\widehat\Q}{\ATTny{}}\right]\notag\\
    =\hspace{1mm}&\Qn\Bigg[\frac{C_{t+\delta}}{\Krhat{t+\delta}{}}\IFastny{\widehat\Q}{\ATTny{}}\notag\\&-\sum_{r=2}^{t+\delta}\frac{C_r-\left(1-\widehat\lambda(r,\F{r})\right)C_{r-1}}{\Krhat{r}{}}\widehat\P\left[\IFastny{\widehat\Q}{\ATTny{}}\mid \F{r}\right]\Bigg],
\end{align*}
where 
\begin{align*}
    \IFastny{\widehat\Q}{\ATTny{}}
    &=\frac{1}{\widehat\Q\left[G_g\right]}\left\{\check\varphi^{\ast,ny}_{t,g,\delta}(Z;\widehat\Q)-G_g\ATTny{}\right\},
\end{align*}
hence we suggest an estimator by proposing $\widehat\P\left[\check\varphi^{\ast,ny}_{t,g,\delta}(Z;\widehat\Q)\mid \F{r}\right]$ and $\widehat\P\left[G_g\mid\F{r}\right]$.
This leads to the estimator,
\begin{align}
    \ATTnyhat=\frac{\Qn\left[\frac{C_{t+\delta}}{\Krhat{{t+\delta}}{}}\check\varphi^{\ast,ny}_{t,g,\delta}(Z;\widehat\Q)-\sum_{r=2}^{{t+\delta}}\frac{C_r-\left(1-\widehat\lambda(r,\F{r})\right)C_{r-1}}{\Krhat{r}{}}\widehat\P\left[\check\varphi^{\ast,ny}_{t,g,\delta}(Z;\widehat\Q)\mid \F{r}\right]\right]}{\Qn\left[\frac{C_g}{\Krhat{g}{}}G_g-\sum_{r=2}^{g}\frac{C_r-\left(1-\widehat\lambda(r,\F{r})\right)C_{r-1}}{\Krhat{r}{}}\widehat\P\left[G_g\mid \F{r}\right]\right]},\label{esteq:nyobs}
\end{align}
where we have replaced $t + \delta$ with $g$ in the denominator, since $G_g$ is fully observed at time $g$, and we assume that $g\leq t+\delta$.

For the efficient influence function of the exposure-aggregated estimand \labelcref{theta:nev_and_ny}, we observe that the estimand is defined as the sum over products of the two estimands, $\betaast(P)=\betaobs{(Q)}$, and $\ATTi(P)=\ATTiobs(Q)$, for $i\in\{nev,ny\}$. Applying standard differentiation rules—specifically, the product rule—the corresponding (full-data) influence function is given by the sum over the influence function of $\betaast(P)$ multiplied by $\ATTi(P)$ plus the influence function of $\ATTi(P)$ multiplied by $\betaast(P)$. Similary, for the observed data influence function.

\begin{thm}\label{thm:EIFagg}
Let \cref{ass:positivity} be satisfied.  Let $e\in\{0,\dots,\bar g - 2(\delta -1)\}$. Under the nonparametric model, the observed data efficient influence function of the estimand $\theta^{\ast,i}_e$ (\ref{theta:nev_and_ny}) is given by
        \begin{align}
    \phi_e^{i}(\C,\F{\C};Q_{P,R},\betaobs,\ATTiobs) = 
    \hspace{1mm}&\frac{C_{\tau}}{\varpi_R(\tau,\F{\tau})}\phi_e^{\ast,i}(Z;P,\betaobs,\ATTiobs)\notag\\
    &-\sum_{r=2}^{\tau}\frac{C_r-\left(1-\lambda(r,\F{r})\right)C_{r-1}}{\varpi_R(r,\F{r})}\E_P\left[\phi_e^{\ast,i}(Z;P,\betaobs,\ATTiobs)\mid \F{r}\right],\label{EIFobs:agg}
    \end{align}
    where 

    \begin{align}
    \phi_e^{\ast,i}(Z;P, \betaast,\ATTi)=\sum_{g\in\barG}\Bigg\{&\overbrace{\left(\frac{\A}{\sum_{h\in\barG}\E_P\left[G_h\right]}\left(G_g-\betaast(P)\right)\right)}^{\text{influence function of }\betaast(P)}\psi_{g+e,g,\delta}^{\ast, i}{(P)}\notag\\&+ \underbrace{\left(\frac{1}{\E_P\left[G_g\right]}\check\varphi^{\ast,i}_{g+e,g,\delta}(Z;P)- \frac{G_g}{\E_P\left[G_g\right]}\psi_{g+e,g,\delta}^{\ast, i}{(P)}\right)}_{\text{influence function of }\psi_{g+e,g,\delta}^{\ast, i}{(P)}}\betaast(P),\label{theta_EIFfull}
        \end{align}
        is the full-data influence function, and $\check\varphi^{\ast,i}_{g+e,g,\delta}(Z;P)$ is  as defined in \Cref{thm:EIFcensoring}.
\end{thm}
\begin{rmk}
    The full data influence function $\phi_e^{\ast,nev}(Z;P,\betaobs,\psi_{g+e,g,\delta}^{nev})$ is fully observed at time $\tau$. However, $\phi_e^{\ast,ny}(Z;P,\betaobs,\psi_{g+e,g,\delta}^{ny})$ is given by a sum over $g \in \bar{G}$, where each term is the product of two components: the influence function of $\betaast(P)$, which is fully observed at time $\bar{g} - 1 - \delta - e$, and the full data influence function of $\psi^{\ast,ny}_{g+e,g,\delta}$, which is fully observed at time $g + e + \delta \leq \bar{g} - 1$ for all $g \in \bar{G}$. Consequently, $\phi_e^{\ast,ny}(Z;P)$ is fully observed by time $\bar{g} - 1$. Therefore, when $i = ny$, we may replace $\tau$ with $\bar{g} - 1$ in the expression above by the result of \Cref{lem:obsIFinfo} in the Appendix.
\end{rmk}
We observe that since the full data influence function $\phi_e^{\ast,i}(Z;P,\betaobs,\ATTiobs)$ defined in \eqref{theta_EIFfull} is given by the sum of the influence function of $\betaast$ multiplied by $\ATTi(P)=\ATTiobs(Q
_{R,P})$ plus the influence function of $\ATTi{}$ multiplied by $\betaast(P)=\betaobs(Q_{R,P})$, we can also write the observed data influence function as a function of this form:
\begin{align*}
    \phi_e^{i}(\C,\F{\C};&Q_{P,R},\betaobs,\ATTiobs)= \\
    =\sum_{g\in\barG}\Bigg\{&\varphi_{g+e,g,\delta}^{i}(\C,\F{\C};Q_{P,R},\ATTiobs)\betaobs+\Phi_{e,g}(\C,\F{\C};Q_{P,R},\betaobs)\ATTiobs\Bigg\},
\end{align*}
where we let $\Phi_{e,g}(\C,\F{\C};Q_{P,R},\betaobs)$ denote the observed data influence function of $\betaobs{}$. 

To define an estimator, for each $i\in\{nev,ny\}$, we let $\widehat\psi^i_{g+e,g,\delta}$ be as defined in \labelcref{esteq:nevobs}, resp.~\labelcref{esteq:nyobs}. We observe that
\begin{align*}
    \P\left[\A\left(G_g - \betaobs\right)\mid \F{r}\right]&=\P\left[G_g\mid \F{r}\right]-\betaobs\sum_{h\in\barG}\P\left[G_h\mid \F{r}\right],
\end{align*}
hence we suggesting estimating $\P\left[\A\left(G_g - \betaobs\right)\mid \F{r}\right]$ by proposing estimators $\widehat\P\left[G_h\mid \F{r}\right]$ for all $h\in\barG$. Again, we will return to this in \Cref{sec:Fr}.
Let $\betahat$ solve
\begin{align}
    0=\Qn&\left[\Phi_{e,g}(\C,\F{\C};\widehat\Q,\betaobs)\right],\label{esteq:betaobs}
\end{align}
equivalently, $\betahat$ solves
\begin{align}
    0 = \Qn\left[\IFdaggerobsbeta{\widehat\Q}{\betaobs}\right],\label{esteq:betaobs2}
\end{align}
where $\IFdaggerobsbeta{\Q}{\betaobs}=\Phi_{e,g}(\C,\F{\C};\Q,\betaobs)\sum_{h\in\barG}\E_P\left[\A\right]$ denotes the unweighted observed data influence function of $\betaobs{}$.
By linearity this yields the estimator
\begin{align}
    \betahat&=\frac{\Qn\left[\frac{C_{\tau}}{\widehat\varpi_R(\tau,\F{\tau})}G_g-\sum_{r=2}^{\tau}\frac{C_r-\left(1-\widehat\lambda(r,\F{r})\right)C_{r-1}}{\widehat\varpi_R(r,\F{r})}\widehat\P\left[G_g\mid \F{r}\right]\right]}{\sum_{h\in\barG}\Qn\left[\frac{C_{\tau}}{\widehat\varpi_R(\tau,\F{\tau})}G_h-\sum_{r=2}^{\tau}\frac{C_r-\left(1-\widehat\lambda(r,\F{r})\right)C_{r-1}}{\widehat\varpi_R(r,\F{r})}\widehat\P\left[G_h\mid \F{r}\right]\right]},\label{eq:betahat}
\end{align}
where, referring to the result of \Cref{lem:obsIFinfo} in the Appendix, we have replaced $\tau$ with $g$ in the numerator, since $G_g$ is fully observed at time $g$, and furthermore, $\tau$ is replaced with $\bar g - 1-\delta - e$ in the denominator, since $\A$ is fully observed at time $\bar g - 1-\delta - e$.
This expression provides a clear basis for inference on the estimator.

Now, we observe that since each of the estimators, $\betahat$ and $\ATTiobshat$, solve their respective estimating equations, that is, 
$$\Qn\left[\varphi_{g+e,g,\delta}^{i}(\C,\F{\C};\widehat\Q,\ATTiobshat\right]=0,$$
and
$$\Qn\left[\Phi_{e,g}(\C,\F{\C};\widehat\Q,\betahat)\right]=0,$$
we obtain
\begin{align*}
    &\Qn\Big[\phi_e^{i}(\C,\F{\C};\widehat\Q,\betahat,\ATTiobshat\Big]\\
    =\hspace{1mm}&\sum_{g\in\barG}\Bigg\{\Qn\left[\varphi_{g+e,g,\delta}^{i}(\C,\F{\C};\widehat\Q,\ATTiobshat\right]\betahat+\Qn\left[\Phi_{e,g}(\C,\F{\C};\widehat\Q,\betahat)\right]\ATTiobshat\Bigg\}=0,
\end{align*}
in other words, the pair $(\betahat,\ATTiobshat)$ solve the efficient estimating equation, and we propose
\begin{align}
\widehat\theta_{e}^i=\sum_{g\in\barG}\betahat\ATTiobshat.\label{eq:thetahat}
\end{align}

Before we can ensure the asymptotic behavior of the estimators defined by \labelcref{esteq:nevobs,esteq:nyobs,theta:nev_and_ny}, we will dedicate the following subsections to the problem of estimating the nuisances using only observed data.

\subsection{Estimating the Nuisances of the Full Data Influence Function}\label{sec:Qr}
In this section, we will rely on \cref{ass:indepcensoring} to construct estimators of the nuisances in the full data influence functions which depend only on the observed data -- and which exploit all available data.

For any $r=2,\dots,\tau$, we have 
\begin{align*}
\E_\R\left[C_{r-1}\mid Z\right]=\E_\R\left[C_{r-1}\mid \F{r-1}\right]  
\end{align*}
by \labelcref{eq:censoring_surv}, which implies that for any function $f(\F{r})$ dependent on the data observed up to time $r-1$, we have
\begin{align*}
    \E_{\P,\R}\left[f\left(\F{r}\right)\mid C_{r-1}=1,\F{r-1}\right]&=\E_{\P,\R}\left[\frac{C_{r-1}}{\E_\R\left[C_{r-1}\mid \F{r-1}\right]}f\left(\F{r}\right)\mid \F{r-1}\right]\\
    &=\E_{\P,\R}\left[\frac{\E_\R\left[C_{r-1}\mid Z\right]}{\E_\R\left[C_{r-1}\mid \F{r-1}\right]}f\left(\F{r}\right)\mid \F{r-1}\right]\\&=\E_{\P,\R}\left[f\left(\F{r}\right)\mid \F{r-1}\right],
\end{align*}
where the first equality follows from \Cref{rmk:expectation} in the Appendix. Thus,
\begin{align*}
\E_\P\left[f\left(\F{r}\right)\right]&=\E_\P\big[\E_{\P}\left[f\left(\F{r}\right)\mid\F{r-1}\right]\big]\\
&=\E_\P\big[\underbrace{\E_{\P,\R}\left[f\left(\F{r}\right)\mid C_{r-1}=1,\F{r-1}\right]}_{=\colon h\left(\F{r-1}\right)}\big]
\end{align*}
Similarly, since $h\left(\F{r-1}\right)$ is a function of the data observed up to time $r-2$,
\begin{align*}
\E_\P\left[h\left(\F{r-1}\right)\right]&=\E_\P\big[\E_{\P,\R}\left[h\left(\F{r-1}\right)\mid C_{r-2}=1,\F{r-2}\right]\big].
\end{align*}
We introduce some notation for readability of the following equations.
For a function $f(Z)$ of the full data $Z$, let $\Q_{ Z\mid\Fr}^{C_r=1}f(Z)=\E_{\P,\R}\left[f(Z)\mid C_r=1,\F{r}\right],$
where the subscript denotes the distribution with respect to which the conditional expectation is taken, and the superscript denotes the fixed values of the conditioning variables. With this notation, the arguments above yield that
\begin{align*}
\E_\P\left[f\left(\F{r}\right)\right]&=\E_{\P}\big[\E_{\P,\R}\left[\cdots\E_{\P,\R}\left[f\left(\F{r}\right)\mid C_{r-1}=1, \F{r-1}\right]\mid \cdots\mid C_2=1,\F{2}\right]\big]\\
&=\P_{\mathcal{F}_2}\Q_{ \mathcal{O}_2\mid\mathcal{F}_2}^{C_2=1}\cdots\Q_{\mathcal{O}_{r-1}\mid\mathcal{F}_{r-1}}^{C_{r-1}=1}f\left(\F{r}\right),
\end{align*}
where we use $\mathcal{O}_r=\mathcal{F}_{r+1}\setminus\Fr=(D_r,Y_r)$ to denote data at time point $r$.
In other words, we can write any expectation of functions of the full data as a sequential regression depending on observed data only. 

The full data influence functions, \labelcref{EIFfull:nev,EIFfull:ny}, contain the nuisance term $\E_\P\left[G_g\right]$. Although our full-data estimators, \labelcref{esteq:nevobs,esteq:nyobs}, do not require estimation of this nuisance term, the variance estimator that we propose later in \Cref{sec:inference} (see \labelcref{eq:var_obs}) does. We therefore use this quantity as a simple example to illustrate our proposed approach for constructing observed-data estimators of nuisance functions. For $\E_\P\left[G_g\right]$, we have
\begin{align*}
\E_\P\left[G_g\right]
&=\P_{\mathcal{F}_2}\Q_{\mathcal{O}_2\mid\mathcal{F}_2}^{C_2=1}\cdots\Q_{G_g\mid\mathcal{F}_g}^{C_g=1}G_g.
\end{align*}
Using the information given almost surely by the monotonicity, i.e., the irreversibility of the treatment \cref{ass:irreversibility}, we can condition iteratively on the previous treatment variables being zero, since had we observed $D_r=1$ for some $r=1,\dots,g-1$, we would know $G_g=0$. E.g., 
\begin{align*}
    \Q^{C_g=1}_{G_g\mid \mathcal{F}_g}G_g =\E_{\P,\R}\left[G_g\mid C_{g}=1,\F{g}\right]&=\begin{cases}\E_{\P,\R}\left[G_g\mid C_{g}=1,D_{g-1}=0,X,\bar Y_{g-1}\right],&D_{g-1}=0\\
    0,&D_{g-1}=1\end{cases}\\
    &=\left(1-D_{g-1}\right)\E_{\P,\R}\left[G_g\mid C_{g}=1,D_{g-1}=0,X,\bar Y_{g-1}\right]\\
    &=\left(1-D_{g-1}\right)\Q^{C_{g}=1,D_{g-1}=0}_{G_g\mid \mathcal{F}_g}G_g,
\end{align*}
where we use the notation $\bar Y_t=(Y_1,\dots,Y_t)$ to denote the history of a variable, and similarly,
\begin{align*}
    \Q_{\mathcal{O}_g\mid\mathcal{F}_{g-1}}^{C_{g-1}=1}\Q^{C_g=1}_{G_g\mid \mathcal{F}_g}G_g&=\Q_{\mathcal{O}_g\mid\mathcal{F}_{g-1}}^{C_{g-1}=1}\left(1-D_{g-1}\right)\Q^{C_g=1,D_{g-1}=0}_{G_g\mid \mathcal{F}_g}G_g\\
    &=\left(1-D_{g-2}\right)\Q^{C_{g-1}=1,D_{g-2}=0}_{\mathcal{O}_{g-1}\mid \mathcal{F}_{g-1}}\left(1-D_{g-1}\right)\Q^{C_{g}=1,D_{g-1}=0}_{G_g\mid \mathcal{F}_{g}}G_g.
\end{align*}
Continuing this way, we obtain
\begin{align*}
\E_\P\left[G_g\right]=\hspace{1mm}&\P_{\mathcal{F}_2}\Q_{\mathcal{O}_2\mid\mathcal{F}_2}^{C_2=1}\cdots\Q_{G_g\mid \mathcal{F}_g}^{C_g=1}\left[G_g\right]\\
=\hspace{1mm}&\P_{X,Y_1}\Q_{ Y_2,D_2\mid X, Y_1}^{C_2=1}(1-D_2)\Q_{ Y_3,D_3\mid X,\bar Y_2}^{C_3=1,D_2=0}\cdots(1-D_{g-1})\Q_{G_g\mid X,\bar Y_{g-1}}^{C_g=1,D_{g-1}=0}G_g.
\end{align*} 
Although the expressions appear intimidating, the practical implementation is quite intuitive. The key idea is to start at the time point at which the function $f(\F{g+1})=G_g$ is fully observed and then iteratively regress backwards.
At each step, we incorporate any available information given almost surely. For example, if an individual is observed and already treated at time $r-1$ (i.e., $C_{r-1}=1$ and $D_{r-1}=1$), the conditional expectation of an expression multiplied by $D_r$ must be zero.

This leads to our proposed estimator of $\E_\P\left[G_g\right]$ given by
\begin{align}
\widehat\Q\left[G_g\right]&=\Pn\left[\widehat\Q_{Y_2,D_2\mid X,Y_1}^{C_2=1}(1-D_2)\widehat\Q_{Y_3,D_3\mid X,\bar Y_2}^{C_3=1,D_2=0}\cdots(1-D_{g-1})\widehat\Q_{G_g\mid X,\bar Y_{g-1}}^{C_g=1,D_{g-1}=0}G_g\right]\notag\\
&=\Pn\left[(1-D_1)\widehat\Q_{Y_2,D_2\mid X,Y_1}^{C_2=1,D_1=0}(1-D_2)\widehat\Q_{Y_3,D_3\mid X,\bar Y_2}^{C_3=1,D_2=0}\cdots(1-D_{g-1})\widehat\Q_{G_g\mid X,\bar Y_{g-1}}^{C_g=1,D_{g-1}=0}G_g\right],\label{eq:QhatG_g}
\end{align}
using the assumption that $D_1=0$ a.s. for notational consistency, where $\widehat{\Q}$ denotes the estimated observed data distribution, $\widehat\Q\left[G_g\right]$ corresponds to the proposed estimator for $\E_\P\left[G_g\right]$ using all available observed data. Each of the conditional expectations $\Q_{Y_r,D_r\mid X,\bar Y_{r-1}}^{C_r=1,D_{r-1}=0}$ are estimated by regressing information of all units that are uncensored at time point $r$ and not yet treated by time $r-1$. These conditional expectations may be estimated using regression models or machine learning approaches. The important thing is that $\E_\P\left[G_g\right]$ is estimated in a way which requires observed data only, which uses all our available data and which does not require modeling of the censoring survival function. The last part is crucial for the rate double robustness, as we will see. 

Since we will repeatedly use this type of sequential regression, we introduce two mappings; one that iteratively conditions on being not-yet-treated and multiplies by the corresponding not-yet-treated indicator, $(1-D_t)$, and one that does not. These mappings take as input a function $f\left(\F{r+1}\right)$ of the data observed up to time $r$ and returns the estimated sequential regression from $r$ back to some $r'$ satisfying $2\leq r'\leq r$ such that the output depends on $\F{r'}=(X,\bar Y_{r'-1},\bar D_{r'-1})$. That is, 
\begin{align}
    \seqregrD{r'}{r}{f}&=(1-D_{r'-1})\widehat\Q_{\mathcal{O}_{r'}\mid X,\bar Y_{r'-1}}^{C_{r'}=1,D_{r'-1}=0}\cdots(1-D_{r-1})\widehat\Q_{\mathcal{O}_{r}\mid X,\bar Y_{r-1}}^{C_{r}=1,D_{r-1}=0}f\left(\F{r+1}\right).\label{eq:seqregD}\\
    \seqregr{r'}{r}{f}&=\widehat\Q_{\mathcal{O}_{r'}\mid \mathcal{F}_{r'}}^{C_{r'}=1}\cdots\widehat\Q_{\mathcal{O}_{r}\mid \mathcal{F}_r}^{C_{r}=1}f\left(\F{r+1}\right),\label{eq:seqreg}
\end{align}
where we use square brackets to denote the input, and we write $\mathcal{F}_{r'}=\F{r'}$ to simplify notation.
We will use the first mapping for sequential regression of functions $f(\F{r+1})$ which involve products with $G_g$, $B$, or $(1-D_{s+\delta})$, i.e., indicators that are zero unless all previous treatment indicators are zero. The second mapping is used for sequential regression of functions of the data that do not have this quality, e.g., functions depending only on the outcomes.

In this subsection, we will only consider $\seqregrD{2}{r}{f}$, which we will also just denote by $\seqregD{r}{f}$.
With this notation, we can write the estimator \labelcref{eq:QhatG_g} as $\widehat\Q\left[G_g\right]=\Pn\left[\seqregD{g}{G_g}\right]$.
Now, we consider the nuisance functions denoted by $m(X)$ given by the following conditional expectations.
\begin{align*}
    m_{t, g, \delta}^{n e v}(X;\P)&=\E_\P\left[\Ytgdelta\mid X, B=1\right]=\frac{\E_\P\left[B\left(\Ytgdelta\right)\mid X\right]}{\E_\P\left[B\mid X\right]}\\
    m_{s, \delta}^{n y}(X;\P)&=\E_\P\left[\Delta Y_s \mid X, D_{s+\delta}=0\right]=\frac{\E_\P\left[\left(1-D_{s+\delta}\right)\Delta Y_s\mid X\right]}{\E_\P\left[1-D_{s+\delta}\mid X\right]}.
\end{align*}
Observe that for any $r=2,\dots,\tau$ and any function $f(\F{r})$ dependent on the data observed up to time $r-1$, we have 
\begin{align*}
\E_\P\left[f\left(\F{r}\right)\mid X\right]
&=\E_{\P}\big[\Q_{ \mathcal{O}_2\mid \mathcal{F}_2}^{C_2=1}\cdots\Q_{\mathcal{O}_{r-1}\mid \mathcal{F}_{r-1}}^{C_{r-1}=1}f\left(\F{r}\right)\mid X\big],
\end{align*}
where the first equality follows from the arguments in the beginning of this subsection.
Again, we will apply the available almost sure information; for a unit to be never-treated, denoted by $B=1$, we need all previous treatment indicators to be zero, i.e., $D_2=\cdots=D_{\tau-1}=0$, and similarly for a unit to be not-yet-treated by time $s+\delta$, we also must have all previous treatment indicators zero. 

An important thing to note is that these functions are more complex as they consist of products of components that are observed at different time points, e.g. $f(\F{\tau +1 })=BY_t$, where $B$ is observed at time $\tau$, and $Y_t$ is observed at time $t\leq\tau$.  
In such cases, the components observed at the earliest time point are measurable with respect to the relevant conditioning sets and can therefore be pulled out of the corresponding conditional expectations. For example, if $\tau=4$ and $t=3$,
\begin{align*}
    \P\left[BY_3\mid X\right]=\hspace{1mm}&\P_{Y_1\mid X}\Q_{Y_2\mid Y_1,X}^{C_2=1}(1-D_2)\Q_{Y_3\mid X,\bar Y_2}^{C_3=1,D_2=0}(1-D_{3})\Q_{\mathcal{U}_4\mid X,\bar Y_{3}}^{C_\tau=1,D_{\tau-1}=0}BY_3\\
    =\hspace{1mm}&\P_{Y_1\mid X}\Q_{Y_2\mid \mathcal{F}_2}^{C_2=1}(1-D_2)\Q_{Y_3\mid X,\bar Y_2}^{C_3=1,D_2=0}Y_3(1-D_{3})\Q_{B\mid X, \bar Y_{3}}^{C_{4}=1,D_{3}=0}B,
\end{align*}
This technicality does not matter for the theoretical expression, but for the estimation, it is very important to consider where each component should appear, since in general, $\widehat\P\left[XY\mid X\right]\neq X\widehat\P\left[Y\mid X\right]$ for regression models, where $\widehat\P\left[\hspace{1mm}\cdot\hspace{1mm}\mid X\right]$ is used as a general notation for an estimator of regression in $X$.
In the example of $\tau=4$ and $t=3$, we first regress $B$ onto $X,\bar Y_3,D_3,C_4$, predict from this regression setting $C_4=1$ and $D_3=0$. We then multiply the predicted outcome with $(1-D_3)Y_3$ and regress this onto $X,\bar Y_2,D_2,C_3$, predict from this regression setting $C_3=1$ and $D_2=0$. Now, this predicted outcome is multiplied with $(1-D_2)$ and regressed onto $X,Y_1$, whereupon we predict setting $C_2=1$, and finally, this predicted outcome is regressed onto $X$. That is,
\begin{align*}
    \widehat\P\left[BY_t\mid X\right]&=\seqregD{t}{\seqregrD{t+1}{\tau}{B}\cdot Y_t}.
\end{align*}
Thus, we suggest the following estimators using sequential regression.
\begin{align}
    m_{t, g, \delta}^{n e v}(X;\widehat\Q)
    &=\frac{\widehat\P\left[\seqregD{t}{\seqregrD{t+1}{\tau}{B}\cdot Y_t}-\seqregD{g-\delta -1}{\seqregrD{g-\delta}{\tau}{B}\cdot Y_{g-\delta-1}}\mid X\right]}{\widehat\P\left[\seqregD{\tau}{B}\mid X\right]},\label{eq:Q_m_nev}
    \end{align}
    and 
    \begin{align}
    m_{s, \delta}^{n y}(X;\widehat\Q)=&\frac{\widehat\P\left[\seqregD{s}{\seqregrD{s+1}{s+\delta}{1-D_{s+\delta}}Y_s}-\seqregD{s-1}{\seqregrD{s}{s+\delta}{1-D_{s+\delta}}Y_{s-1}}\mid X\right]}{\widehat\P\left[\seqregD{s+\delta}{1-D_{s+\delta}}\mid X\right]}\label{eq:Q_m_ny},
\end{align}
where, for notational purposes, we make the convention that $\seqregrD{r'}{r}{f}=f\left(\F{r}\right)$ for any $r'>r$ such that $\seqregD{s}{\seqregrD{s+1}{s+\delta}{1-D_{s+\delta}}Y_s}=\seqregD{s}{\left(1-D_s\right)Y_s}$ when $\delta=0$. 

For the last part of this subsection, we consider the nuisance functions $\omega(Z)$ defined as
\begin{align*}
    \omega_g^{nev}(Z)&=\frac{\E_\P\left[G_g\mid X\right]B}{\E_\P\left[B\mid X\right]},\\
    \omega_{s,g,\delta}^{ny}(Z)&=\frac{\E_\P\left[G_g\mid X\right]\left(1-D_{s+\delta}\right)}{\E_\P\left[1-D_{s+\delta}\mid X\right]}.
\end{align*}
These nuisance components always appear multiplied by an indicator of being observed at a given time point. Consequently, although $B$ or $D_{s+\delta}$ are not always observed, their presence does not pose a problem for estimation. As in the earlier cases, we can estimate the conditional expectations, $\E_\P\left[G_g\mid X\right]$, $\E_\P\left[B\mid X\right]$ and $\E_\P\left[D_{s+\delta}\mid X\right]$, using the observed data alone, without requiring a model for the censoring survival function and while making use of all available observations. We propose the following estimators.
\begin{align}
    \omega_{g}^{n e v}(Z;\widehat\Q)&=B\kappa_g^{nev}(X;\widehat\Q),\label{eq:Q_omega_nev}
\end{align}
and
\begin{align}
    \omega_{s, g, \delta}^{n y}(Z;\widehat\Q)&=\left(1-D_{s+\delta}\right)\kappa_{s,g,\delta}^{ny}(X;\widehat\Q),\label{eq:Q_omega_ny}
\end{align}
where 
\begin{align*}
    \kappa_g^{nev}(X;\widehat\Q)
    &=\frac{\widehat\P\left[\seqregD{g}{G_g}\mid X\right]}{\widehat\P\left[\seqregD{\tau}{B}\mid X\right]},
\end{align*}
and \begin{align*}
    \kappa_{s,g,\delta}^{ny}(X;\widehat\Q)&=\frac{\widehat\P\left[\seqregD{g}{G_g}\mid X\right]}{\widehat\P\left[\seqregD{s+\delta}{1-D_{s+\delta}}\mid X\right]}
\end{align*}
writing the estimators as $B$, respectively, $1-D_{s+\delta}$, times an estimator that depends only on $X$.
\subsection{Estimating the Conditional Expectation with respect to $\F{r}$}\label{sec:Fr}
In this section, we suggest an estimator of the conditional expectation of $G_g$ as well as of the unweighted full data influence function with respect to the filtration, $\F{r}$, that is,
\begin{align*}
\P\left[\check\varphi_{t,g,\delta}^{*,i}(Z;\widehat\Q)\mid \F{r}\right],\quad\text{and}\quad\P\left[G_g\mid\F{r}\right]
\end{align*}
for $i\in\{nev,ny\}.$ We will begin by considering $\P\left[\check\varphi_{t,g,\delta}^{*,nev}\left(Z;\widehat\Q\right)\mid \F{r}\right]$, for which we note
\begin{align*}
\P\left[\check\varphi_{t,g,\delta}^{*,nev}(Z;\widehat\Q)\mid \F{r}\right]=\hspace{1mm}&\P\left[G_g\left(\Ytgdelta\right)\mid\F{r}\right]\\
&-\kappa_g^{nev}(X;\widehat\Q)\P\left[B\left(\Ytgdelta\right)\mid \F{r}\right]\\
&-m_g^{nev}(X;\widehat\Q)\left(\P\left[G_g\mid\F{r}\right]-\kappa_g^{nev}(X;\widehat\Q)\P\left[B\mid \F{r}\right]\right),
\end{align*}
using the estimators defined in \labelcref{eq:Q_m_nev,eq:Q_omega_nev}. From this it becomes apparent that there are only four components we need to estimate, namely, 
\begin{align*}
    \P\left[G_g\mid \F{r}\right],\hspace{2mm}P\left[B\mid \F{r}\right], \hspace{2mm}\P\left[G_g\left(\Ytgdelta\right)\mid \F{r}\right],\text{ and, }\P\left[B\left(\Ytgdelta\right)\mid \F{r}\right].
\end{align*}
We construct estimators obtained from sequential regression on observed data, which relies on \cref{ass:indepcensoring}.
For components that only consist of a single variable, not compositions, e.g., products, of multiple variables, it is straightforward to propose estimators similar to previous ones obtained by sequential regression incorporating available deterministic information, i.e., 
\begin{align}
    \widehat\P\left[G_g\mid \F{r}\right]&=\seqregrD{r}{g}{G_g},\label{eq:meanG_Fr}
\end{align}
and similarly, for $\P\left[B\mid \F{r}\right]$, 
\begin{align*}
    \widehat\P\left[B\mid \F{r}\right]&=\seqregrD{r}{\tau}{B}.
\end{align*}

For terms involving products of several variables, it is important to account for the fact that some factors may already be $\F{r}$-measurable. Conditional expectations naturally respect this measurability structure; whenever a factor is $\F{r}$-measurable, it can be pulled outside the conditional expectation. Regression-based estimators, however, do not generally preserve this property. We include a detailed case function to clarify and justify this representation: Consider $\P\left[G_gY_{g-\delta-1}\mid \F{r}\right]$. Depending on the between $r$, $g$ and $g-\delta-1$, different components of the product are $\F{r}$-measurable:
\begin{align*}
    \P\left[G_gY_{g-\delta-1}\mid \F{r}\right]=\begin{cases}
        G_gY_{g-\delta-1},&g<r,\\
        Y_{g-\delta-1}\P\left[G_g\mid \F{r}\right],&g-\delta-1< r\leq g,\\
        \P\left[G_gY_{g-\delta-1}\mid \F{r}\right], &r\leq g-\delta-1
    \end{cases}.
\end{align*}
The second case illustrates how the measurable factor $Y_{g-\delta-1}$ is separated from the conditional expectation. Our proposed estimators are designed to respect this decomposition, mimicking the measurability properties of the underlying conditional expectations, e.g., 
\begin{align*}
    \widehat\P\left[G_gY_{g-\delta -1}\mid \F{r}\right]=\hspace{1mm}&\hspace{1mm}\seqregrD{r}{g-\delta-1}{Y_{g-\delta-1}\seqregrD{\max(r,g-\delta)}{g}{G_g}}\\
    =\hspace{1mm}&\begin{cases}
        G_gY_{g-\delta-1},&g<r,\\
        Y_{g-\delta-1}\seqregrD{r}{g}{G_g},&g-\delta-1< r\leq g,\\
        \seqregrD{r}{g-\delta-1}{Y_{g-\delta-1}\seqregrD{g-\delta}{g}{G_g}}, &r\leq g-\delta-1
    \end{cases},
\end{align*}
using the convention that $\seqregrD{r'}{r}{f}=f(Z)$ for any $r'>r$.
Similarly, we propose the estimator,
\begin{align*}
\widehat\P\left[B\left(\Ytgdelta\right)\mid \F{r}\right]=\hspace{1mm}&\seqregrD{r}{t}{Y_t\seqregrD{\max(r,t+1)}{\tau}{B}}\\&-\seqregrD{r}{g-\delta-1}{Y_{g-\delta-1}\seqregrD{\max(r,g-\delta)}{\tau}{B}}.
\end{align*}
Although the notation may initially seem horrifying and confusing, examining the cases of $r$, the reader will find that it is in fact quite transparent. We have deliberately chosen a more elaborate notation since it makes clear exactly which components are included at each stage of the sequential regression.

For the term $\P\left[G_gY_t\mid\F{r}\right]$, we need to distinguish between the two cases, 1) treatment indicator comes before outcome, and 2) the outcome comes before treatment indicator. We consider case 1) $g\geq t$. 
In this case, the term $G_gY_t$ will of course be zero if $D_k=1$ for any $k=2,\dots,g$, which justifies the following estimator.
\begin{align*}
\widehat\P\left[G_gY_t\mid \F{r}\right]&=\seqregrD{r}{t}{Y_t\seqregrD{\max(t+1,r)}{g}{G_g}}\\
&=\begin{cases}
    \seqregrD{r}{t}{Y_t\seqregrD{t+1}{g}{G_g}},&r\leq t\leq g,\\
    Y_t\seqregrD{r}{g}{G_g},&t<r\leq g,\\
    Y_tG_g,&t\leq g<r,
\end{cases}
\end{align*}
where the convention that $\seqregrD{r'}{r}{f}=f(Z)$ for any $r'>r$ ensures that $$\seqregrD{r}{t}{Y_t\seqregrD{t+1}{g}{G_g}}=\seqregrD{r}{t}{Y_tG_g}$$ when $r\leq t=g$.

Consider case 2) $g<t$. In this case, we propose the following estimator, which performs sequential regression of $Y_t$ from $t$ to $g+1$ without conditioning on and multiplying with a treatment indicator, and then performs sequential regression of the result from $g+1$ to $r$, taking into account that if $D_k=1$ for any $k=r,\dots,g-1$, then $G_g=0$.
\begin{align*}
&\widehat\P\left[G_gY_t\mid \F{r}\right]=\seqregrD{r}{g}{G_g\seqregr{\max(r,g+1)}{t}{Y_t}},\quad\text{if }g< t.
\end{align*}
Hence, we obtain the following estimator for the conditional expectation,
\begin{align}
    \widehat\P\left[\check\varphi_{t,g,\delta}^{*,nev}(Z;\widehat\Q)\mid \F{r}\right]=\hspace{1mm}&\widehat\P\left[G_gY_t\mid \F{r}\right]\notag\\&-\seqregrD{r}{g-\delta-1}{Y_{g-\delta-1}\seqregrD{\max(r,g-\delta)}{g}{G_g}}\notag\\
&-\kappa_g^{nev}(X;\widehat\Q)\big[\seqregrD{r}{t}{Y_t\seqregrD{\max(r,t+1)}{\tau}{B}}\notag\\&-\seqregrD{r}{g-\delta-1}{Y_{g-\delta-1}\seqregrD{\max(r,f-\delta)}{\tau}{B}}\big]\notag\\
&-m_g^{nev}(X;\widehat\Q)\left(\seqregrD{r}{g}{G_g}-\kappa_g^{nev}(X;\widehat\Q)\seqregrD{r}{\tau}{B}\right),\label{eq:est_meanIF_nev_Fr}
\end{align}
where 
\begin{align*}
    \widehat\P\left[G_gY_t\mid \F{r}\right]&=\begin{cases}
        \seqregrD{r}{t}{Y_t\seqregrD{\max(t+1,r)}{g}{G_g}},&\text{if }g\geq t\\
        \seqregrD{r}{g}{G_g\seqregr{\max(r,g+1)}{t}{Y_t}},&\text{if }g< t
    \end{cases}.
\end{align*}
\begin{rmk}
As we have tried to clarify with the notational convention above, in practice, when estimating the conditional expectation and plugging it into
the observed data influence function, the sum over $r = 2, \dots, \tau$ may
contain terms that become fully observable at time $r$. For example, if
$r > g - \delta$, then the outcome $Y_{g-\delta-1}$ is measurable with respect
to $\mathcal{F}_r$, and this term can therefore be taken outside of the
sequential regression.
Accordingly, the sum can be decomposed into four parts:

\begin{enumerate}
  \item For $r = 2, \dots, g - \delta - 1$:  
  None of the variables appearing in the full data influence function (other
  than $X$ and $Y_1$, but under the assumptions that $g-\delta-1\geq 2$ and $t\geq g-\delta$, none of the outcome variables in the expression equal $Y_1$) have been observed. Hence, all remaining terms must remain inside the
  sequential regression.

  \item For $r = g - \delta, \dots, \min(g,t)$:
  The variable $Y_{g-\delta-1}$ is now observed and can be taken outside the
  regression, but neither $G_g$ nor $Y_t$ is observed yet.

  \item For $r = \min(g,t), \dots, \max(g,t)$:
  At least one additional variable---either the treatment indicator $G_g$ (if
  $g < t$) or the outcome $Y_t$ (if $t < g$)---has become observed. Whichever of
  these is observed at this point can be removed from the conditional
  expectation as well.

  \item For $r = \max(g,t), \dots, \tau$: 
  All components of the full data influence function except $B$ are observed by
  this time, and thus only the part involving $B$ remains inside the regression.
\end{enumerate}
\end{rmk}
Now, we consider $\P\left[\check\varphi_{t,g,\delta}^{*,ny}(Z;\widehat\Q)\mid \F{r}\right]$. It follows by similar arguments that 
\begin{align*}
\P\left[\check\varphi_{t,g,\delta}^{*,ny}(Z;\widehat\Q)\mid \F{r}\right]=\hspace{1mm}&\P\left[G_g\left(\Ytgdelta\right)\mid\F{r}\right]\\
&-\sum_{s=g-\delta}^t\Big[m_{s,\delta}^{ny}(X;\widehat\Q)\left(\P\left[G_g\mid\F{r}\right]-\kappa_{s,g,\delta}^{ny}(X;\widehat\Q)\P\left[1-D_{s+\delta}\mid \F{r}\right]\right)\\
&-\kappa_{s,g,\delta}^{ny}(X;\widehat\Q)\left(\P\left[\left(1-D_{s+\delta}\right)\Delta Y_s\mid \F{r}\right]\right)\Big],
\end{align*}
for which we propose the following estimator.
\begin{align}
&\widehat\P\left[\check\varphi_{t,g,\delta}^{*,ny}(Z;\widehat\Q)\mid \F{r}\right]\notag\\=\hspace{1mm}&\widehat\P\left[G_gY_t\mid \F{r}\right]-\notag\\&\seqregrD{r}{g-\delta-1}{Y_{g-\delta-1}\seqregrD{\max(r,g-\delta)}{g}{G_g}}\notag\\
&-\sum_{s=g-\delta}^t\Big[m_{s,\delta}^{ny}(X;\widehat\Q)\left(\seqregrD{r}{g}{G_g}-\kappa_{s,g,\delta}^{ny}(X;\widehat\Q)\seqregrD{r}{s+\delta}{1-D_{s+\delta}}\right)\notag\\
&-\kappa_{s,g,\delta}^{ny}(X;\widehat\Q)\Big(\seqregrD{r}{s}{Y_s\seqregrD{\max(r,s+1)}{s+\delta}{1-D_{s+\delta}}}\notag\\&-\seqregrD{r}{s-1}{Y_{s-1}\seqregrD{\max(r,s)}{s+\delta}{1-D_{s+\delta}}}\Big)\Big]\label{eq:est_meanIF_ny_Fr},
\end{align}
where, as before, 
\begin{align*}
    \widehat\P\left[G_gY_t\mid \F{r}\right]&=\begin{cases}
        \seqregrD{r}{t}{Y_t\seqregrD{\max(t+1,r)}{g}{G_g}},&\text{if }g\geq t\\
        \seqregrD{r}{g}{G_g\seqregr{\max(r,g+1)}{t}{Y_t}},&\text{if }g< t
    \end{cases}.
\end{align*}
We emphasize that the estimators \labelcref{eq:est_meanIF_nev_Fr,eq:est_meanIF_ny_Fr} depend only on observed data, uses all of the (relevant) observed data through sequential regression and does not rely on modeling the censoring survival function.

\begin{rmk}
To estimate the exposure-aggregated estimand, specifically the estimator $\betahat$ in \eqref{eq:betahat}, we propose estimating $\P\left[\A\left(G_g - \betaobs\right)\mid \F{r}\right]$ by
\begin{align*}
    &\widehat\P\left[G_g\mid \F{r}\right]-\betaobs\sum_{h\in\barG}\widehat\P\left[G_h\mid \F{r}\right]\notag\\=\hspace{1mm}&\seqregrD{r}{g}{G_g}-\betaobs\sum_{h\in\barG}\seqregrD{r}{h}{G_h},
\end{align*}
using the estimator defined in \eqref{eq:meanG_Fr}. 
\end{rmk}

\subsection{Inference}\label{sec:inference}

In this section, we present results on inference for the estimators 
\labelcref{esteq:nevobs,esteq:nyobs} of the group-time treatment effect estimand and the exposure-aggregated estimand \labelcref{eq:thetahat}, based on the observed-data influence functions.
The following theorem states the conditions under which the estimators \labelcref{esteq:nevobs,esteq:nyobs} satisfy
the desired asymptotic properties.

\begin{mnot}
    We use the standard big- and little-oh-p notation, where $X_n=O_p(r_n)$ means that $X_n/r_n$ is bounded in probability, and $X_n=o_p(r_n)$ means that $X_n/r_n\stackrel{p}{\rightarrow}0$, i.e., converges to zero in probability.
\end{mnot}

\begin{thm} \label{thm:remainder_obs} Let \cref{ass:positivity,ass:pos_censoring} be satisfied.
\begin{itemize}
    \item[(i)] Let $\ATTnevhat$ be as in \labelcref{esteq:nevobs}, where $\omega_g^{n e v}(Z;\widehat\Q)$, $\widehat m_{t,g,\delta}^{n e v}(X;\widehat\Q)$, defined by \labelcref{eq:Q_m_nev,eq:Q_omega_nev}, $\widehat\lambda(r,\F{r})$, $\widehat\P\left[G_g\mid \F{r}\right]$, defined by \labelcref{eq:meanG_Fr}, and $\widehat\P\left[\IFcheckastnev{\widehat\Q}\mid \F{r}\right]$, defined by \labelcref{eq:est_meanIF_nev_Fr} for $r=2,\dots,\tau$, are consistent estimators. Suppose that at least one of the following conditions hold.
    \begin{itemize}
        \item[a.] (Sample-splitting) The estimators, $\widehat\omega_g^{n e v}(Z;\widehat\Q)$, $\widehat m_{t,g,\delta}^{n e v}(X;\widehat\Q)$, $\widehat\lambda(r,\F{r}),$ and, the conditional mean estimators, $\widehat\P\left[G_g\mid \F{r}\right]$, and  $\widehat\P\left[\IFcheckastnev{\widehat\Q}\mid \F{r}\right]$, for $r=2,\dots,\tau$, are obtained from a sample independent of the one used to obtain $\ATTnevhat$.
        \item[b.] (Donsker condition) The quantities,
        \begin{align*}
        &\frac{C_g}{\Krhat{g}{}}G_g-\sum_{r=2}^{g}\frac{C_r-\left(1-\widehat\lambda(r,\F{r})\right)C_{r-1}}{\Krhat{r}{}}\widehat\P\left[G_g\mid \F{r}\right],\\
            &\frac{C_\tau}{\Krhat{\tau}{}}\IFcheckastnev{\widehat\Q}-\sum_{r=2}^{\tau}\frac{C_r-\left(1-\widehat\lambda(r,\F{r})\right)C_{r-1}}{\Krhat{r}{}}\widehat\P\left[\IFcheckastnev{\widehat\Q}\mid \F{r}\right],
        \end{align*}
    fall within a $\Q$-Donsker class with probability approaching one.
    \end{itemize}
    Finally, if the quantities
    \begin{align}
        &\Q\left[\left(\omega_g^{n e v}(Z)-\omega_g^{n e v}(Z;\widehat\Q)\right)^2\right]^{1/2}\Q\left[\left(m_{t,g,\delta}^{n e v}(X)-m_{t,g,\delta}^{n e v}(X;\widehat\Q)\right)^2\right]^{1/2},\label{eq:remainder_m_omega_nev}\\
        &\Q\left[\frac{C_{r-1}\left(\widehat\lambda(r,\F{r})-\lambda(r,\F{r})\right)^2}{\Krhat{r}{}^2}\right]^{1/2}\Q\left[\left(\P\left[G_g\mid \F{r}\right]-\widehat\P\left[G_g\mid \F{r}\right]\right)^2\right]^{1/2},\notag\\
        &\Q\left[\frac{C_{r-1}\left(\widehat\lambda(r,\F{r})-\lambda(r,\F{r})\right)^2}{\Krhat{r}{}^2}\right]^{1/2}\notag\\
&\times\Q\left[\left(\P\left[\IFcheckastnev{\widehat\Q}\mid \F{r}\right]-\widehat\P\left[\IFcheckastnev{\widehat\Q}\mid \F{r}\right]\right)^2\right]^{1/2},\text{ }r=2,\dots,\tau
    \end{align}
    are $o_p(n^{-1/2})$, then it follows that
    $$\sqrt{n}\left(\ATTnevhat-\ATTnev{(\Q)}\right)=\sqrt{n}\Qn\left[\IFnev{\Q}{\ATTnev{}}\right]+o_p(1).$$
    
    \item[(ii)] Let $\ATTnyhat$ be as in \labelcref{esteq:nyobs}, where $\omega_{s,g,\delta}^{n y}(Z;\widehat\Q)$, $m_{s,\delta}^{n y}(X;\widehat\Q)$, for $s=g-\delta,\dots,t$, defined by \labelcref{eq:Q_m_ny,eq:Q_omega_ny}, $\widehat\lambda(r,\F{r})$, $\widehat\P\left[G_g\mid \F{r}\right]$, defined by \labelcref{eq:meanG_Fr}, and, $\widehat\P\left[\IFcheckastny{\widehat\Q}\mid \F{r}\right]$ defined by \labelcref{eq:est_meanIF_ny_Fr} for $r=2,\dots,t+\delta$, are consistent estimators. Suppose that at least one of the following conditions hold.
    \begin{itemize}
        \item[a.] (Sample-splitting) The estimators, $\omega_{s,g,\delta}^{n y}(Z;\widehat\Q)$, $m_{s,\delta}^{n y}(X;\widehat\Q)$, for $s=g-\delta,\dots,t$, $\widehat\lambda(r,\F{r})$, and, the conditional mean estimators,  $\widehat\P\left[G_g\mid \F{r}\right]$, and $\widehat\P\left[\IFcheckastny{\widehat\Q}\mid \F{r}\right]$, for $r=2,\dots, t+\delta$, are obtained from a sample independent of the one used to obtain $\ATTnyhat$.
        \item[b.] (Donsker condition) The quantities,
        \begin{align}
        &\frac{C_{g}}{\Krhat{g}{}}G_g-\sum_{r=2}^{g}\frac{C_r-\left(1-\widehat\lambda(r,\F{r})\right)C_{r-1}}{\Krhat{r}{}}\widehat\P\left[G_g\mid \F{r}\right],\\
            &\frac{C_{t+\delta}}{\Krhat{t+\delta}{}}\IFcheckastny{\widehat\Q}-\sum_{r=2}^{t+\delta}\frac{C_r-\left(1-\widehat\lambda(r,\F{r})\right)C_{r-1}}{\Krhat{r}{}}\widehat\P\left[\IFcheckastny{\widehat\Q}\mid \F{r}\right],
        \end{align}
       fall within a $\Q$-Donsker class with probability approaching one.
    \end{itemize}
    Finally, if the quantities
    \begin{align}
        &\Q\left[\left(\omega_{s,g,\delta}^{n y}(Z)-\omega_{s,g,\delta}^{n y}(Z;\widehat\Q)\right)^2\right]^{1/2}\Q\left[\left(m_{s,\delta}^{n y}(X)-m_{s,\delta}^{n y}(X;\widehat\Q)\right)^2\right]^{1/2},\text{ for }s=g-\delta,\dots,t\label{eq:remainder_m_omega_ny}\\
        &\Q\left[\frac{C_{r-1}\left(\widehat\lambda(r,\F{r})-\lambda(r,\F{r})\right)^2}{\Krhat{r}{}^2}\right]^{1/2}\Q\left[\left(\P\left[G_g\mid \F{Z}\right]-\widehat\P\left[G_g\mid \F{Z}\right]\right)^2\right]^{1/2}\notag\\
        &\Q\left[\frac{C_{r-1}\left(\widehat\lambda(r,\F{r})-\lambda(r,\F{r})\right)^2}{\Krhat{r}{}}\right]^{1/2}\notag\\
        &\times\Q\left[\left(\P\left[\IFcheckastny{\widehat\Q}\mid \F{Z}\right]-\widehat\P\left[\IFcheckastny{\widehat\Q}\mid \F{Z}\right]\right)^2\right]^{1/2},\text{ for }r=2,\dots,\tau\notag
    \end{align}
    are $o_p(n^{-1/2})$, then it follows that
    $$\sqrt{n}\left(\ATTnyhat-\ATTny{(\Q)}\right)=\sqrt{n}\Qn\left[\IFny{\Q}{\ATTny{(\Q)}}\right]+o_p(1).$$
\end{itemize}
\end{thm}
\begin{rmk}
The structure of the remainder terms of \Cref{thm:remainder_obs} above suggests a form of rate double robustness. In particular, the remainder term is $o_p(n^{-1/2})$ if
\begin{itemize}
    \item[] either the outcome model $\widehat m$ or the propensity score model $\widehat\omega$ is correctly specified (this is the usual rate double robustness of the full-data estimators; see \Cref{thm:remainder_full} in the Appendix)
\end{itemize}
\textit{and}
\begin{itemize}
    \item[] either the censoring hazard $\widehat\lambda$ or the conditional probability $\widehat\P\left[\hspace{1mm}\cdot\mid \F{r}\right]$ is correctly specified.
\end{itemize}
\end{rmk}

As a result of \Cref{thm:remainder_obs}, the asymptotic variance of the estimators, $\widehat\psi^{i}_{t,g,\delta}$ defined in \labelcref{esteq:nevobs,esteq:nyobs} for $i\in\{nev,ny\}$, can be
estimated by the sample variance of the efficient influence functions \cref{EIFobs:nev,EIFobs:ny} following the recipe
below.
\begin{itemize}
    \item[1)] Obtain estimates of the nuisance functions,
    \begin{align*}
        \omega_g^{nev}(Z;\widehat\Q), \text{ and } m_{t,g,\delta}^{nev}(X;\widehat\Q),\text{ or }\omega_{s,g,\delta}^{ny}(Z;\widehat\Q), \text{ and } m_{s,\delta}^{ny}(X;\widehat\Q), 
    \end{align*}
    as defined in \labelcref{eq:Q_omega_nev,eq:Q_omega_ny,eq:Q_m_nev,eq:Q_m_ny}, and estimates $\widehat\Q\left[G_g\right]$ of $\E\left[G_g\right]$ as defined in \labelcref{eq:QhatG_g},
    and $\widehat\lambda(r,\F{r})$ leading to $\Krhat{r}{}=\prod_{i=2}^r\left(1-\widehat\lambda(i,\F{i})\right)$, and finally,
    \begin{align*}
        \widehat\P\left[\check\varphi^{\ast,i}_{t,g,\delta}(Z;\widehat\Q)\mid \F{r}\right]\text{ and }\widehat\P\left[G_g\mid \F{r}\right],
    \end{align*}
    as defined in \labelcref{eq:meanG_Fr,eq:est_meanIF_ny_Fr,eq:est_meanIF_nev_Fr}.
    \item[2)] Obtain estimates of the target parameter as defined in \labelcref{esteq:nevobs,esteq:nyobs}.
    \item[3)] Estimate the variances of $\widehat\psi^{i}_{t,g,\delta}$ by
    \begin{align}\widehat\Var(\widehat\psi^{i}_{t,g,\delta})=\hspace{1mm}&\frac{1}{n}\Qn\left[\varphi(\C,\F{\C};\widehat\Q,\widehat\psi^{i}_{t,g,\delta})^2\right]\notag\\
        =\hspace{1mm}&\frac{1}{n}\frac{1}{\widehat\Q\left[G_g\right]}\Qn\Bigg[\bigg(\frac{C_\tau}{\Krhat{\tau}{}}\left\{\check\varphi^{\ast,i}_{t,g,\delta}(Z;\widehat\Q)-G_g\widehat\psi^{i}_{t,g,\delta}\right\}\notag\\&-\sum_{r=2}^{\tau}\frac{C_r-\big(1-\widehat\lambda(r,\F{r})\big)C_{r-1}}{\Krhat{r}{}}\left\{\widehat\P\left[\check\psi^{\ast,i}_{t,g,\delta}(Z;\widehat\Q)\mid \F{r}\right]\hspace{-1mm}-\widehat\P\left[G_g\mid \F{r}\right]\widehat\varphi^{i}_{t,g,\delta}\right\}\hspace{-1mm}\bigg)^2\Bigg].\label{eq:var_obs}
        \end{align}

\end{itemize}
Similarly, confidence intervals for $\widehat\varphi^{i}_{t,g,\delta}$ can be constructed as $\widehat\varphi^{i}_{t,g,\delta}\pm z_{1-\alpha/2}\sqrt{\widehat\Var(\widehat\varphi^{i}_{t,g,\delta})}$, where $z_{1-\alpha/2}$ is
the $1-\alpha/2$'th quantile of a standard normal distribution.
\begin{rmk}
    We observe that even though the estimation of the target parameters as defined in \labelcref{esteq:nevobs,esteq:nyobs} does not require the estimation of $\E\left[G_g\right]$, estimation of their variances does. 
\end{rmk}
The inference and asymptotic properties of the exposure-aggregated estimator \labelcref{eq:thetahat} follow by combining three ingredients: observations on product estimators; the established inference for $\widehat\psi_{g+e,g,\delta}$ in \Cref{thm:remainder_obs}; and the inference for $\betahat$ established in the proof of the following theorem.

Since our estimand is a sum of products of estimands, $\betaobs$, and $\ATTiobs$, we will develop inference for each of the products considering a general product estimator as follows. 
\begin{align*}
\sqrt{n}\left(\widehat\theta_e^{i}-\theta_e^{i}\right)=\hspace{1mm}&\sum_{g\in\barG}\sqrt{n}\left(\betahat\ATTiobshat- \betaobs\ATTiobs\right)\\
=\hspace{1mm}&\sum_{g\in\barG}\Bigg\{ \sqrt{n}\left(\betahat-\betaobs\right)\ATTiobs+\sqrt{n}\left(\ATTiobshat-\ATTiobs\right)\betaobs\\& + \frac{1}{\sqrt{n}}\sqrt{n}\left(\betahat-\betaobs\right) \sqrt{n}\left(\ATTiobshat-\ATTiobs\right)\Bigg\}.
\end{align*}
Thus, since we have established under which conditions, $$\sqrt{n}\left(\ATTiobshat-\ATTiobs\right)=\sqrt{n}\Qn\left[\varphi_{g+e,g,\delta}^{i}(\C,\F{\C};\Q,\ATTiobs)\right]+ o_p(1)$$ for each $i\in\{nev,ny\}$ in \Cref{thm:remainder_obs}, if we can show that $$\sqrt{n}\left(\betahat-\betaobs\right)=\Qn\left[\IFobsbeta{\betaobs}\right] +o_p(1),$$ it follows that
\begin{align*}
    &\sqrt{n}\left(\widehat\theta_e^{i}-\theta_e^{i}\right)\\=\hspace{1mm}&\sum_{g\in\barG}\Bigg\{\sqrt{n}\Qn\left[\IFobsbeta{\betaobs}\ATTiobs+\varphi_{g+e,g,\delta}^{i}(\C,\F{\C};\Q,\ATTiobs)\betaobs\right]+\frac{O_p(1)}{\sqrt{n}}\Bigg\}\\
    =\hspace{1mm}&\sqrt{n}\Qn\left[ \phi_e^{i}(\C,\F{\C};\Q, \betaobs,\ATTiobs)\right] + o_p(1).
\end{align*}
The details are provided in the following theorem.
\begin{thm}\label{thm:remainder_agg_obs} Suppose there exists $\varepsilon>0$ such that $\Krhat{r}{}>\varepsilon$ for each $r\in\{2,\dots,\tau\}$. The following assumptions are assumed for all $g\in\barG$.
\begin{itemize}
    \item[(i)] Let $\widehat\theta_{e}^{nev}=\sum_{g\in\barG}\betahat\widehat\psi_{g+e,g,\delta}^
    {nev}$, as defined in \labelcref{eq:thetahat}, where $\omega_g^{n e v}(Z;\widehat\Q)$, $\widehat m_{g+e,g,\delta}^{n e v}(X;\widehat\Q)$, defined by \labelcref{eq:Q_m_nev,eq:Q_omega_nev}, $\widehat\lambda(r,\F{r})$, $\widehat\P\left[G_g\mid \F{r}\right]$, defined by \labelcref{eq:meanG_Fr}, and $\widehat\P\left[\check\varphi^{\ast,nev}_{g+e,g,\delta}(Z;\widehat\Q)\mid \F{r}\right]$, defined by \labelcref{eq:est_meanIF_nev_Fr} for $r=2,\dots,\tau$, are consistent estimators. Suppose that at least one of the following conditions hold.
    \begin{itemize}
        \item[a.] (Sample-splitting) The estimators, $\widehat\omega_g^{n e v}(Z;\widehat\Q)$, $\widehat m_{g+e,g,\delta}^{n e v}(X;\widehat\Q)$, $\widehat\lambda(r,\F{r}),$ and, the conditional mean estimators, $\widehat\P\left[G_g\mid \F{r}\right]$, and $\widehat\P\left[\check\varphi^{\ast,nev}_{g+e,g,\delta}(Z;\widehat\Q)\mid \F{r}\right]$, for $r=2,\dots,\tau$, are obtained from a sample independent of the one used to obtain $\widehat\psi_{g+e,g,\delta}^{nev}$ and $\betahat$.
        \item[b.] (Donsker condition) The quantities,
        \begin{align*}
            &\frac{C_g}{\Krhat{g}{}}G_g-\sum_{r=2}^{g}\frac{C_r-\left(1-\widehat\lambda(r,\F{r})\right)C_{r-1}}{\Krhat{r}{}}\widehat\P\left[G_g\mid \F{r}\right],\\
        &\frac{C_\tau}{\Krhat{\tau}{}}\check\varphi^{\ast,nev}_{g+e,g,\delta}(Z;\widehat\Q)-\sum_{r=2}^{\tau}\frac{C_r-\left(1-\widehat\lambda(r,\F{r})\right)C_{r-1}}{\Krhat{r}{}}\widehat\P\left[\check\varphi^{\ast,nev}_{g+e,g,\delta}(Z;\widehat\Q)\mid \F{r}\right],
        \end{align*}
    fall within a $\Q$-Donsker class with probability approaching one.
    \end{itemize}
    Finally, if the quantities,
    \begin{align*}
        &\Q\left[\left(\omega_g^{n e v}(Z)-\omega_g^{n e v}(Z;\widehat\Q)\right)^2\right]^{1/2}\Q\left[\left(m_{g+e,g,\delta}^{n e v}(X)-m_{g+e,g,\delta}^{n e v}(X;\widehat\Q)\right)^2\right]^{1/2},\\
        &\Q\left[\frac{C_{r-1}\left(\widehat\lambda(r,\F{r})-\lambda(r,\F{r})\right)^2}{\Krhat{r}{}}\right]^{1/2}\Q\left[\left(\P\left[G_g\mid \F{r}\right]-\widehat\P\left[G_g\mid \F{r}\right]\right)^2\right]^{1/2},\\
        &\Q\left[\frac{C_{r-1}\left(\widehat\lambda(r,\F{r})-\lambda(r,\F{r})\right)^2}{\Krhat{r}{}}\right]^{1/2}\\
        &\times\Q\left[\left(\P\left[\check\varphi^{\ast,nev}_{g+e,g,\delta}(Z;\widehat\Q)\mid \F{r}\right]-\widehat\P\left[\check\varphi^{\ast,nev}_{g+e,g,\delta}(Z;\widehat\Q)\mid \F{r}\right]\right)^2\right]^{1/2},\text{ }r=2,\dots,\tau
    \end{align*}
    are $o_p(n^{-1/2})$, then it follows that
    $$\sqrt{n}\left(\widehat\theta_{e}^{nev}-\theta_{e}^{nev}(\Q)\right)=\sqrt{n}\Qn\left[\phi^{nev}_e(\C,\F{\C};\Q,\betaobs,\psi_{g+e,g,\delta}^{nev}) \right]+o_p(1).$$
    
    \item[(ii)] Let $\widehat\theta_{e}^{ny}=\sum_{g\in\barG}\betahat\widehat\psi_{g+e,g,\delta}^{ny}$, as defined in \labelcref{eq:thetahat}, where $\omega_{s,g,\delta}^{n y}(Z;\widehat\Q)$, $m_{s,\delta}^{n y}(X;\widehat\Q)$, for $s=g-\delta,\dots,g+e$, defined by \labelcref{eq:Q_m_ny,eq:Q_omega_ny}, $\widehat\lambda(r,\F{r})$, $\widehat\P\left[G_g\mid \F{r}\right]$, defined by \labelcref{eq:meanG_Fr}, and, $\widehat\P\left[\check\varphi^{\ast,ny}_{g+e,g,\delta}(Z;\widehat\Q)\mid \F{r}\right]$ defined by \labelcref{eq:est_meanIF_ny_Fr} for $r=2,\dots,t+\delta$, are consistent estimators. Suppose that at least one of the following conditions hold.
    \begin{itemize}
        \item[a.] (Sample-splitting) The estimators, $\omega_{s,g,\delta}^{n y}(Z;\widehat\Q)$, $m_{s,\delta}^{n y}(X;\widehat\Q)$, for $s=g-\delta,\dots,g+e$, $\widehat\lambda(r,\F{r})$, and the conditional mean estimators, $\widehat\P\left[G_g\mid \F{r}\right]$, and $\widehat\P\left[\check\varphi^{\ast,ny}_{g+e,g,\delta}(Z;\widehat\Q)\mid \F{r}\right]$, for $r=2,\dots, t+\delta$, are obtained from a sample independent of the one used to obtain $\widehat\psi_{g+e,g,\delta}^{ny}$ and $\betahat$.
        \item[b.] (Donsker condition) The quantities,
        \begin{align}
        &\frac{C_{g}}{\Krhat{g}{}}G_g-\sum_{r=2}^{g}\frac{C_r-\left(1-\widehat\lambda(r,\F{r})\right)C_{r-1}}{\Krhat{r}{}}\widehat\P\left[G_g\mid \F{r}\right],\\
            &\frac{C_{t+\delta}}{\Krhat{t+\delta}{}}\check\varphi^{\ast,ny}_{g+e,g,\delta}(Z;\widehat\Q)-\sum_{r=2}^{t+\delta}\frac{C_r-\left(1-\widehat\lambda(r,\F{r})\right)C_{r-1}}{\Krhat{r}{}}\widehat\P\left[\check\varphi^{\ast,ny}_{g+e,g,\delta}(Z;\widehat\Q)\mid \F{r}\right],
        \end{align}
        fall within a $\Q$-Donsker class with probability approaching one.
    \end{itemize}
    Finally, if the quantities,
    \begin{align}
        &\Q\left[\left(\omega_{s,g,\delta}^{n y}(Z)-\omega_{s,g,\delta}^{n y}(Z;\widehat\Q)\right)^2\right]^{1/2}\Q\left[\left(m_{s,\delta}^{n y}(X)-m_{s,\delta}^{n y}(X;\widehat\Q)\right)^2\right]^{1/2},\text{ for }s=g-\delta,\dots,t\\&\Q\left[\frac{C_{r-1}\left(\widehat\lambda(r,\F{r})-\lambda(r,\F{r})\right)^2}{\Krhat{r}{}}\right]^{1/2}\Q\left[\left(\P\left[G_g\mid \F{Z}\right]-\widehat\P\left[G_g\mid \F{Z}\right]\right)^2\right]^{1/2},\\
        &\Q\left[\frac{C_{r-1}\left(\widehat\lambda(r,\F{r})-\lambda(r,\F{r})\right)^2}{\Krhat{r}{}}\right]^{1/2}\\
        &\times\Q\left[\left(\P\left[\check\varphi^{\ast,ny}_{g+e,g,\delta}(Z;\widehat\Q)\mid \F{Z}\right]-\widehat\P\left[\check\varphi^{\ast,ny}_{g+e,g,\delta}(Z;\widehat\Q)\mid \F{Z}\right]\right)^2\right]^{1/2},\text{ for }r=2,\dots,\tau
    \end{align}
    are $o_p(n^{-1/2})$, then it follows that
    $$\sqrt{n}\left(\widehat\theta^{ny}_e-\theta^{ny}_e(\Q)\right)=\sqrt{n}\Qn\left[\phi^{ny}_e(\C,\F{\C};\Q,\betaobs,\psi_{g+e,g,\delta}^{nev})\right]+o_p(1).$$
\end{itemize}
\end{thm}

We follow the same recipe as previously to obtain estimates of the variance for this estimator:

\begin{itemize}
    \item[1)] Obtain estimates of the nuisance functions,
    \begin{align*}
        \omega_g^{nev}(Z;\widehat\Q), \text{ and } m_{t,g,\delta}^{nev}(X;\widehat\Q),\text{ or }\omega_{s,g,\delta}^{ny}(Z;\widehat\Q), \text{ and } m_{s,\delta}^{ny}(X;\widehat\Q), 
    \end{align*}
    as defined in \labelcref{eq:Q_omega_nev,eq:Q_omega_ny,eq:Q_m_nev,eq:Q_m_ny}, and estimates $\widehat\Q\left[G_h\right]$ of $\E\left[G_h\right]$ for all $h\in\barG$ as defined in \labelcref{eq:QhatG_g},
    and $\widehat\lambda(r,\F{r})$ leading to $\Krhat{r}{}=\prod_{i=2}^r\left(1-\widehat\lambda(i,\F{i})\right)$, and finally,
    \begin{align*}
        \widehat\P\left[\check\varphi^{\ast,i}_{t,g,\delta}(Z;\widehat\Q)\mid \F{r}\right]\text{ and }\widehat\P\left[G_h\mid \F{r}\right],
    \end{align*}
    as defined in \labelcref{eq:meanG_Fr,eq:est_meanIF_ny_Fr,eq:est_meanIF_nev_Fr}.
    \item[2)] Obtain estimates of the target parameter as defined in \labelcref{eq:thetahat}.
    \item[3)] Estimate the variance of $\widehat\theta_e^{i}$ by
    \begin{align}
        \widehat\Var(\widehat\theta_e^{i})=\frac{1}{n}\Qn\left[\phi_e^{i}(Z;\widehat\Q, \betahat,\ATTiobshat)^2\right].\label{eq:var_agg_full}
    \end{align}
\end{itemize}

\section{Simulations}\label{sec:sim}
We simulate data from the following setup that satisfy the assumptions \cref{ass:random,ass:consistency,ass:positivity,ass:anticipation,ass:irreversibility,ass:ny,ass:nev}. To illustrate the points regarding the importance of the time scale, we simulate data such that the assumptions are satisfied on the individual-specific time scale, time after index date/year, not calendar time.


We construct a setup where both versions of the parallel trends assumptions, that is, \cref{ass:nev,ass:ny}, hold simultaneously.
Let $U$ denote the latent variables, and assume that
$$
\begin{gathered}
U \sim \mathcal{N}_2\left(0, \Sigma_{u}\right),
\end{gathered}
$$
and $X=(L,W_{I-1})$ are baseline covariates, and $I$ is the individual specific index year, both are generated independently of $U$.
We let $L$ denote relevant demographic covariates, age at index, sex and socio economic status, and $W_{I-1}$ is the outcome history at baseline, i.e., the observed outcome at the latest time point before index. In our example, the index time is year of marriage, as we want to include people by the time of marriage and follow them for a fixed time period of 10 years or until they are censored.
We simulate potential outcomes from the distribution as follows.
$$
\begin{aligned}
& Y_{1}(0)=\alpha_{1}+\beta_{1} ^\top X+\rho_{2} U_{2}+\varepsilon_1, \quad \varepsilon_1 \sim \mathcal{N}\left(0, \sigma^{2}\right) \\
& Y_{t}(0)=\alpha_{t}+\beta_{t} ^\top X+\eta_t Y_{t-1}(0)+(1-\eta_t) \rho_{2} U_{2} + \varepsilon_t, \quad\varepsilon_t \sim \mathcal{N}\left(0, \sigma^{2}\right)\\
& Y_{t}(g)=Y_{t}(0)+\left\{\Psi_{t}(g)+\rho_{1t} U_{1}\right\}\cdot \mathds{1}(g \leq t+\delta),
\end{aligned}
$$
where $\varepsilon_t$ for $t=1,\dots,\tau$ are generated independently of each other and everything else. 
We observe that under this setup the true target parameter is given by
\begin{align*}
    \operatorname{ATT}(t,g)&=\E\left[Y_t(g)-Y_t(0)\mid G_g = 1\right]\\
    &=\E\left[\left\{\Psi_{t}(g)+\rho_{1t} U_{1}\right\}\cdot \mathds{1}(g \leq t+\delta)\mid G_g = 1\right],
\end{align*}
so if either $\rho_{1t}=0$ or $\E\left[U_1\mid G_g=1\right]=0$, we have $\operatorname{ATT}(t,g)=\Psi_t(g)$.

In this construction, satisfying the parallel trends assumption involves a trade-off governed by the parameter $\eta_t$, which determines the relative contributions of previous potential outcomes and the latent variable $U_2$. When $\eta_t = 0$, the model allows full flexibility in the confounding effect of $U_2$, but assumes that previous outcomes have no effect. Conversely, $\eta_t = 1$ implies that previous outcomes may affect the process while the confounding effect of $U_2$ is absent on the increment scale. Values $\eta_t \notin \{0,1\}$ are therefore introduced to avoid imposing either extreme assumption; that is, neither no confounding effect nor no effect of previous outcomes is assumed.
We will generate the observed outcomes relying on the consistency assumption, $Y_{t}=Y_{t}(0)+\sum_{g=2}^{t}\left(Y_{t}(g)-Y_{t}(0)\right) \cdot \mathds{1}\left(G=g\right)$ by \cref{ass:consistency}. 
Finally, we generate the treatment group variable, $G$, using a discrete-time hazard.

\begin{align*}
    \Pr\left(G=g\mid G\geq g, X, U \right)&=\text{expit}\left(a_{0} + a_1\log(g-1) + a_2(g-1)+a_3(g-1)^2 + a_4(g-1)^3+ b^\top X +\gamma^\top U\right)\\&=:h_g(X,U),\quad\text{for }g\in\{2,\dots,S-I+1\},\\
    \Pr\left(G=\infty\mid X,U\right)&=\prod_{g=2}^{S-I+1}\left[1-h_g(X,U)\right].
\end{align*}
The parameters are chosen such that the distribution resembles the observed distribution of divorces in Denmark (the black line). For reference, the observed proportion of never-divorced is around 65\%. 
\begin{center}
    \includegraphics[width = 10cm]{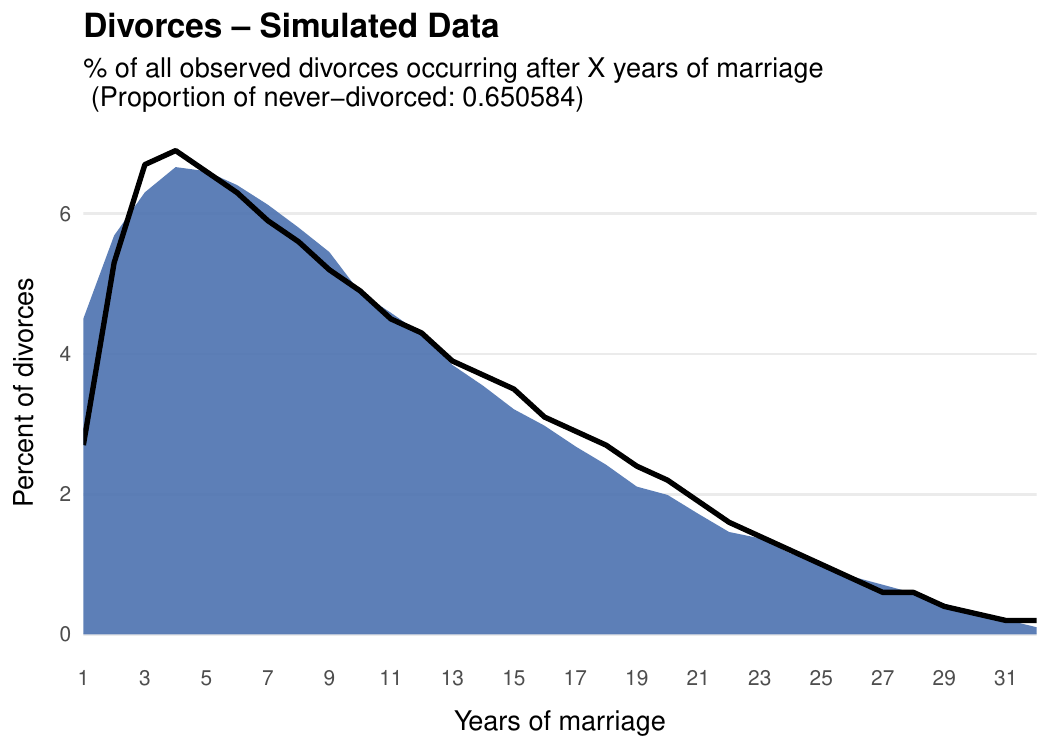}
\end{center}
The assumption of limited treatment anticipation, 
\cref{ass:anticipation} is fulfilled by construction, i.e., 
$$
\mathbb{E}\left[Y_{t}(g) \mid X, G=g\right]=\mathbb{E}\left[Y_{t}(0) \mid X, G=g\right] \quad \forall t<g-\delta.
$$
In the following, we will show why this setup guarantees parallel trends. We 
will show with proof by induction that both assumptions \cref{ass:nev,ass:ny} are satisfied.
$$
\begin{aligned}
\Delta Y_{2}(0) & =\alpha_{2}+\beta_{2}^\top X+(\eta_2-1) Y_{1}(0)+(1-\eta_2) \rho_{2} U_{2} +\varepsilon_2\\
& =\alpha_{2}+\beta_{2}^\top X+\varepsilon_2+(\eta_2-1)\left(\alpha_{1}+\beta_{1}^\top X+\varepsilon_1\right)
\end{aligned}
$$
so $\mathbb{E}\left[\Delta Y_{2}(0) \mid X,G=h\right]=\mathbb{E}\left[\Delta Y_{2}(0) \mid X, G=g\right]$ for any $g,h$, i.e., parallel trends hold for the first time point. Now, assume that the parallel trends assumptions hold for all $k=2,\dots, t-1$, that is,
$$\mathbb{E}\left[\Delta Y_{k}(0) \mid X,G=h\right]=\mathbb{E}\left[\Delta Y_{k}(0) \mid X, G=g\right],$$
for any $g,h$ and all $k=2,\dots,t-1$. We observe that 
\begin{align*}
Y_{t-1}(0)&=\Delta Y_{t-1}(0) + Y_{t-2}(0)=\Delta Y_{t-1}(0)+ \Delta Y_{t-2}(0)+Y_{t-3}(0)\\&=\cdots=\sum_{k=2}^{t-1}\Delta Y_k(0)+Y_1(0),    
\end{align*}
and
\begin{align*}
    (\eta_t-1) Y_{1}(0)+(1-\eta_t) \rho_{2} U_{2}&=(\eta_t-1)\left(\alpha_{1}+\beta_{1}^\top X+\varepsilon_1\right) + (\eta_t - 1)\rho_{2} U_{2} + (1-\eta_t)\rho_{2} U_{2}\\
    &=(\eta_t-1)\left(\alpha_{1}+\beta_{1}^\top X+\varepsilon_1\right).
\end{align*}
Hence
$$
\begin{aligned}
\Delta Y_{t}(0) & =\alpha_{t}+\beta_{t}^\top X+(\eta_t-1) Y_{t-1}(0)+(1-\eta_t) \rho_{2} U_{2} +\varepsilon_t\\
& =\alpha_{t}+\beta_{t}^\top X+(\eta_t-1) \sum_{k=2}^{t-1} \Delta Y_{k}(0)+(\eta_t-1) Y_{1}(0)+(1-\eta_t) \rho_{2} U_{2} +\varepsilon_t\\
&=\alpha_{t}+\beta_{t}^\top X+(\eta_t-1) \sum_{k=2}^{t-1} \Delta Y_{k}(0)+(\eta_t-1)\left(\alpha_{1}+\beta_{1}^\top X+\varepsilon_1\right)+\varepsilon_t,
\end{aligned}
$$
and 
\begin{align*}
    \E\left[\Delta Y_t(0) \mid X, G=h\right]=\hspace{1mm}&\alpha_{t}+\beta_{t}^\top X+(\eta_t-1) \sum_{k=2}^{t-1} \E\left[\Delta Y_{k}(0)\mid X, G=h\right]\\&+(\eta_t-1)\left(\alpha_{1}+\beta_{1}^\top X\right)\\
    =\hspace{1mm}&\alpha_{t}+\beta_{t}^\top X+(\eta_t-1) \sum_{k=2}^{t-1} \E\left[\Delta Y_{k}(0)\mid X, G=g\right]\\&+(\eta_t-1)\left(\alpha_{1}+\beta_{1}^\top X\right)\\
    =\hspace{1mm}&\E\left[\Delta Y_t(0) \mid X, G=g\right],
\end{align*}
for any $g,h$. 
Since the result holds for every treatment group $g$, it also holds for any mixture of treatment groups. In particular, the equality holds when conditioning on $D_{t+\delta}=0$, which establishes Assumption \ref{ass:ny}, and when conditioning on $G=\infty$, which establishes Assumption \ref{ass:nev}.
We conclude that assuming that parallel trends hold for all $k=2,\dots, t-1$,
implies that parallel trends also hold for time $t$,
hence the parallel trends assumption is satisfied by proof by induction.
Now, to simulate data resembling register data, we fix a calendar time period, for example 1995-2023, of length $S$ (e.g., $S=2023-1995+1=29$). For each individual, we sample an individual-specific index year, $I\in\{1,\dots,S\}$, with replacement. This corresponds to having a study population of individuals who were first time married between year 1995 and year 2023, both years included. Thus, the calendar index year is $1995 + I - 1$. We simulate the outcome history for time points, $s=0,\dots,I-1$, corresponding to calendar year from 1995 to the year before marriage, according to
\begin{align*}
    W_0&=\tilde\alpha_0 + \tilde\beta_0L+ \tilde\varepsilon_0\\
    W_s&=\tilde\alpha_s + \tilde\beta_sL + \tilde\eta_tW_{s-1} + \tilde\varepsilon_s, 
\end{align*}
where the $\tilde\varepsilon_s$'s are generated independently of each other and everything else. 
This construction assumes that the distribution of the outcome history mimics that of the untreated potential outcomes without dependence on unobserved confounders.
Next, we simulate the grouping variable $G$ using a discrete hazard as described above, with individual-specific support given by $\{2,\dots,S-I+1,\infty\}$. When $I$ denotes the calendar year of marriage, the individual-specific support is the set of possible durations of marriage that can be observed within the calendar period. For example, if $I=24$, corresponding to the calendar year of marriage being $1995+24-1=2018$, the individual is observed for at most five years. Consequently, we may observe $G=2,\dots, 6, \infty$, (since $29-24+1=6)$, where $G=g$ denotes divorce in year $g$ after marriage, which corresponds to a marriage length of one to five years, or no divorce is observed during the calendar period. We then simulate potential and observed outcomes for time points $s=I,\dots,S$, and for $g=2,\dots,S-I+1$ and $g=\infty$, as described above. We do not simulate potential outcomes for time points $s<I$, instead we assume that these are equal to the observed outcomes, $W_s$.

To generate the full unobservable data with uncensored (potential) outcomes on the individual-specific time scale, time after marriage, we simulate the index variable over the calendar window, 1995-2023, and generate (potential) outcomes into the future, year 2023 + $\tau = 2033$. This allows us to obtain outcomes, in particular, potential outcomes after administrative censoring. 

\subsection{Data Generating Processes}
We will consider four data generating processes for simulations: 
\begin{itemize}
    \item[](DGP1)\quad  $\Psi_{t}(g)=\begin{cases}0,&g>t+\delta\\ 0.2(e+\delta),&\text{otherwise}\end{cases},$ and $\rho_{1t}=0$ for all $t$.
    \item[](DGP2)\quad  $\Psi_{t}(g)=\begin{cases}0,&g>t+\delta\\ g+0.5(e + \delta),&e=t-g\end{cases},$ and $\rho_{1t}=0.7$ for all $t$.
    \item[](DGP3)\quad  $\Psi_{t}(g)=\begin{cases}0,&g>t+\delta\\ g+0.5(e + \delta),&\text{otherwise}\end{cases},$ and $\rho_{1t}=0$ for all $t$,
\end{itemize}
where $e=t-g$, hence the defining cases for $\Psi_{t}(g)£$ correspond to $e+\delta<0$ and $e+\delta\geq 0$.
We observe that DGP1 has no group heterogeneity as $\ATT{g+e}{g}=\Psi_{g+e}(g)=1.5(e + \delta)$ is independent of $g$. For each DGP, we will perform estimation under both parallel trends assumptions, using the full data efficient influence function and the observed data influence function. Additionally, for sample size $n = 100000$ we will use the full data efficient influence function to estimate the group-time average treatment effects and the exposure aggregated estimand \textit{on calendar time scale}. We expect this estimation to perform best and maybe actually work very well in DGP2 where there is no group heterogeneity, but to be biased under the other data generating mechanisms. It is worthwhile to note that even if estimation with calendar time scale data works well in DGP2, this is not an advocate for the indifference of time scales; if we believed there to be not group heterogeneity, we should not opt for these methods. The reason to only estimate on calendar time scale for the very large sample size is that we need positivity on both time scales, and this is difficult to ensure with smaller sample sizes.

\subsection{Results}



\subsubsection{Results for DGP1}
\begin{table}[H]
 \caption{Parallel trends based on the not-yet-treated.\label{long}}
 \renewcommand{\arraystretch}{2}
 \input{table_DGP2_ny_t_geq_g_minus_delta.tex}

\end{table}

\begin{table}[H]
 \caption{Parallel trends based on the never-treated.\label{long}}
 \renewcommand{\arraystretch}{2}
 \input{table_DGP2_nev_t_geq_g_minus_delta.tex}

\end{table}

\begin{table}[H]
 \caption{Group-time treatment effect estimates for $g>t+\delta$.\label{long}}
 \renewcommand{\arraystretch}{2}
 \input{table_DGP2_t_less_g_minus_delta}

\end{table}

\begin{table}[H]
 \caption{Exposure-aggregated estimand -- comparing time scales.\label{long}}
 \renewcommand{\arraystretch}{2}
 \input{table_DGP2_calendar.tex}

\end{table}

\subsubsection{Results for DGP2}
\begin{table}[H]
 \caption{Parallel trends based on the not-yet-treated.\label{long}}
 \renewcommand{\arraystretch}{2}
 \input{table_DGP3_ny_t_geq_g_minus_delta.tex}

\end{table}

\begin{table}[H]
 \caption{Parallel trends based on the never-treated.\label{long}}
 \renewcommand{\arraystretch}{2}
 \input{table_DGP3_nev_t_geq_g_minus_delta.tex}

\end{table}

\begin{table}[H]
 \caption{Group-time treatment effect estimates for $g>t+\delta$.\label{long}}
 \renewcommand{\arraystretch}{2}
 \input{table_DGP3_t_less_g_minus_delta}

\end{table}

\begin{table}[H]
 \caption{Exposure-aggregated estimand -- comparing time scales.\label{long}}
 \renewcommand{\arraystretch}{2}
 \input{table_DGP3_calendar.tex}

\end{table}

\subsubsection{Results for DGP3}
\begin{table}[H]
 \caption{Parallel trends based on the not-yet-treated.\label{long}}
 \renewcommand{\arraystretch}{2}
 \input{table_DGP4_ny_t_geq_g_minus_delta.tex}

\end{table}

\begin{table}[H]
 \caption{Parallel trends based on the never-treated.\label{long}}
 \renewcommand{\arraystretch}{2}
 \input{table_DGP4_nev_t_geq_g_minus_delta.tex}

\end{table}

\begin{table}[H]
 \caption{Group-time treatment effect estimates for $g>t+\delta$.\label{long}}
 \renewcommand{\arraystretch}{2}
 \input{table_DGP4_t_less_g_minus_delta}

\end{table}

\begin{table}[H]
 \caption{Exposure-aggregated estimand -- comparing time scales.\label{long}}
 \renewcommand{\arraystretch}{2}
 \input{table_DGP4_calendar.tex}

\end{table}




\printbibliography

\section{Appendix}\label{sec:appendix}

\subsection{Proofs for \Cref{sec:identification}}
\begin{proof}[Proof of \Cref{thm:identification:censoring}]
Consider $t\geq g - \delta$. 
The tower property of conditional expectation allows us to use the identification assumptions on the conditional expectation. We add and subtract the untreated potential outcome at time point $g-\delta-1$, as this is the most recent time point where untreated potential outcomes are observed for group $g$.
\begin{align}
    \ATT{g}{t} &\stackrel{\hspace{5.5mm}}{=}\E\left[\E\left[Y_{t}(g)-Y_{t}(0) \mid X, G_{g}=1\right]\mid G_{g}=1\right]\notag\\
    &\stackrel{\hspace{5.5mm}}{=} \E\left[\E\left[Y_{t}(g)-Y_{g-\delta-1}(0)-(Y_{t}(0)-Y_{g-\delta-1}(0)) \mid X, G_{g}=1\right]\mid G_g = 1\right] \notag\\
    &\stackrel{\labelcref{ass:anticipation}}{=}\E\left[Y_{t}(g)-Y_{g-\delta-1}(g) \mid G_{g}=1\right]-\E\left[\E\left[Y_{t}(0)-Y_{g-\delta-1}(0) \mid X, G_g=1\right]\mid G_g = 1\right] \notag\\
    &\stackrel{\labelcref{ass:consistency}}{=}\E\left[Y_{t}-Y_{g-\delta-1} \mid G_{g}=1\right]-\E\left[\E\left[Y_{t}(0)-Y_{g-\delta-1}(0) \mid X, G_g=1\right]\mid G_g = 1\right],\label{eq:ATT_identification}
\end{align}
which leaves us with the conditional expectation that is to be identified using one of the parallel trends assumptions.\\
(i): Assume parallel trends based on the never-treated, \labelcref{ass:nev}, and let $t\leq \tau - \delta$. Then
\begin{align*}
\E\left[Y_{t}(0)-Y_{g-\delta-1}(0) \mid X, G_g=1\right]&\stackrel{\hspace{5.5mm}}{=}\sum_{s=g-\delta}^t\E\left[ \Delta Y_s(0) \mid X, G_g=1\right]\\
&\stackrel{\hspace{5.5mm}}{=}\sum_{s=g-\delta}^t\E\left[ \Delta Y_s(0) \mid X, B=1\right]\\
&\stackrel{\hspace{5.5mm}}{=}\E\left[Y_{t}(0)-Y_{g-\delta-1}(0) \mid X, B=1\right]\\
&\stackrel{\labelcref{ass:consistency}}{=}\E\left[Y_{t}-Y_{g-\delta-1} \mid X, B=1\right] = m_{t, g, \delta}^{n e v}(X),
\end{align*}
thus, the target parameter can be identified as
\begin{align*}
    \ATT{g}{t} &=\E\left[Y_{t}-Y_{g-\delta-1} \mid G_{g}=1\right]-\E[\E\left[Y_{t}-Y_{g-\delta-1} \mid X, B=1\right] \mid G_{g}=1] \\
& =\E\left[Y_{t}-Y_{g-\delta-1}-m_{t, g, \delta}^{n e v}(X)\mid G_g=1\right] =\ATTastnev.
\end{align*} For the rest of this proof, we will write $\Y=\Ytgdelta$ to simplify notation. We observe that
\begin{align*}
    \ATTastnev{}&=\E_P\left[\Y-\E_P\left[\Y\mid X, B=1\right]\mid G_g=1\right]\\
    &=\frac{\E_P\left[G_g\Y\right]}{\E_P\left[G_g\right]}-\frac{\E_P\left[G_g\E_P\left[\frac{B\Y}{\E_P\left[B\mid X\right]}\mid X\right]\right]}{\E_P\left[G_g\right]}.
\end{align*}
Let $m=\max(t,g)$. Under the assumption of independent censoring \labelcref{ass:indepcensoring}, we have,
\begin{align*}
    \frac{\E_P\left[G_g\Y\right]}{\E_P\left[G_g\right]}=\frac{\E_{P,R}\left[\frac{C_mG_g\Y}{\varpi_{R}\left(m,\F{m}\right)}\right]}{\E_{P,R}\left[\frac{C_gG_g}{\varpi_{R}\left(g,\F{g}\right)}\right]},
\end{align*}
and similarly,
\begin{align*}
    \E_P\left[\frac{G_g}{\E_P\left[G_g\right]}E_P\left[\Y\mid X, B=1\right]\right]=\E_{P,R}\left[\frac{\frac{C_gG_g}{\varpi_{R}\left(g,\F{g}\right)}}{\E_{P,R}\left[\frac{C_gG_g}{\varpi_{R}\left(g,\F{g}\right)}\right]}\frac{\E_{P,R}\left[\frac{C_\tau B\Y}{\varpi_{R}\left(\tau,\F{\tau}\right)}\mid X\right]}{\E_{P,R}\left[\frac{C_\tau B}{\varpi_{R}\left(\tau,\F{\tau}\right)}\mid X\right]}\right].
\end{align*}
(ii): Assume parallel trends based on the not-yet-treated, \labelcref{ass:ny}, and let $t<\bar g - \delta$. Then
\begin{align*}
\E\left[Y_{t}(0)-Y_{g-\delta-1}(0) \mid X, G_g=1\right]&=\sum_{s=g-\delta}^t\E\left[ \Delta Y_s(0) \mid X, G_g=1\right]\\
&=\sum_{s=g-\delta}^t\E\left[ \Delta Y_s(0) \mid X, D_{s+\delta}=0\right].\label{id:ny}
\end{align*}
We note that being not yet treated by time $s + \delta$, that is, $D_{s+\delta}=0$, implies that either you are never treated, $B=1$, or you are treated for the first time at some time point, $h>s+\delta$, that is, the law of total probability implies that
\begin{align}
    \E\left[ \Delta Y_s(0) \mid X, D_{s+\delta}=0\right]=\hspace{1mm}&\sum_{h=s+\delta+1}^\tau\E\left[ \Delta Y_s(0) \mid X, G_h=1\right]\P(G_h=1|X,D_{s+\delta}=0) \\
    &+ \E\left[ \Delta Y_s(0) \mid X, B=1\right]\P(B=1|X,D_{s+\delta}=0).\label{eq:lawoftotalprob}
\end{align}
For the case of being never treated, we observe that $\E\left[ \Delta Y_s(0) \mid X, B=1\right]=\E\left[ \Delta Y_s \mid X, B=1\right]$ by consistency; therefore, it remains to consider the case that you are treated for the first time at time $h>s + \delta$, that is, $G_h=1$. Then since $s<h-\delta$, we obtain
\begin{align*}
    \E\left[\Delta Y_s(0) \mid X, G_h=1\right]&\stackrel{\labelcref{ass:consistency}}{=}\E\left[\Delta Y_s - \sum_{g=2}^\tau\left(\Delta Y_s(g)-\Delta Y_s(0)\right)G_g \mid X, G_h=1\right]\\
    &\stackrel{\hspace{5.5mm}}{=}\E\left[\Delta Y_s - \left(\Delta Y_s(h)-\Delta Y_s(0)\right)\mid X, G_h=1\right]\\
    &\stackrel{\labelcref{ass:anticipation}}{=}\E\left[\Delta Y_s\mid X, G_h=1\right].
\end{align*}
Thus, following \labelcref{eq:lawoftotalprob}, we conclude that $\E\left[ \Delta Y_s(0) \mid X, D_{s+\delta}=0\right]=\E\left[ \Delta Y_s \mid X, D_{s+\delta}=0\right]=m_{s,\delta}^{ny}(X)$, and
\begin{align*}
    \E\left[Y_{t}(0)-Y_{g-\delta-1}(0) \mid X, G_{g}=1\right]=\sum_{s=g-\delta}^tm_{s,\delta}^{ny}(X),
\end{align*}
hence by \eqref{eq:ATT_identification},
\begin{align*}
    \ATT{g}{t}
    &=\E\left[\E\left[Y_{t}-Y_{g-\delta-1}\mid X, G_g=1\right]-\sum_{s=g-\delta}^tm_{s, \delta}^{n y}(X)\mid G_g=1\right]\\
    &=\E\left[Y_{t}-Y_{g-\delta-1}-\sum_{s=g-\delta}^tm_{s, \delta}^{n y}(X)\mid G_g=1\right]=\ATTastny.
\end{align*}
Now, it follows analogously to (i) using the assumption of independent censoring \cref{ass:indepcensoring} that
\begin{align*}
    \ATTastny=\hspace{1mm}&\E_P\left[\Y-\E_P\left[\Y\mid X,D_{s+\delta}=0\right]\mid G_g=1\right]\\
    =\hspace{1mm}&\E_P\left[\frac{G_g}{\E_P[G_g]}\Y\right]-\sum_{s=g-\delta}^t\E_P\left[\frac{G_g}{\E_P[G_g]}\E_P\left[\Delta Y_s\mid X,D_{s+\delta}=0\right]\right]\\
    =\hspace{1mm}&\frac{\E_{P,R}\left[\frac{C_mG_g\Y}{\varpi_{R}\left(m,\F{m}\right)}\right]}{\E_{P,R}\left[\frac{C_gG_g}{\varpi_{R}\left(g,\F{g}\right)}\right]}\\&-\sum_{s=g-\delta}^t\E_{P,R}\left[\frac{C_gG_g}{\E_{P,R}\left[\frac{C_gG_g}{\varpi_{R}\left(g,\F{g}\right)}\right]}\E_{P,R}\left[\frac{C_{s+\delta}(1-D_{s+\delta})\Delta Y_s}{\varpi_{R}\left(s+\delta,\F{s+\delta}\right)\E_{P,R}\left[\frac{C_{s+\delta}(1-D_{s+\delta}])}{\varpi_{R}\left(s+\delta,\F{s+\delta}\right)}\mid X\right]}\mid X\right]\right].
\end{align*}
\end{proof}

\subsection{Proofs for \Cref{sec:EstwithCensoring}}
As we will be referring to properties of (conditional) expectations with binary random variables many times in the following, we have gathered some results in the following remark.
\begin{rmk}\label{rmk:expectation} For any three random variables, $X,Y,A$, where $A$ is binary, $A\in\{0,1\}$, we have
\begin{itemize}
    \item[(i)] $\E\left[\frac{A}{\E[A]} Y\right]=\E\left[\frac{Y}{\E[A]} \mid A=1\right] \Pr(A=1)=\E[Y \mid A=1]$.
    \item[(ii)] By the law of iterated expectation,
$$
\E[AY \mid X]=\E[\E[A Y \mid X, A] \mid X]=\E[A\E[Y \mid X,A=1] \mid X]=\E[A \mid X] \E[Y \mid X,A=1].
$$
\end{itemize}
\end{rmk}

The following presents and proves a series of lemmas needed for the observed data influence function calculations.

\begin{lem}\label{lem:sum}For every $2\leq t_1<t_2\leq\tau$, we have
\begin{align*}
    &\sum_{r=t_1}^{t_2}\frac{C_r-\E\left[C_r\mid C_{r-1}=1,\F{r}\right]C_{r-1}}{\Kr{r}{}}=\frac{C_{t_2}}{\varpi(t_2,\F{t_2})}-\frac{C_{t_1-1}}{\varpi(t_1-1,\F{t_1-1})}.
\end{align*}
\end{lem}
\begin{proof}[Proof of \Cref{lem:sum}]
We observe that by the representation of $\Kr{r}{}=\prod_{i=2}^r\E\left[C_i\mid C_{i-1}=1,\F{i}\right]$,
\begin{align*}
    &\sum_{r=t_1}^{t_2}\frac{C_r-\E\left[C_r\mid C_{r-1}=1,\F{r}\right]C_{r-1}}{\Kr{r}{}}\\
    =\hspace{1mm}&\sum_{r=t_1}^{t_2}\left(\frac{C_r}{\Kr{r}{}}-\frac{C_{r-1}}{\varpi(r-1,\F{r-1})}\right)=\frac{C_{t_2}}{\varpi(t_2,\F{t_2})}-\frac{C_{t_1-1}}{\varpi(t_1-1,\F{t_1-1})}.
\end{align*}
\end{proof}

\begin{lem} \label{lem:obsdataIF} Let $f(\F{t+1})$ be a function of the full data which does not depend on the distribution, $P$, and which only depends on data available up to time $t$. Under the assumption of independent censoring, \cref{ass:indepcensoring}, the estimand $\psi^*(P)=\E_P\left[f\left(\F{t+1}\right)\right]$ has a representation depending only on the observed data distribution, $Q_{P,R}$, and under the nonparametric model, the observed data influence function is given by
    \begin{align}
        \varphi_t(\C,\F{\C};Q_{P,R})=\hspace{1mm}&\frac{C_{t}}{\varpi_R(t,\F{t})}\varphi_t^*(Z;P)\\&-\sum_{r=2}^{t}\frac{C_r-\E_R\left[C_r\mid C_{r-1}=1,\F{r}\right]C_{r-1}}{\varpi_R(r,\F{r})}\E_P\left[\varphi_t^*(Z;P)\mid \F{r}\right],
    \end{align}
    where $\varphi^*(Z;P)=f\left(\F{t+1}\right)-\E_P\left[f\left(\F{t+1}\right)\right]$ is the full data influence function.
\end{lem}
\begin{proof}[Proof of \Cref{lem:obsdataIF}] We wish to find a representation of the estimand, $\psi^*(P)=\E_{P}\left[f\left(\F{t+1}\right)\right]$, that only depends on the observed data distribution in order to derive the observed data efficient influence function under the nonparametric model. We will see that the observed data influence function has the specific form, thus, we will begin by deriving the full data influence function. Let $\{P_\varepsilon\}_{\varepsilon\in\mathbb{R}}$ be a parametric submodel satisfying $\{P_\varepsilon\}_{\varepsilon\in\mathbb{R}}\subseteq\mathcal{P}$ and $P_\varepsilon\big|_{\varepsilon=0}=\P$, the true probability distribution of the full data $Z$. It is easy to see that
    \begin{align*}
        \frac{\partial}{\partial\varepsilon}\psi^*(P_\varepsilon)\Big|_{\varepsilon=0}&=\int f\left(\Fz{t+1}\right)S_\varepsilon(z)d\P(z)=\int\left(f\left(\Fz{t+1}\right)-\E_{\P}\left[f\left(\F{t+1}\right)\right]\right)S_\varepsilon(z)d\P(z),
    \end{align*}
    which gives us the full data influence function. Now, since $f\left(\F{t+1}\right)$ depends only on data available up to time $t$, we can write
    \begin{align*}
\psi^*(P)=\E_P\left[f\left(\F{t+1}\right)\right]=\E_{P,R}\left[\frac{C_t}{\varpi_R(t,\F{t})}f\left(\F{t+1}\right)\right]=\colon\psi(Q_{P,R}),
    \end{align*}
    using \cref{ass:indepcensoring}. We let $(c,\Fz{c})$ denote a realization of the observed data, $(\C=c,\F{\C}=\Fz{c})$ and consider a parametric submodel, $\{Q_\varepsilon(c,\Fz{c})\}_{\varepsilon\in\mathbb{R}}=\{Q_{P_\varepsilon,R_\varepsilon}(c,\Fz{c})\}_{\varepsilon\in\mathbb{R}}$, induced by parametric submodels, $\{P_\varepsilon\}_{\varepsilon\in\mathbb{R}}$ and $\{R_\varepsilon\}_{\varepsilon\in\mathbb{R}}$, satisfying that $\{Q_\varepsilon\}_{\varepsilon\in\mathbb{R}}\subseteq\mathcal{Q}$ and $Q_\varepsilon(c,\Fz{c})\Big|_{\varepsilon=0}=\Q(c,\Fz{c})$, where $\Q(c,\Fz{c})=\Q_{\P,\R}(c,\Fz{c})$ denotes the true probability distribution of the observed data, $(\C,\F{\C})$. We will use the notation $\varpi_R\left(t,\F{t}\right)$ to stress that the censoring survival function depends on the conditional distribution of $\C$ given $Z$, denoted by $R$, and we let $\varpi\left(t,\F{t}\right)=\varpi_\R\left(t,\F{t}\right)$. We calculate the pathwise derivative,
    \begin{align}
&\deriv\psi(Q_\varepsilon)\Big|_{\varepsilon=0}=\frac{\partial}{\partial\varepsilon}\int \frac{c_tf(\Fz{t+1})}{\varpi_{R_\varepsilon}(t,\Fz{t})}dQ_\varepsilon(c,\Fz{c})\Big|_{\varepsilon=0}\notag\\
        =\hspace{1mm}&\int\frac{c_tf(\Fz{t+1})}{\Krz{t}{}}S_\varepsilon(c,\F{c})d\Q_{\P,\R}(c,\Fz{c})-\underbrace{\int \frac{c_t f(\Fz{t+1})}{\Krz{t}{}^{2}} \deriv\varpi_{R_\varepsilon}(t,\Fz{t})\Big|_{\varepsilon=0}d\Q_{\P,\R}(c,\Fz{c})}_{(\ref{eq:derivobsest}b)} \label{eq:derivobsest},
    \end{align}
where $S_\varepsilon(\C,\F{\C})=\frac{\frac{\partial}{\partial\varepsilon}dQ_\varepsilon(\C,\F{\C})|_{\varepsilon=0}}{d\Q_{\P,\R}(\C,\F{\C})}$. 
By the generalized product rule,
\begin{align}
\deriv\varpi_{R_\varepsilon}(t,\Fz{t})\Big|_{\varepsilon=0}&=\deriv\prod_{r=2}^t\E_{R_\varepsilon}\left[C_{r} \mid C_{r-1}=1, \F{r}\right]\Big|_{\varepsilon=0}\notag\\
&=\varpi\left(t,\F{t}\right) \sum_{r=2}^{t} \frac{\deriv\E_{R_\varepsilon}\left[C_{r} \mid C_{r-1}=1, \F{r}\right] \big|_{\varepsilon=0}}{\E_{\R}\left[C_{r} \mid C_{r-1}=1, \F{r}\right]}.\label{eq:derivK}
\end{align}
We let $S_\varepsilon(C_r,C_{r-1},\F{r})$ denote the score corresponding to the density of $(C_r,C_{r-1},\F{r})$, which decomposes as $S_\varepsilon(C_r,C_{r-1},\F{r})=S_\varepsilon(C_r\mid C_{r-1},\F{r})+S_\varepsilon(C_{r-1},\F{r})$ such that
$$\E_\R\left[S_\varepsilon(C_r,C_{r-1},\F{r})\mid C_{r-1},\F{r}\right]=S_\varepsilon(C_{r-1},\F{r}),$$
by zero mean properties of the score. Thus, using the self-adjointness of conditional expectations,
\begin{align*}
    &\deriv\E_{R_\varepsilon}\left[C_{r} \mid C_{r-1}=c_{r-1}, \F{r}=\Fz{r}\right] \Big|\big|_{\varepsilon=0}\\
    &=\deriv\int c_rdR_\varepsilon(c_r\mid c_{r-1},\Fz{r})\Big|_{\varepsilon=0}=\int c_r S_\varepsilon(c_r\mid c_{r-1},\Fz{r})d\R(c_r\mid c_{r-1},\Fz{r})\\
    &=\E_{\R}\Bigg[C_r\bigg(S_\varepsilon(C_r,C_{r-1},\F{r})-\E_\R\left[S_\varepsilon(C_r,C_{r-1},\F{r})\mid C_{r-1},\F{r}\right]\bigg)\mid C_{r-1}=c_{r-1},\F{r}=\Fz{r}\Bigg]\\
    &=\E_{\R}\Bigg[\bigg(C_r-\E_\R\left[C_r\mid C_{r-1},\F{r}\right]\bigg)S_\varepsilon(C_r,C_{r-1},\F{r})\mid C_{r-1}=c_{r-1},\F{r}=\Fz{r}\Bigg]\\
    &=\E_{\P,\R}\Bigg[\bigg(C_r-\E_\R\left[C_r\mid C_{r-1},\F{r}\right]\bigg)S_\varepsilon(\C,\F{\C})\mid C_{r-1}=c_{r-1},\F{r}=\Fz{r}\Bigg],
\end{align*}
using that scores have mean zero and that probability densities integrate to one, or equivalently, that $\E_{\R}\left[S_\varepsilon(\C,\F{\C})\mid C_r, C_{r-1},\F{r}\right]=S_\varepsilon(C_r,C_{r-1},\F{r}).$
In particular, we obtain that
\begin{align*}
    &\deriv\E_{R_\varepsilon}\left[C_{r} \mid C_{r-1}=1, \F{r}\right] \Big|_{\varepsilon=0}\\&=\E_{\P,\R}\Bigg[\bigg(C_r-\E_{\R}\left[C_r\mid C_{r-1}=1,\F{r}\right]\bigg)S_\varepsilon(\C,\F{\C})\mid C_{r-1}=1,\F{r}\Bigg]\\
    &=\E_{\P,\R}\left[\frac{C_{r-1}\bigg(C_r-\E_{\R}\left[C_r\mid C_{r-1}=1,\F{r}\right]\bigg)S_\varepsilon(\C,\F{\C})}{\E_{\R}\left[C_{r-1}\mid \F{r}\right]}\mid \F{r}\right],
\end{align*}
by \Cref{rmk:expectation}. Hence,
\begin{align*}
    \labelcref{eq:derivK}& =\varpi\left(t,\F{t}\right) \sum_{r=2}^t \frac{\E_{\P,\R}\left[C_{r-1}\left(C_{r}-\E_{\R}\left[C_{r} \mid C_{r-1}=1, \F{r}\right]\right) S_{\varepsilon}(\C,\F{\C}) \mid \F{r}\right]}{\E_{\R}\left[C_{r-1} \mid \F{r}\right] \E_\R\left[C_{r} \mid C_{r-1}=1, \F{r}\right]},
\end{align*}
where we observe that $$\E_{\R}\left[C_{r-1} \mid \F{r}\right] \E_{\R}\left[C_{r} \mid C_{r-1}=1, \F{r}\right]=\Kr{r}{}.$$
Hence, by the self-adjointness property of conditional expectations,
\begin{align*}
    (\ref{eq:derivobsest}b)=\hspace{1mm}&\E_{\P,\R}\left[\frac{C_{t} f(\F{t+1})}{\varpi\left(t,\F{t}\right)} \sum_{r=2}^{t} \frac{\E_{\P,\R}\left[C_{r-1}\left(C_{r}-\E_{\R}\left[C_{r} \mid C_{r-1}=1, \mathcal{F}_{r}(Z)\right]\right) S_{\varepsilon}(\C,\F{\C}) \mid \mathcal{F}_{r}(Z)\right]}{\Kr{r}{}}\right]\\
=\hspace{1mm}&\E_{\P,\R}\left[\sum_{r=2}^{t}\E_{\P,\R}\left[\frac{C_{t} f(\F{t+1})}{\varpi\left(t,\F{t}\right)} \mid \F{r}\right]  \frac{C_{r-1}\left(C_{r}-\E_{\R}\left[C_{r} \mid C_{r-1}=1, \mathcal{F}_{r}(Z)\right]\right)}{\Kr{r}{}} S_{\varepsilon}(\C,\F{\C}) \right],
\end{align*}
where $C_{r-1}C_r=C_r$ and by the law of iterative expectations and \Cref{ass:indepcensoring}, we obtain
\begin{align*}
    E_{\P,\R}\left[\frac{C_{t} f(\F{t+1})}{\varpi\left(t,\F{t}\right)} \mid \F{r}\right]&=\E_{\P,\R}\left[\E_{\P,\R}\left[\frac{C_{t} f(\F{t+1})}{\varpi\left(t,\F{t}\right)} \mid Z\right] \mid \F{r}\right]=\E_{\P,\R}\left[f(\F{t+1})\mid \F{r}\right].
\end{align*}
Combining everything above yields that
\begin{align*}
    &\deriv\E_{Q_\varepsilon}\left[\frac{C_t}{\varpi_{R_\varepsilon}\left(t,\F{t}\right)}f\left(\F{t+1}\right)\right]\Big|_{\varepsilon=0}=\E_{\P,\R}\left[\tilde\varphi(\C,\F{\C};\Q_{\P,\R})S_\varepsilon(\C,\F{\C})\right],
\end{align*}
where
\begin{align*}
 \tilde\varphi(\C,\F{\C};\Q_{\P_\R})=\hspace{1mm}&\frac{C_{t}}{\varpi\left(t,\F{t}\right)}f(\F{t+1})\\&-\sum_{r=2}^{t}\frac{C_r-\E_\R\left[C_r\mid C_{r-1}=1,\F{r}\right]C_{r-1}}{\Kr{r}{}}\E_{\P}\left[f(\F{t+1})\mid \F{r}\right].   
\end{align*}

It remains to ensure that the function has mean zero. We observe that $$\E_{\P,\R}\left[\tilde\varphi(\C,\F{\C};\Q_{\P,\R})\right]=\E_{\P,\R}\left[\frac{C_{t}}{\varpi\left(t,\F{t}\right)}f(\F{t+1})\right]=\E_{\P}\left[f(\F{t+1})\right],$$ since $\E_{\P,\R}\left[\frac{C_r-\E_{\P,\R}\left[C_r\mid C_{r-1}=1,\F{r}\right]C_{r-1}}{\Kr{r}{}}\mid \F{r}\right]=0$ by \Cref{rmk:indepcensoring}.
Thus, we are able to subtract the mean $\E_{\P}\left[f(\F{t+1})\right]=\E_{\P,\R}\left[\frac{C_tf(\F{t+1})}{\Kr{t}{}}\right]$ from the function, $f(\F{t+1})$, in the expression of $\tilde\varphi(\C,\F{\C};\Q_{\P,\R})$ above to ensure a mean zero influence function, since 
\begin{align*}
0&=\E_{\P,\R}\left[\E_{\P}\left[f(\F{t+1})\right]S_\varepsilon(\C,\F{\C})\right]\\
&=\E_{\P,\R}\left[\left(\frac{C_t}{\Kr{t}{}}\E_{\P}\left[f(\F{t+1})\right]+\left(\frac{C_t}{\Kr{t}{}}-1\right)\E_{\P}\left[f(\F{t+1})\right]\right)S_\varepsilon(\C,\F{\C})\right],
\end{align*}
where 
\begin{align*}
    &\left(\frac{C_t}{\Kr{t}{}}-1\right)\E_{\P}\left[f(\F{t+1})\right]\\=\hspace{1mm}&\sum_{r=2}^{t}\frac{C_{r-1}\left(C_{r}-\E_{\R}\left[C_{r} \mid C_{r-1}=1, \mathcal{F}_{r}(Z)\right]\right)}{\Kr{r}{}}\E_{\P}\left[\E_{\P}\left[f(\F{t+1})\right]\mid\F{r}\right]
\end{align*}
by \Cref{lem:sum}. Combining everything, we obtain the observed data influence function.
\end{proof}

\begin{lem}\label{lem:obsIFinfo}Let $\varphi_{t_1}(Z;P)$ be a full data influence function that is assumed to be fully observed when $C_{t_1}=1$, i.e., we may write $\varphi_{t_1}(Z;P)=\varphi_{t_1}\left(\F{t_1+1};P\right)$ as $\varphi_{t_1}$ only depend on information up to time $t_1$. Then
\begin{align*}
        &\frac{C_{t_1}}{\varpi\left(t_1,\F{t_1}\right)}\varphi_{t_1}(Z;P)-\sum_{r=2}^{t_1}\frac{C_r-\E_R\left[C_r\mid C_{r-1}=1,\F{r}\right]C_{r-1}}{\Kr{r}{}}\E_P\left[\varphi_{t_1}(Z;P)\mid \F{r}\right]\\
        =\hspace{1mm}&\frac{C_{t_2}}{\varpi\left(t_2,\F{t_2}\right)}\varphi_{t_1}(Z;P)-\sum_{r=2}^{t_2}\frac{C_r-\E_R\left[C_r\mid C_{r-1}=1,\F{r}\right]C_{r-1}}{\Kr{r}{}}\E_P\left[\varphi_{t_1}(Z;P)\mid \F{r}\right],
    \end{align*}
    for every $2\leq t_1<t_2\leq\tau.$
\end{lem}
\begin{proof}[Proof of \Cref{lem:obsIFinfo}] Since $\varphi_{t_1}(Z;P)=\varphi_{t_1}\left(\F{t_1+1};P\right)$ depends only on information up to time $t_1$, then for every $r = t_1+1, \dots, t_2$, we have $\E\left[\varphi_{t_1}\left(\F{t_1+1};P\right)\mid \F{r}\right] = \varphi_{t_1}\left(\F{t_1+1};P\right)$. Combined with \Cref{lem:sum}, we obtain
    \begin{align*}
        &\frac{C_{t_2}}{\varpi\left(t_2,\F{t_2}\right)}\varphi_{t_1}(Z;P)-\sum_{r=2}^{t_2}\frac{C_r-\E_R\left[C_r\mid C_{r-1}=1,\F{r}\right]C_{r-1}}{\Kr{r}{}}\E_P\left[\varphi_{t_1}(Z;P)\mid \F{r}\right]\\
        =\hspace{1mm}&\frac{C_{t_2}}{\varpi\left(t_2,\F{t_2}\right)}\varphi_{t_1}(Z;P)-\sum_{r=2}^{t_1}\frac{C_r-\E_R\left[C_r\mid C_{r-1}=1,\F{r}\right]C_{r-1}}{\Kr{r}{}}\E_P\left[\varphi_{t_1}(Z;P)\mid \F{r}\right]\\
        &-\left(\frac{C_{t_2}}{\varpi\left(t_2,\F{t_2}\right)}-\frac{C_{t_1}}{\varpi\left(t_1,\F{t_1}\right)}\right)\varphi_{t_1}(Z;P)\\
        =\hspace{1mm}&\frac{C_{t_1}}{\varpi\left(t_1,\F{t_1}\right)}\varphi_{t_1}(Z;P)-\sum_{r=2}^{t_1}\frac{C_r-\E_R\left[C_r\mid C_{r-1}=1,\F{r}\right]C_{r-1}}{\Kr{r}{}}\E_P\left[\varphi_{t_1}(Z;P)\mid \F{r}\right].
    \end{align*}
\end{proof}

\begin{lem}\label{lem:chain_product} If $\psi^*_{t_1}(P)=\psi_{t_1}(Q)$ and $\psi^*_{t_2}(P)=\psi_{t_2}(Q)$ are estimands with observed data influence functions
    \begin{align}
        \frac{C_{t_i}}{\varpi\left(t_i,\F{t_i}\right)}\varphi_{t_i}(Z;P)-\sum_{r=2}^{t_i}\frac{C_r-\E_R\left[C_r\mid C_{r-1}=1,\F{r}\right]C_{r-1}}{\Kr{r}{}}\E_P\left[\varphi_{t_i}(Z;P)\mid \F{r}\right],\text{ for }i=1,2,\label{eq:obsdata_chainproduct}
    \end{align}
    then the fraction estimand, $\psi^*_m(P)=\frac{\psi^*_{t_1}(P)}{\psi^*_{t_2}(P)}=\frac{\psi_{t_1}(Q)}{\psi_{t_2}(Q)}=\psi_m(Q)$, which will depend only on the distribution up to time $m=\max(t_1,t_2)$, has observed data influence function given by
    \begin{align*}
        &\frac{C_{m}}{\varpi\left(m,\F{m}\right)}\left(\frac{\varphi^*_{t_1}(Z;P)-\psi^*_m\varphi^*_{t_2}(Z;P)}{\psi_{t_2}^*}\right)\\
        &-\sum_{r=2}^{t_i}\frac{C_r-\E_R\left[C_r\mid C_{r-1}=1,\F{r}\right]C_{r-1}}{\Kr{r}{}}\E_P\left[\frac{\varphi^*_{t_1}(Z;P)-\psi^*_m\varphi^*_{t_2}(Z;P)}{\psi^*_{t_2}}\mid \F{r}\right].
    \end{align*}
\end{lem}
\begin{proof}[Proof of \Cref{lem:chain_product}]
    This is a direct consequence of \Cref{lem:obsIFinfo} combined with the chain and product rule of pathwise derivatives \cite{Kennedy2020}.
\end{proof}

\begin{rmk}\label{rmk:chain_product}
    In general, the observed data influence function will respect differentiation rules just like full data influence functions, as both are derived via pathwise derivatives. 
    Moreover, we observe that if the influence functions in \Cref{lem:chain_product} are both of the form, $\varphi^*_{t_i}(Z;P)=\tilde{\varphi}^*_{t_i}(Z;P)-\psi^*_{t_i}$, we have
    \begin{align*}
        \frac{\varphi^*_{t_1}(Z;P)-\psi^*_m\varphi^*_{t_2}(Z;P)}{\psi_{t_2}^*}=\frac{\tilde{\varphi}^*_{t_1}(Z;P)-\psi_m^*\tilde{\varphi}^*_{t_2}(Z;P)}{\psi_{t_2}^*}.
    \end{align*}
\end{rmk}

\begin{proof}[Proof of \Cref{thm:EIFcensoring}] We will once again use the notation $\Y=\Ytgdelta$. We will derive first the full-data influence functions and then use the lemmas above to derive the observed-data influence functions.\\
 (i): Observe that there is a one-to-one correspondence between the treatment variables, $G$, $(G_1,\dots.,G_\tau),$ and $(D_1,\dots,D_\tau)$, hence these are interchangeable in terms of probability distributions. Consider a parametric submodel $\{P_\varepsilon\}_{\varepsilon\in\mathbb{R}}$ such that $\{P_\varepsilon\}_{\varepsilon\in\mathbb{R}}\subseteq \mathcal{P}$ and $P_\varepsilon|_{\varepsilon=0}=\P$, where we recall that $\P$ is assumed to be the true full data probability distribution of $Z$. Let $\Y=\Ytgdelta.$ Following \cite{Kennedy2020}, we wish to find a mean-zero function, $\varphi^*(Z;P)$, such that 
\begin{align}
    \deriv\ATTastnev{(P_{\varepsilon})}\Big|_{\varepsilon=0}=\E\left[\varphi^*(Z;\P)S_\varepsilon(Z)\right],
\end{align}
for every $S_\varepsilon(z)$ in the tangent space where $S_\varepsilon(z)=\frac{\partial}{\partial\varepsilon}\log dP_\varepsilon(z)\big|_{\varepsilon=0}=\frac{\frac{\partial}{\partial\varepsilon}dP_\varepsilon(z)\big|_{\varepsilon=0}}{d\P(z)}$ is the score of the submodel, $P_\varepsilon$ at $\varepsilon=0$.
The function, $\varphi^*(Z;\P)$, is called the \textit{efficient influence function.}
The pathwise derivative is given by
\begin{align}
    \deriv\ATTastnev{(P_{\varepsilon})}\Big|_{\varepsilon=0}=\hspace{1mm}&\deriv\E_{P_{\varepsilon}}\left[\Y \mid G_{g}=1\right]\Big|_{\varepsilon=0}\label{i1}-\\&\deriv\E_{P_{\varepsilon}}\left[\E_{P_{\varepsilon}}[\Y \mid X, B=1] \mid G_{g}=1\right]\Big|_{\varepsilon=0}\label{i2}.
\end{align}
Although several references derive influence functions for conditional expectations given discrete random variables (e.g., \cite{Kennedy2020}), we provide a detailed proof here for the benefit of unfamiliar readers.
For ease of notation, we will consider the discrete variable, $G$, instead of $G_g$, as we recall that the event $(G_g=1)$ corresponds to $(G=g).$ 
Let $S_\varepsilon(\mathbf{y},g)$ denote the score corresponding to the density of $(\Y, G)$, which can be decomposed into the sum of scores corresponding to the conditional density of $\Y\mid G$ and the marginal density of $G$, respectively, $S_\varepsilon(\mathbf{y},g)=S_\varepsilon(\mathbf{y}\mid g)+S_\varepsilon(g)$, such that
$$\int S_\varepsilon(\mathbf{y},g)d\P(\mathbf{y}\mid g)=\int S_\varepsilon(\mathbf{y}\mid g)+S_\varepsilon(g)d\P(\mathbf{y}\mid g)=S_\varepsilon(g)$$
by zero mean properties of the score. Thus,
\begin{align*}
    (\ref{i1})=\frac{\partial}{\partial \varepsilon}\E_{P_{\varepsilon}}\left[\Y \mid G=g\right]\Big|_{\varepsilon=0}&=\deriv\int\y dP_\varepsilon(\y\mid g)\Big|_{\varepsilon=0}=\int\y S_\varepsilon(\y\mid g)d\P(\y\mid g)\\
    &=\int\y\left(S_\varepsilon(\y,g)-\int S_\varepsilon(\y',g)d\P(\y'\mid g)\right)d\P(\y\mid g)\\
    &=\int\left(\y-\int \y' d\P(\y'\mid g)\right)S_\varepsilon(\y,g)d\P(\y\mid g)\\
    &=\E\left[\left(\Y-\E\left[\Y\mid G=g\right]\right)S_\varepsilon(\Y,G)\mid G=g\right]\\
    &=\E\left[\left(\Y-\E\left[\Y\mid G=g\right]\right)S_\varepsilon(Z)\mid G=g\right]\\
    &=\E\left[\frac{G_g}{\E[G_g]}\left(\Y-\E\left[\Y\mid G_g=1\right]\right)S_\varepsilon(Z)\right],
\end{align*}
using that scores have mean zero and that probability densities integrate to one, or equivalently, that $\E\left[S_\varepsilon(Z)\mid \Y, G\right]=S_\varepsilon(\Y, G)$, and using \cref{rmk:expectation} for the last identity.
Now, for the second part we observe that
\begin{align}
    (\ref{i2})=\hspace{1mm}&\deriv\int \E_{P_{\varepsilon}}\left[\Y \mid X=x, B=1\right] d P_{\varepsilon}(x\mid g)\Big|_{\varepsilon=0} \notag\\
=\hspace{1mm}&\int \deriv\E_{P_{\varepsilon}}\left[\Y \mid X=x, B=1\right]\Big|_{\varepsilon=0} d \P\left(x \mid g\right)\label{i2a}
\\ &+\deriv\int \E\left[\Y \mid X=x, B=1\right] d P_\varepsilon\left(x \mid g\right)\Big|_{\varepsilon=0},\label{i2b}
\end{align}
where (\ref{i2b}) is equivalent to (\ref{i1}) with the conditional expectation, $\E\left[\Y \mid X, B=1\right]$, in lieu of $\Y$. Thus,
\begin{align*}
    (\ref{i2b})&=\E\left[\left(\E\left[\Y \mid X, B=1\right]-\E\left[\E\left[\Y \mid X, B=1\right]\mid G=g\right]\right)S_\varepsilon(Z)\mid G=g\right]\\
    &=\E\left[\frac{G_g}{\E[G_g]}\left(\E\left[\Y \mid X, B=1\right]-\E\left[\E\left[\Y \mid X, B=1\right]\mid G_g=1\right]\right)S_\varepsilon(Z)\right].
\end{align*}
For (\ref{i2a}), we obtain by similar arguments,
\begin{align*}
     \deriv\E_{P_{\varepsilon}}\left[\Y \mid X=x, B=1\right]\Big|_{\varepsilon=0}=\E\left[\left(\Y-\E\left[\Y\mid X=x,B=1\right]\right)S_\varepsilon(Z)\mid X=x,B=1\right].
\end{align*}
Now, using \Cref{rmk:expectation} and the self-adjointness of conditional expectations, we have
\begin{align*}
    (\ref{i2a})&=\E\left[\E\left[\left(\Y-\E\left[\Y\mid X,B=1\right]\right)S_\varepsilon(Z)\mid X,B=1\right]\mid G=g\right]\\
    &=\E\left[\frac{G_g}{\E[G_g]}\E\left[\left(\Y-\E\left[\Y\mid X,B=1\right]\right)S_\varepsilon(Z)\mid X,B=1\right]\right]\\
    &=\E\left[\frac{G_g}{\E[G_g]\E[B\mid X]}\E\left[B\left(\Y-\E\left[\Y\mid X,B=1\right]\right)S_\varepsilon(Z)\mid X\right]\right]\\
    &=\E\left[\frac{\E[G_g\mid X]B}{\E[G_g]\E[B\mid X]}\left(\Y-\E\left[\Y\mid X,B=1\right]\right)S_\varepsilon(Z)\right],
\end{align*}
where we, as in \cite{CallawaySantAnna2021}, observe that
\begin{align}
    \frac{\E\left[G_g \mid X\right]}{\E[B\mid X]}=\frac{p_g(X)}{1-p_g(X)},\label{genprop}
\end{align}
since
\begin{align*}
    p_g(X)&=\E[G_g\mid X, G_g + B=1]=\frac{\Pr\left(G_g=1, B+G_g=1 \mid X\right)}{\Pr\left(B+G_g=1 \mid X\right)}=\frac{\E\left[G_g \mid X\right]}{\E\left[B+G_g \mid X\right]}
\end{align*}
and so
$$1-p_g(X)=\frac{\E[B\mid X]}{\E\left[B + G_g \mid X\right]}.$$ 
Combining the calculations for \labelcref{i1,i2a,i2b} with \labelcref{genprop} above yields the efficient influence function as we obtain
\begin{align}
    &\deriv\ATTastnev{(P_\varepsilon)}\Big|_{\varepsilon=0}
    \\&= \E\left[\underbrace{\left\{\frac{1}{\E\left[G_{g}\right]}\left(G_{g}-\frac{p_{g}(X) B}{1-p_{g}(X)}\right)(\Y-\E[\Y \mid X, B=1])-\frac{G_{g}}{\E\left[G_{g}\right]} \ATTastnev{}\right\}}_{=\IFastnev{\P}{\ATTastnev{}}}S_\varepsilon(Z)\right].\label{eq:IFfull_nev}
\end{align}
Observe that the influence function has mean zero, as required. This yields the full-data influence function. By \Cref{thm:identification:censoring} we can identify the estimand through observed data as
\begin{align*}
    (\ref{estimand:nev})
    =\hspace{1mm}&\underbrace{\frac{\E_{P,R}\left[\frac{C_mG_g\Y}{\varpi_{R}\left(m,\F{m}\right)}\right]}{\E_{P,R}\left[\frac{C_gG_g}{\varpi_{R}\left(g,\F{g}\right)}\right]}}_{\mytag{(3a)}{istep1}}-\underbrace{\E_{P,R}\left[\frac{\frac{C_gG_g}{\varpi_{R}\left(g,\F{g}\right)}}{\E_{P,R}\left[\frac{C_gG_g}{\varpi_{R}\left(g,\F{g}\right)}\right]}\frac{\E_{P,R}\left[\frac{C_\tau B\Y}{\varpi_{R}\left(\tau,\F{\tau}\right)}\mid X\right]}{\E_{P,R}\left[\frac{C_\tau B}{\varpi_{R}\left(\tau,\F{\tau}\right)}\mid X\right]}\right]}_{\mytag{(3b)}{istep2}},
\end{align*}
where $m=\max(g,t)$.
We derive the observed data efficient influence function of the two terms separately. From \Cref{lem:obsdataIF} we know that the estimands $\psi^*_m(P)=\E_P\left[G_g\Y\right]=\E_{P,R}\left[\frac{C_mG_g\Y}{\varpi_{R}\left(m,\F{m}\right)}\right]=\psi_m(Q_{P,R})$ and $\psi^*_g(P)=\E_P\left[G_g\right]=\E_{P,R}\left[\frac{C_gG_g}{\varpi_{R}\left(g,\F{g}\right)}\right]=\psi_g(Q_{P,R})$ have observed data influence functions of the form \labelcref{eq:obsdata_chainproduct} with $t_1=m$, $t_2=g$, $\varphi^*_m(Z;P)=G_g\Y-\psi^*_m$, and $\varphi_g(Z;P)=G_g-\psi_g^*$, respectively. Thus, by \Cref{lem:chain_product} and \Cref{rmk:chain_product}, the fraction estimand, \ref{istep1}, has observed data efficient influence function given by
\begin{align*}
    &\frac{C_m}{\varpi_{R}\left(m,\F{m}\right)}\left(\frac{G_g}{\psi_g^*}\left(\Y-\frac{\psi_m^*}{\psi_g^*}\right)\right)\\
    &-\sum_{r=2}^{m}\frac{C_r-\E_R\left[C_r\mid C_{r-1}=1,\F{r}\right]C_{r-1}}{\varpi_{R}\left(r,\F{r}\right)}\E_P\left[\frac{G_g}{\psi_g^*}\left(\Y-\frac{\psi_m^*}{\psi_g^*}\right)\mid \F{r}\right].
\end{align*}
Consider a parametric submodel, $\{Q_\varepsilon(c,\Fz{c})\}_{\varepsilon\in\mathbb{R}}=\{Q_{P_\varepsilon,R_\varepsilon}(c,\Fz{c})\}_{\varepsilon\in\mathbb{R}}$, induced by parametric submodels, $\{P_\varepsilon\}_{\varepsilon\in\mathbb{R}}$ and $\{R_\varepsilon\}_{\varepsilon\in\mathbb{R}}$, satisfying that $\{Q_\varepsilon\}_{\varepsilon\in\mathbb{R}}\subseteq\mathcal{Q}$ and $Q_\varepsilon(c,\Fz{c})\Big|_{\varepsilon=0}=\Q(c,\Fz{c})$, where $\Q(c,\Fz{c})=\Q_{\P,\R}(c,\Fz{c})$ denotes the true probability distribution of the observed data. We consider the second part of the estimand, \ref{istep2}, which has pathwise derivative given by
\begin{align}
   &\deriv\E_{P_\varepsilon,R_\varepsilon}\left[\frac{\frac{C_gG_g}{\Kr{g}{:R_\varepsilon}}}{\E_{P_\varepsilon,R_\varepsilon}\left[\frac{C_gG_g}{\varpi_{R_\varepsilon}\left(g,\F{g}\right)}\right]}\E_\P\left[\Y\mid X, B=1\right]\right]\Bigg|_{\varepsilon=0}\label{istep2pt1}\\
   &+\E_\P\left[\frac{G_g}{\E_\P\left[G_g\right]}\deriv\E_{P_\varepsilon,R_\varepsilon}\left[\frac{C_\tau B\Y}{\varpi_{R_\varepsilon}\left(\tau,\F{\tau}\right)\E_{P_\varepsilon,R_\varepsilon}\left[\frac{C_\tau B}{\varpi_{R_\varepsilon}\left(\tau,\F{\tau}\right)}\mid X\right]}\mid X\right]\Bigg|_{\varepsilon=0}\right]\label{istep2pt2},
\end{align}
where $(\ref{istep2pt1})$ is identical to \ref{istep1} with $\E\left[\Y\mid X, B=1\right]$ in lieu of $\Y$, since evaluated at $\varepsilon=0$, it does not depend on $Q_\varepsilon$ and is treated as fixed, when taking derivatives with respect to $\varepsilon$. Notice that we have written parts of the pathwise derivative above as if it depends on $\P$; this is done for simplicity of notation, however, the reader should keep in mind that these are completely identifiable from $\Q_{\P,\R}$. Thus, 
\begin{align*}
    (\ref{istep2pt1}) =\hspace{1mm}&\E_{\P,\R}\Bigg[\bigg\{\frac{C_g}{\varpi\left(g,\F{g}\right)}\left(\frac{G_g}{\E_\P[G_g]}\left(\E_\P\left[\Y\mid X, B=1\right]-\E_\P\left[\E_\P\left[\Y\mid X, B=1\right]\mid G_g=1\right]\right)\right)\\
    &-\sum_{r=2}^{g}\frac{C_r-\E_{\R}\left[C_r\mid C_{r-1}=1,\F{r}\right]C_{r-1}}{\Kr{r}{}}\\
    &\times\E_{\P}\left[\frac{G_g}{\E_\P[G_g]}\left(\E_\P\left[\Y\mid X, B=1\right]-\E_\P\left[\E_\P\left[\Y\mid X, B=1\right]\mid G_g=1\right]\right)\mid \F{r}\right]\bigg\}S_\varepsilon(\C,\F{\C})\Bigg].
\end{align*}
For (\ref{istep2pt2}), we will calculate the derivative within the expectation, although we note that when $X$ is not discrete, this term is not pathwise differentiable. Let $S_\varepsilon(\C,\F{\C}\mid X)$ denote the score of the conditional density of the observed data given $X$.
\begin{align}
    &\deriv\E_{P_\varepsilon}\left[\frac{C_\tau B\Y}{\varpi_{R_\varepsilon}\left(\tau,\F{\tau}\right)\E_{P_\varepsilon}\left[\frac{C_\tau B}{\varpi_{R_\varepsilon}\left(\tau,\F{\tau}\right)}\mid X\right]}\mid X=x\right]\Bigg|_{\varepsilon=0}\notag\\
    =\hspace{1mm}&\int\frac{c_\tau b\y}{\Krz{\tau}{}\E_\P\left[B\mid X=x\right]}S_\varepsilon(c,\Fz{c}\mid x)d\Q_{\P,\R}(c,\Fz{c}\mid x)\label{istep3pt1}\\
    &-\int\frac{c_\tau b\y}{\Krz{\tau}{}\E_\P\left[B\mid X=x\right]^2}\deriv\E_{P_\varepsilon}\left[\frac{C_\tau B}{\varpi_{R_\varepsilon}\left(\tau,\F{\tau}\right)}\mid X=x\right]\Bigg|_{\varepsilon=0}d\Q_{\P,\R}(c,\Fz{c}\mid x)\label{istep3pt2}\\
    &-\int\frac{c_\tau b\y}{\Krz{\tau}{}^2\E_\P\left[B\mid X=x\right]}\deriv \Krz{\tau}{;R_\varepsilon}\Big|_{\varepsilon=0}d\Q_{\P,\R}(c,\Fz{c}\mid x).\label{istep3pt3}
\end{align} Then
\begin{align*}
    \deriv\E_{P_\varepsilon}\left[\frac{C_\tau B}{\varpi_{R_\varepsilon}\left(\tau,\F{\tau}\right)}\mid X=x\right]\Bigg|_{\varepsilon=0}=\hspace{1mm}&\int\frac{c_\tau b}{\Krz{\tau}{}}S_\varepsilon(c,\Fz{c}\mid x)d\Q_{\P,\R}(c,\Fz{c}\mid x)\\
    &-\int\frac{c_\tau b}{\Krz{\tau}{}^2}\deriv\Krz{\tau}{;R_\varepsilon}\Big|_{\varepsilon=0}d\Q_{\P,\R}(c,\Fz{c}\mid x),
\end{align*}
hence by arguments similar to those of \Cref{lem:obsdataIF}, inserting the derivative of the censoring survival function, we obtain
\begin{align*}
    (\ref{istep3pt2})=\hspace{1mm}&-\int\frac{c_\tau b\y}{\Krz{\tau}{}\E\left[B\mid X=x\right]}\E_{\P,\R}\Bigg[\frac{C_\tau B}{\Kr{\tau}{}}S_\varepsilon(\C,\F{\C}\mid x)\\
    &-\sum_{r=2}^{\tau}\frac{C_r-\E_\R\left[C_r\mid C_{r-1}=1,\F{r}\right]C_{r-1}}{\Kr{r}{}}\E_\P\left[B\mid\F{r}\right]S_\varepsilon(\C,\F{\C})\mid X=x\Bigg]d\Q_{\P,\R}(c,\Fz{c}\mid x)\\
    =\hspace{1mm}&-\E_{\P,\R}\Bigg[\frac{C_\tau B\E_\P\left[\Y\mid X,B=1\right]}{\Kr{\tau}{}\E_\P\left[B\mid X\right]}S_\varepsilon(\C,\F{\C}\mid X)\\
    &-\sum_{r=2}^{\tau}\frac{C_r-\E_\R\left[C_r\mid C_{r-1}=1,\F{r}\right]C_{r-1}}{\Kr{r}{}}\E_\P\left[\frac{B\E_\P\left[\Y\mid X,B=1\right]}{\E_\P\left[B\mid X\right]}\mid\F{r}\right]S_\varepsilon(\C,\F{\C})\mid X=x\Bigg],
\end{align*}
where we used the self-adjointness property of conditional expectations, and by independent censoring, $$\E_{\P,\R}\left[\frac{C_\tau B\Y}{\Kr{\tau}{}\E_\P[B\mid X]^2}\right]=\frac{\E_\P\left[\Y\mid X,B=1\right]}{\E_\P[B\mid X]}.$$
Now, adding (\ref{istep3pt1}) and (\ref{istep3pt2}), we see that
\begin{align*}
   &(\ref{istep3pt1})+(\ref{istep3pt2})\\=\hspace{1mm}&\E_{\P,\R}\left[\frac{C_\tau B}{\Kr{\tau}{}\E_\P\left[B\mid X\right]}\left(\Y-\E_\P\left[\Y\mid X,B=1\right]\right)S_\varepsilon(\C,\F{\C}\mid X)\mid X\right]\\
    &+\E_{\P,\R}\left[\sum_{r=2}^{\tau}\frac{C_r-\E_\R\left[C_r\mid C_{r-1}=1,\F{r}\right]C_{r-1}}{\Kr{r}{}}\E_{\P,\R}\left[\frac{B\E_\P\left[\Y\mid X,B=1\right]}{\E_\P\left[B\mid X\right]}\mid\F{r}\right]S_\varepsilon(\C,\F{\C})\mid X\right],
\end{align*}
where we may replace $S_\varepsilon(\C,\F{\C}\mid X)$ by $S_\varepsilon(\C,\F{\C})=S_\varepsilon(\C,\F{\C}\mid X)-\E\left[S_\varepsilon(\C,\F{\C}\mid X)\mid X\right]$, since 
$$\E_{\P,\R}\left[\frac{C_\tau B}{\Kr{\tau}{}\E_\P\left[B\mid X\right]}\left(\Y-\E_\P\left[\Y\mid X,B=1\right]\right)\mid X\right]=0.$$
For the final part, we obtain by arguments similar to those in the proof of \Cref{lem:obsdataIF},
\begin{align*}
    (\ref{istep3pt3})&=-\E_{\P,\R}\left[\sum_{r=2}^{\tau}\frac{C_r-\E_\R\left[C_r\mid C_{r-1}=1,\F{r}\right]C_{r-1}}{\Kr{r}{}}\E_\P\left[\frac{B\Y}{\E_\P\left[B\mid X\right]}\mid \F{r}\right]S_\varepsilon(\C,\F{\C})\mid X\right],
\end{align*}
hence (\ref{istep2pt2}) equals
\begin{align*}
   &\E_{\P,\R}\Bigg[\frac{G_g}{\E_\P[G_g]}\Bigg\{\E_{\P,\R}\bigg[\frac{C_\tau B\left(\Y-\E_\P\left[\Y\mid X,B=1\right]\right)}{\Kr{\tau}{}\E_\P\left[B\mid X\right]}S_\varepsilon(\C,\F{\C})\\
    &-\sum_{r=2}^{\tau}\frac{C_r-\E_\R\left[C_r\mid C_{r-1}=1,\F{r}\right]C_{r-1}}{\Kr{r}{}}\E_\P\left[\frac{B\left(\Y-\E_\P\left[\Y\mid X,B=1\right]\right)}{\E_\P\left[B\mid X\right]}\mid\F{r}\right]S_\varepsilon(\C,\F{\C})\mid X\bigg]\Bigg\}\Bigg],
\end{align*}
where by self-adjointness of conditional expectations, we may remove the conditional expectation given $X$ provided we replace $G_g$ by $\E[G_g\mid X]$.
Combining the calculations for \eqref{istep2pt1} and \eqref{istep2pt2}, we obtain
\begin{align*}
\eqref{istep2pt1}+\eqref{istep2pt2}=\E_{\P,\R}\Bigg[\bigg\{&\frac{C_\tau}{\Kr{\tau}{}}\IFastnev{\P}{\ATTnev{}}\\&-\sum_{r=2}^{\tau}\frac{C_r-\E_\R\left[C_r\mid C_{r-1}=1,\F{r}\right]C_{r-1}}{\Kr{r}{}}\E_\P\left[\IFastnev{\P}{\ATTnev{}}\mid\F{r}\right]\bigg\}\\&\times S_\varepsilon(\C,\F{\C})\Bigg]\\
=\E_{\P,\R}\bigg[\Big\{&\varphi_{nev}(\C,\F{\C};\Q_{\P,\R})\Big\}\times S_\varepsilon(\C,\F{\C})\bigg],
\end{align*}
where $\IFastnev{\P}{\ATTnev{}}$ is the full data influence function as defined in \labelcref{EIFfull:nev}. Since the full data influence function has mean zero, it follows by \cref{ass:indepcensoring} and arguments similar to those of \Cref{lem:obsdataIF} that $\varphi_{nev}(\C,\F{\C};Q_{P,R})$ has mean zero. We conclude that $\varphi_{nev}(\C,\F{\C};Q_{P,R})$ is the efficient influence function of the observed data.\\
(ii): Now, we calculate the influence function of the estimand, $\ATTastny{}$, by deriving the pathwise derivative,
\begin{align}
    \deriv\ATTastny{\left(P_{\varepsilon}\right)}\Big|_{\varepsilon=0}=\hspace{1mm}&\deriv\E_{P_{\varepsilon}}\left[\Y \mid G_{g}=1\right]\Big|_{\varepsilon=0}-\label{ii1}\\
    &\sum_{s=g-\delta}^t\deriv\E_{P_{\varepsilon}}\left[\E_{P_{\varepsilon}}[\Delta Y_s \mid X, D_{s+\delta}=0] \mid G_{g}=1\right]\Big|_{\varepsilon=0}\label{ii2},
\end{align}
and finding a mean-zero function, $\varphi^*(Z;\P)$, such that
\begin{align}
    \deriv\ATTastny{\left(P_{\varepsilon}\right)}\Big|_{\varepsilon=0}=\E\left[\varphi^*(Z;\P)S_\varepsilon(Z)\right].
\end{align}
We observe that the terms are very similar to those of the partial derivative from (i); in fact, (\ref{ii1}) is identical to (\ref{i1}). Following the calculations from above, where we replace $B$ with $1-D_{s+\delta}$, we obtain
\begin{align*}
    (\ref{ii2})=\hspace{1mm}&\sum_{s=g-\delta}^t\bigg\{\int\deriv\E_{P_{\varepsilon}}\left[\Delta Y_s \mid X=x, D_{s+\delta}=0\right]\Big|_{\varepsilon=0}d\P(x\mid g)\\
    &+\int\E\left[\Delta Y_s \mid X=x, D_{s+\delta}=0\right]S_\varepsilon(x\mid g)d\P(x\mid g)\bigg\}\\
    =\hspace{1mm}&\sum_{s=g-\delta}^t\bigg\{\E\left[\frac{\E[G_g\mid X]\left(1-D_{s+\delta}\right)}{\E[G_g]\E[1-D_{s+\delta}\mid X]}\left(\Delta Y_s-\E\left[\Delta Y_s\mid X,D_{s+\delta}=0\right]\right)S_\varepsilon(Z)\right]\\
    &+\E\left[\frac{G_g}{\E[G_g]}\left(\E\left[\Delta Y_s \mid X, D_{s+\delta}=0\right]-\E\left[\E\left[\Delta Y_s \mid X, D_{s+\delta}=0\right]\mid G_g=1\right]\right)S_\varepsilon(Z)\right]\bigg\}.
\end{align*}
Similar to above, we have
$$\frac{\E[G_g\mid X]}{\E[1-D_{s+\delta}\mid X]}=\frac{p_{g,s+\delta}(X)}{1-p_{g,s+\delta}(X)},$$
since
\begin{align*}
    \frac{\E[G_g\mid X]}{\E[G_g+(1-D_{s+\delta})\mid X]}&=\frac{\Pr(G_g=1\mid X)}{\Pr(G_g+(1-D_{s+\delta})(1-G_g)=1\mid X)}\\
    &=
    \frac{\Pr(G_g=1,G_g+(1-D_{s+\delta})(1-G_g)=1\mid X)}{\Pr(G_g+(1-D_{s+\delta})(1-G_g)=1\mid X)}\\
    &=\E\left[G_g\mid X, G_g+(1-D_{s+\delta})(1-G_g)=1\right]=p_{g,s+\delta}(X),
\end{align*}
where the first equality holds for $s=g-\delta,\dots,t$, since $D_{s+\delta}=0$ implies $G_g=0$, so $(1-D_{s+\delta})(1-G_g)=1-D_{s+\delta}$, and
$$\frac{\E[1-D_{s+\delta}\mid X]}{\E\left[G_g+(1-D_{s+\delta})\mid X\right]}=1- p_{g,s+\delta}(X).$$ 
We obtain
\begin{align}
    \deriv\ATTastny{\left( P_{\varepsilon}\right)}\Big|_{\varepsilon=0}
    =\hspace{1mm}&\E\left[\frac{G_g}{\E[G_g]}\left(\Ytgdelta-\sum_{s=g-\delta}^t\E\left[\Delta Y_s\mid X,D_{s+\delta}=0\right]-\ATTastny{}\right)S_\varepsilon(Z)\right]\notag\\
    &-\E\left[\frac{1}{\E\left[G_g\right]}\sum_{s=g-\delta}^t\frac{p_{g,s+\delta}(X)(1-D_{s+\delta})}{1-p_{g,s+\delta}(X)}\left(\Delta Y_s- \E\left[\Delta Y_s\mid X,D_{s+\delta}=0\right]\right)S_\varepsilon(Z)\right]\notag\\
    =\hspace{1mm}&\E\left[\IFastny{\P}{\ATTastny{}}S_\varepsilon(Z)\right],\label{eq:IFfull_ny}
\end{align}
which gives the efficient influence function, $\IFastny{\P}{\ATTastny{}}$. We observe that the influence function has mean zero, as required, and that we can rewrite it as a sum,
\begin{align*}
    \IFastny{\P}{\ATTastny{}}=\frac{1}{\E[G_g]}\sum_{s=g-\delta}^t\left(G_g-\omega_{s,g,\delta}^{n y}(Z)\right)\left(\Delta Y_s- \E\left[\Delta Y_s\mid X,D_{s+\delta}=0\right]\right)-\frac{G_g}{\E[G_g]}\ATTastny{},
\end{align*}
where $\omega_{s,g,\delta}^{n y}(Z)=\frac{p_{g,s+\delta}(X)(1-D_{s+\delta})}{1-p_{g,s+\delta}(X)}$, using that $\sum_{s=g-\delta}^t\Delta Y_s=\Ytgdelta$.

The arguments for the observed data influence function of the estimand (\ref{estimand:ny}) follow analogously, as
\begin{align*}
    (\ref{estimand:ny})=\hspace{1mm}&\E_P\left[\Y-\E_P\left[\Y\mid X,D_{s+\delta}=0\right]\mid G_g=1\right]\\
   =\hspace{1mm}&\frac{\E_{P,R}\left[\frac{C_mG_g\Y}{\Kr{m}{}}\right]}{\E_{P,R}\left[\frac{C_gG_g}{\Kr{g}{}}\right]}\\&-\sum_{s=g-\delta}^t\E_{P,R}\left[\frac{C_gG_g}{\E_{P,R}\left[\frac{C_gG_g}{\Kr{g}{}}\right]}\E_{P,R}\left[\frac{C_{s+\delta}(1-D_{s+\delta})\Delta Y_s}{\Kr{s+\delta}{}\E_{P,R}\left[\frac{C_{s+\delta}(1-D_{s+\delta}])}{\Kr{s+\delta}{}}\mid X\right]}\mid X\right]\right],
\end{align*}
where the first part is identical to \ref{istep1}, and the expectation within the sum is similar to \ref{istep2} with $\Delta Y_s,(1-D_{s+\delta})$, and $C_{s+\delta}$ in lieu of $\Y,C$ and $C_\tau$. We observe that the estimand only depends on the distribution of data up to time $t+\delta$, hence following the arguments in (i) and combining everything, we obtain the observed data influence function,
\begin{align*}
    \frac{C_{t+\delta}}{\Kr{t+\delta}{}}(\ast)-\sum_{r=2}^{t+\delta}\frac{C_r-\E_R\left[C_r\mid C_{r-1}=1,\F{r}\right]C_{r-1}}{\Kr{r}{}}\E_P\left[(\ast)\mid \F{r}\right],
\end{align*}
where
\begin{align*}
    (\ast)=\hspace{1mm}&\frac{G_g}{\E_P[G_g]}\left(\Y-\E_P\left[\Y\mid G_g=1\right]\right)\\
    &-\frac{G_g}{\E_P[G_g]}\sum_{s=g-\delta}^t\Big\{\E_P\left[\Delta Y_s\mid X, D_{s+\delta}=0\right]-\E_P\left[\E_P\left[\Delta Y_s\mid X, D_{s+\delta}=0\right]\mid G_g=1\right]\Big\}\\
    &-\sum_{s=g-\delta}^t\frac{\E_P[G_g\mid X](1-D_{s+\delta})}{\E_P[G_g]\E_P[1-D_{s+\delta}\mid X]}\left(\Delta Y_s-\E_P\left[\Delta Y_s\mid X, D_{s+\delta}=0\right]\right)\\
    =\hspace{1mm}&\sum_{s=g-\delta}^t\left(\frac{G_g}{\E_P[G_g]}-\frac{\omega_{s,g,\delta}^{n y}(Z;P)}{\E\left[\omega_{s,g,\delta}^{n y}(Z;P)\right]}\right)\left(\Delta Y_s- \E_P\left[\Delta Y_s\mid X, D_{s+\delta}=0\right]\right)-\frac{G_g}{\E_P[G_g]}\ATTastny{},
\end{align*}
as wanted.
\end{proof}

\begin{proof}[Proof of \Cref{thm:EIFagg}]
We will consider both cases simultaneously, by considering the estimand
\begin{align*}
    \theta_e^{\ast,i}(P)=\sum_{g\in\barG}\betaast{(P)}\ATTi{}(P)=\sum_{g\in\barG}\betaobs{(Q)}\ATTiobs{}(Q),
\end{align*}
for $i\in\{nev,ny\}$, as defined in \labelcref{theta:nev_and_ny}, where we have made the dependence on the probability distribution $P\in\mathcal{P}$ explicit.

Consider a parametric submodel, $\{P_\varepsilon\}_{\varepsilon\in\mathbb{R}}\subseteq\mathcal{P}$ that satisfies $\{P_\varepsilon\}_{\varepsilon\in\mathbb{R}}\mid_{\varepsilon=0}=\P$. We wish to find a mean zero function, $\phi_e^{*,i}(Z;P)$, such that
\begin{align*}
    \frac{\partial}{\partial\varepsilon}\theta_e^{\ast,i}(P_\varepsilon)\Big|_{\varepsilon=0}=\E\left[\phi_e^{\ast,i}(Z;\P)S_\varepsilon(Z)\right].
\end{align*}
By linearity of derivatives and the product rule, we see that
\begin{align*}
    &\frac{\partial}{\partial\varepsilon}\theta_e^{\ast,i}(P_\varepsilon)\Big|_{\varepsilon=0}=\\&\sum_{g\in\barG}\frac{\partial}{\partial\varepsilon}\E_{P_\varepsilon}\left[G_g\mid \A=1\right]\Big|_{\varepsilon=0}\ATTi{}(\P) + \E_\P\left[G_g\mid \A=1\right]\frac{\partial}{\partial\varepsilon}\ATTi{}(P_\varepsilon)\Big|_{\varepsilon=0},
\end{align*}
i.e., the influence function calculation requires the influence function of the conditional mean estimand, $\E\left[G_g\mid \A=1\right]$, and of the group-time treatment effect estimand, $\ATTi{}$, where it follows from \Cref{thm:EIFcensoring} that
\begin{align*}
    \frac{\partial}{\partial\varepsilon}\ATTi{}(P_\varepsilon)\Big|_{\varepsilon=0}=\E\left[\varphi^{\ast,i}_{g+e,g,\delta}(Z;\P)S_\varepsilon(Z)\right],
\end{align*}
where $\varphi^{\ast,i}_{g+e,g,\delta}(Z;\P)$ is the full-data influence function as defined in \Cref{thm:EIFcensoring} for $i\in\{nev,ny\}$.
It remains to calculate the influence function of $\E\left[G_g\mid \A=1\right]$. It follows from \cite{Kennedy2020} example 1, or arguments similar to those in the proof of \Cref{thm:EIFcensoring}, specifically, the derivation of \eqref{i1}, that
\begin{align*}
    \frac{\partial}{\partial\varepsilon}\E_{P_\varepsilon}\left[G_g\mid \A=1\right]\Big|_{\varepsilon=0}&=\E\left[\frac{\A}{\E\left[\A\right]}\left(G_g - \E\left[G_g\mid \A=1\right]\right)S_\varepsilon(Z)\right].
\end{align*}
Recall that $\varphi^{\ast,i}_{g+e,g,\delta}(Z;\P)=\widetilde\varphi^{\ast,i}_{g+e,g,\delta}(Z;\P)-\frac{G_g}{\E\left[G_g\right]}\ATTi(\P)$ for each of $i\in\{nev,ny\}$. Plugging in the influence functions of the conditional expectation and the group-time treatment effect estimand and using linearity of the expectation, we obtain that
\begin{align*}
\frac{\partial}{\partial\varepsilon}\theta_e^{\ast,i}(P_\varepsilon)\Big|_{\varepsilon=0}
= \E\Bigg[\Bigg\{\sum_{g\in\barG}\bigg[&
\frac{\A}{\E\left[\A\right]}
\left(G_g - \E\left[G_g\mid \A=1\right]\right)
\ATTi{}(\P)  \\
&+ \left(\widetilde\varphi^{\ast,i}_{g+e,g,\delta}(Z;\P)
-\frac{G_g}{\E\left[G_g\right]}
\ATTi(\P)\right)\E\left[G_g\mid \A=1\right]\bigg]
\Bigg\}S_\varepsilon(Z)\Bigg].
\end{align*}
This is a proper (mean zero) influence function since each of the influence functions have mean zero, that is,
$$\E\left[\frac{\A}{\E\left[\A\right]}
\left(G_g - \E\left[G_g\mid \A=1\right]\right)\right]=\E\left[G_g\mid \A=1\right]-\E\left[G_g\mid \A=1\right]=0,$$
by \Cref{rmk:expectation} (i), and 
$$\E\left[\widetilde\varphi^{\ast,i}_{g+e,g,\delta}(Z;\P)
-\frac{G_g}{\E\left[G_g\right]}
\ATTi(\P)\right]=0,$$
as seen in the proof of \Cref{thm:EIFcensoring}. Thus, we obtain
\begin{align*}
\frac{\partial}{\partial\varepsilon}\theta_e^{\ast,i}(P_\varepsilon)\Big|_{\varepsilon=0}=\E\left[\phi_e^{\ast,i}(Z;P)S_\varepsilon(Z)\right],
\end{align*}
for the mean-zero function $\phi^{\ast,i}(Z;P)$ defined by
\begin{align*}
    \phi_e^{\ast,i}(Z;P)=\sum_{g\in\barG}\Bigg\{&\left(\frac{\A}{\sum_{h\in\barG}\E_P\left[G_h\right]}\left(G_g-\E_P\left[G_g\mid \A=1\right]\right)\right)\ATTi{}(P) \\
    &+\left(\widetilde\varphi^{\ast,i}_{g+e,g,\delta}(Z;P)-\frac{G_g}{\E_P\left[G_g\right]}\ATTi{}(P)\right)\E_P\left[G_g\mid \A=1\right]\Bigg\},
\end{align*}
for $i\in\{nev,ny\}$. The observed data influence function follows directly by differentiation rules of the pathwise derivative and \Cref{lem:obsdataIF}.
\end{proof}

We follow this theorem with the proposed full data estimators: We suggest substituting generalized propensity scores and outcome models with consistent estimators and considering the estimators, $\ATTastnevhat$, and $\ATTastnyhat$, defined as the respective solutions in $\psi_{t,g,\delta}^{nev}$, respectively, $\psi_{t,g,\delta}^{ny}$, to the estimating equations, $\Pn\left[\IFastnev{\hat\P}{\ATTastnev{}}\right]=0$ and $\Pn\left[\IFastny{\hat\P}{\ATTastny{}}\right]=0$, which yields the following estimators
\begin{align}
    \ATTastnevhat&=\Pn\left[\frac{1}{\Pn\left[G_{g}\right]}\underbrace{\left(G_{g}-\widehat{\omega}_g^{n e v}(Z)\right)\left(\Ytgdelta-\widehat{m}_{t,g,\delta}^{n e v}(X)\right)}_{=:\IFcheckastnev{\widehat\P}}\right],\label{esteq:nev}
\end{align}
and 
\begin{align}
\ATTastnyhat&=\Pn\left[\frac{1}{\Pn\left[G_{g}\right]}\underbrace{\sum_{s=g-\delta}^t\left(G_g-\widehat{\omega}_{s,g,\delta}^{n y}(Z)\right)\left(\Delta Y_s- \widehat{m}_{s,\delta}^{n y}(X)\right)}_{=:\IFcheckastny{\widehat\P}}\right],\label{esteq:ny}
\end{align}
where the nuisance functions are estimated by consistent estimators.

\subsection{Proofs for \Cref{sec:inference}}

We will state and prove the inference result for the full data efficient estimators as this result is used in the proof of \Cref{thm:remainder_obs}.
\begin{thm} \label{thm:remainder_full}Let \cref{ass:positivity} be satisfied. Let $t\in\{2,\dots,\tau\}$ and $g\in\mathcal{G}\cap\{2+\delta,\dots,\tau\}$.
\begin{itemize}
    \item[(i)] Let $\ATTastnevhat=\Pn\left[\frac{1}{\Pn\left[G_{g}\right]}\left(G_{g}-\widehat{\omega}_g^{n e v}(Z)\right)\left(\Ytgdelta-\widehat{m}_{t,g,\delta}^{n e v}(X)\right)\right]$, where $\widehat\omega_g^{n e v}(Z)$ and $\widehat m_{t,g,\delta}^{n e v}(X)$ are consistent estimators. This estimator solves the full-data efficient influence function equation. Suppose that at least one of the following conditions hold.
    \begin{itemize}
        \item[a.] (Sample-splitting) The estimators, $\widehat\omega_g^{n e v}(Z)$ and $\widehat m_{t,g,\delta}^{n e v}(X)$, are obtained from a sample independent of the one used to obtain $\ATTastnevhat$.
        \item[b.] (Donsker condition) The quantity,
        \begin{align}
        \IFcheckastnev{\widehat\P}=\left(G_{g}-\widehat\omega_g^{n e v}(Z)\right)\left(\Ytgdelta-\widehat m_{t,g,\delta}^{n e v}(X)\right),\label{IFcheckastnevhat}
        \end{align}
        falls within a $\P$-Donsker class with probability approaching one.
    \end{itemize}
    Finally, if the quantity,
    $$\P\left[\left(\omega_g^{n e v}(Z)-\widehat\omega_g^{n e v}(Z)\right)^2\right]^{1/2}\P\left[\left(m_{t,g,\delta}^{n e v}(X)-\widehat m_{t,g,\delta}^{n e v}(X)\right)^2\right]^{1/2}$$
    is $o_p(n^{-1/2})$, then it follows that
    $$\sqrt{n}\left(\ATTastnevhat-\ATTastnev{}\right)=\sqrt{n}\Pn\left[\IFastnev{\P}{\ATTastnev{}}\right]+o_p(1).$$
    \item[(ii)] Let $\ATTastnyhat=\Pn\left[\frac{1}{\Pn\left[G_{g}\right]}\sum_{s=g-\delta}^t\left(G_{g}-\widehat{\omega}_{s,g,\delta}^{n y}(Z)\right)\left(\Delta Y_s-\widehat{m}_{s,\delta}^{n y}(X)\right)\right]$, where $\widehat\omega_{s,g,\delta}^{n y}(Z)$ and $\widehat m_{s,\delta}^{n y}(X)$, for $s=g-\delta,\dots,t$, are consistent estimators. This estimator solves the full-data efficient influence function equation. Suppose that at least one of the following conditions hold.
    \begin{itemize}
        \item[a.] (Sample-splitting) The estimators, $\widehat\omega_{s,g,\delta}^{n y}(Z)$ and $\widehat m_{s,\delta}^{n y}(X)$, for $s=g-\delta,\dots,t$, are obtained from a sample independent of the one used to obtain $\ATTastnyhat$.
        \item[b.] (Donsker condition) The quantity,
        \begin{align}
            \IFcheckastny{\widehat\P}=\sum_{s=g-\delta}^t\left(G_g-\widehat\omega_{s,g,\delta}^{n y}(Z)\right)\left(\Delta Y_s- \widehat m_{s,\delta}^{n y}(X)\right),\label{IFcheckastnyhat}
        \end{align}
        falls within a $\P$-Donsker class with probability approaching one.
    \end{itemize}
    Finally, if the quantities,
    $$\P\left[\left(\omega_{s,g,\delta}^{n y}(Z)-\widehat\omega_{s,g,\delta}^{n y}(Z)\right)^2\right]^{1/2}\P\left[\left(m_{s,\delta}^{n y}(X)-\widehat m_{s,\delta}^{n y}(X)\right)^2\right]^{1/2}  \text{ for }s=g-\delta,\dots,t,$$
    are $o_p(n^{-1/2})$, then it follows that
    $$\sqrt{n}\left(\ATTastnyhat-\ATTastny{}\right)=\sqrt{n}\Pn\left[\IFastny{\P}{\ATTastny{}}\right]+o_p(1).$$
\end{itemize}
\end{thm}

\begin{proof}[Proof of \Cref{thm:remainder_full}]
(i): To simplify notation, we will suppress the time point dependencies and just write $\omega^{nev}(Z)$, $m^{nev}(X)$ and let $\psi^{\ast,nev}=\ATTastnev{(\P)}$, $\widehat\psi^{\ast,nev}=\ATTastnevhat$, and $\Y=\Ytgdelta$, as in previous proofs. By definition in of $\widehat\psi^{\ast,nev}$ and $\IFcheckastnev{P}$ in \eqref{esteq:nev}, we have $\Pn\left[\IFcheckastnev{\widehat\P}\right]=\Pn\left[G_g\right]\widehat\psi^{\ast,nev}$, and also, $\P\left[\IFcheckastnev{\P}\right]=\P\left[G_g\right]\psi^{\ast,nev}$, hence we obtain by algebraic manipulation that
\begin{align}
    \sqrt{n}\left(\widehat\psi^{\ast,nev}-\psi^{\ast,nev}\right)=\hspace{1mm}&\sqrt{n}\Pn\left[\frac{\IFcheckastnev{\P} - G_g\psi^{\ast,nev}}{\P\left[G_g\right]}\right] + \sqrt{n}\frac{\Pn\left[G_g\right]}{\P\left[G_g\right]}\psi^{\ast,nev}\notag\\
    &+\frac{\sqrt{n}}{\P\left[G_g\right]}\left(\Pn-\P\right)\left[\IFcheckastnev{\widehat\P}-\IFcheckastnev{\P}\right]\notag\\
    &- \sqrt{n}\frac{\Pn\left[G_g\right]}{\P\left[G_g\right]}\widehat\psi^{\ast,nev} - \sqrt{n}\psi^{\ast,nev}+\frac{\sqrt{n}}{\P\left[G_g\right]}\P\left[\IFcheckastnev{\widehat\P}\right]+ \sqrt{n}\left(\widehat\psi^{\ast,nev}-\psi^{\ast,nev}\right)\notag\\
    =\hspace{1mm}&\sqrt{n}\Pn\left[\IFastnev{\P}{\psi^{\ast,nev}}\right]\notag\\
    &+\frac{\sqrt{n}}{\P\left[G_g\right]}\left(\Pn-\P\right)\left[\IFcheckastnev{\widehat\P}-\IFcheckastnev{\P}\right]\tag{$R_1$}\\
    &+\sqrt{n}\left(\widehat\psi^{\ast,nev}-\psi^{\ast,nev}\right)\left(1-\frac{\Pn\left[G_g\right]}{\P\left[G_g\right]}\right)+\frac{\sqrt{n}}{\P\left[G_g\right]}\P\left[\IFcheckastnev{\widehat\P}-G_g\psi^{\ast,nev}\right]\tag{$R_2$}.
\end{align}
(In many cases, we may only be able to solve the estimating equation numerically, however, as long as $\P\left[\IFastnev{\widehat\P}{\widehat\psi^{\ast,nev}}\right]=o_p(n^{-1/2})$, this creates no issue for the remainder term calculations.)
We will show that the two remainder terms denoted $R_1$ and $R_2$ are $o_p(1)$, which completes the proof. The first remainder term, $R_1$, can typically be shown to converge to zero in probability using empirical process conditions, e.g., the $\P$-Donsker condition, or using sample-splitting (see \cite{Wessel2022} Remark 4.4.3). Thus, we will only pay attention to $R_2$ and examine under which conditions this term is asymptotically negligible. We observe that
\begin{align*}
    R_2
    &=\sqrt{n}\left(\widehat\psi^{\ast,nev}-\psi^{\ast,nev}\right)\left(1-\frac{\Pn\left[G_g\right]}{\P\left[G_g\right]}\right)+\frac{\sqrt{n}}{\P\left[G_g\right]}\P\left[\left(G_{g}-\widehat\omega^{n e v}(Z)\right)\left(\Y-\widehat m^{n e v}(X)\right)-G_{g}\psi^{\ast,nev}\right],
\end{align*}
where the first part is $o_p(\sqrt{n}|\widehat\psi^{\ast,nev}-\psi^{\ast,nev}|)$, since $\Pn\left[G_g\right]\stackrel{p}{\rightarrow}\P\left[G_g\right]$. Now, by definition, $\P\left[G_g\psi^{\ast,nev}\right]=\P\left[G_g\right]\psi^{\ast,nev}=\P\left[G_g\left(\Y-m^{nev}(X)\right)\right]$, hence
\begin{align*}
    R_2&=o_p(\sqrt{n}|\widehat\psi^{\ast,nev}-\psi^{\ast,nev}|)+\frac{\sqrt{n}}{\P\left[G_g\right]}\P\left[G_{g}\left(m^{nev}(X)-\widehat m^{n e v}(X)\right)-\widehat\omega^{n e v}(Z)\left(\Y-\widehat m^{n e v}(X)\right)\right].
\end{align*}
Since $\omega^{nev}(Z)=\frac{p_g(X)B}{1-p_g(X)}=\frac{\E\left[G_g\mid X\right]B}{\E\left[B\mid X\right]}$ (see the proof of \Cref{thm:EIFcensoring} for details), we have $\E\left[\omega^{nev}(Z)\mid X\right]=\E\left[G_g\mid X\right]$. Hence
$$\P\left[G_{g}\left(m^{nev}(X)-\widehat m^{n e v}(X)\right)\right]=\P\left[\omega^{nev}(Z)\left(m^{nev}(X)-\widehat m^{n e v}(X)\right)\right].$$
Moreover, by conditioning on $X$, we obtain that
\begin{align*}
    \P\left[\widehat\omega^{nev}(Z)\Y\right]&=\P\left[\frac{\widehat p_g(X)}{1-\widehat p_g(X)}\E\left[B\Y\mid X\right]\right]\\
    &=\P\left[\frac{\widehat p_g(X)\E\left[B\mid X\right]}{1-\widehat p_g(X)}\E\left[\Y\mid X, B=1\right]\right]\\
    &=\P\left[\P\left[\widehat\omega^{nev}(Z)\mid X\right]m^{nev}(X)\right]=\P\left[\widehat\omega^{nev}(Z)m^{nev}(X)\right],
\end{align*}
by \Cref{rmk:expectation}, which implies that
\begin{align*}
    R_2&=o_p(\sqrt{n}|\widehat\psi^{\ast,nev}-\psi^{\ast,nev}|)+\frac{\sqrt{n}}{\P\left[G_g\right]}\P\left[\left(\omega^{n e v}(Z)-\widehat\omega^{n e v}(Z)\right)\left(m^{nev}(X)-\widehat m^{n e v}(X)\right)\right].
\end{align*}
Assuming that $\P_n[G_g]>\varepsilon$, the Cauchy-Schwarz inequality yields that 
\begin{align*}
    R_2&\leq o_p(\sqrt{n}|\widehat\psi^{\ast,nev}-\psi^{\ast,nev}|)+\frac{\sqrt{n}}{\varepsilon}\P\left[\left(\omega^{n e v}(Z)-\widehat\omega^{n e v}(Z)\right)^2\right]^{1/2}\P\left[\left(m^{nev}(X)-\widehat m^{n e v}(X)\right)^2\right]^{1/2},
\end{align*}
which is $o_p(n^{-1/2})$ by assumption.
Combining everything, we obtain that
$$\sqrt{n}\left(\widehat\psi^{\ast,nev}-\psi^{\ast,nev}\right)=\sqrt{n}\Pn\left[\IFastnev{\P}{\ATTastnev{}}\right]+o_p(\sqrt{n}|\widehat\psi^{\ast,nev}-\psi^{\ast,nev}|)+o_p(1),$$
where $\sqrt{n}\Pn\left[\IFastnev{\P}{\ATTastnev{}}\right]=O_p(1)$ by the Central Limit Theorem, hence $\sqrt{n}\left(\widehat\psi^{\ast,nev}-\psi^{\ast,nev}\right)=o_p(1),$ and
$$\sqrt{n}\left(\widehat\psi^{\ast,nev}-\psi^{\ast,nev}\right)=\sqrt{n}\Pn\left[\IFastnev{\P}{\psi^{\ast,nev}}\right]+o_p(1),$$
as wanted.\\
(ii): To simplify notation, we will write $\omega^{ny}_s(Z)$, $m^{ny}_s(X)$ for $s=g-\delta,\dots, t$ and let $\psi^{\ast,ny}=\ATTastny{(\P)}$, $\widehat\psi^{\ast,ny}=\ATTastnyhat$. Using the exact same arguments as before, we obtain the representation,
\begin{align}
    \sqrt{n}\left(\widehat\psi^{\ast,ny}-\psi^{\ast,ny}\right)
    =\hspace{1mm}&\sqrt{n}\Pn\left[\IFastny{\P}{\psi^{\ast,ny}}\right]\notag\\
    &+\frac{\sqrt{n}}{\P\left[G_g\right]}\left(\Pn-\P\right)\left[\IFcheckastny{\widehat\P}-\IFcheckastny{\P}\right]\tag{$R_1$}\\
    &+\sqrt{n}\left(\widehat\psi^{\ast,ny}-\psi^{\ast,ny}\right)\left(1-\frac{\Pn\left[G_g\right]}{\P\left[G_g\right]}\right)+\frac{\sqrt{n}}{\P\left[G_g\right]}\P\left[\IFcheckastny{\widehat\P}-G_g\psi^{\ast,ny}\right]\tag{$R_2$}.
\end{align}
where we will determine under which conditions $R_2=o_p(1).$ By similar arguments, using that $\P[G_g\psi^{\ast,ny}]=\P\left[G_g\left(\Y-\sum_{s=g-\delta}^tm_s^{ny}(X)\right)\right]$, we have
\begin{align*}
    R_2&=\sqrt{n}\left(\widehat\psi^{\ast,ny}-\psi^{\ast,ny}\right)\left(1-\frac{\Pn\left[G_g\right]}{\P\left[G_g\right]}\right)+\frac{\sqrt{n}}{\P\left[G_g\right]}\P\left[\sum_{s=g-\delta}^t\left(G_{g}-\widehat\omega^{n y}_s(Z)\right)\left(\Delta Y_s-\widehat m^{n y}_s(X)\right)-G_{g}\psi^{\ast,ny}\right]\\
    &=o_p(\sqrt{n}|\widehat\psi^{\ast,ny}-\psi^{\ast,ny}|)+\frac{\sqrt{n}}{\P\left[G_g\right]}\P\left[\sum_{s=g-\delta}^tG_g\left(m^{ny}_s(X)-\widehat m^{ny}_s(X)\right)-\sum_{s=g-\delta}^t\widehat\omega^{n y}_s(Z)\left(\Delta Y_s-\widehat m^{n y}_s(X)\right)\right].
\end{align*}
By the arguments in the proof of \Cref{thm:EIFcensoring},
$$\E[\omega^{ny}_s(Z)\mid X]=\E\left[\frac{\E\left[G_g\mid X\right]\left(1-D_{s+\delta}\right)}{\E\left[1-D_{s+\delta}\mid X\right]}\mid X\right]=\E\left[G_g\mid X\right],$$
and by \Cref{rmk:expectation},
\begin{align*}
    \P\left[\widehat\omega_s^{ny}(Z)\Delta Y_s\right]&=\P\left[\frac{\widehat p_{g,s+\delta}(X)}{1-\widehat p_{g,s+\delta}(X)}\E\left[\left(1-D_{s+\delta}\right)\Delta Y_s\mid X\right]\right]\\
    &=\P\left[\P\left[\widehat\omega_s^{ny}(Z)\mid X\right]m^{ny}(X)\right]=\P\left[\widehat\omega_s^{ny}(Z)m^{ny}(X)\right],
\end{align*}
hence under the assumptions of the theorem,
\begin{align*}
    R_2&=o_p(\sqrt{n}|\widehat\psi^{\ast,ny}-\psi^{\ast,ny}|)+\frac{\sqrt{n}}{\P\left[G_g\right]}\P\left[\sum_{s=g-\delta}^t\left(\omega^{n y}_s(Z)-\widehat\omega^{n y}_s(Z)\right)\left(m^{ny}_s(X)-\widehat m^{ny}_s(X)\right)\right]\\
    &\leq o_p(\sqrt{n}|\widehat\psi^{\ast,ny}-\psi^{\ast,ny}|)+\frac{\sqrt{n}}{\varepsilon}\sum_{s=g-\delta}^t\P\left[\left(\omega^{n y}_s(Z)-\widehat\omega^{n y}_s(Z)\right)^2\right]^{1/2}\P\left[\left(m^{ny}_s(X)-\widehat m^{ny}_s(X)\right)^2\right]^{1/2}.
\end{align*}
It follows by analogously to (i) that 
$$\sqrt{n}\left(\widehat\psi^{\ast,ny}-\psi^{\ast,ny}\right)=\sqrt{n}\Pn\left[\IFastny{\P}{\psi^{\ast,ny}}\right]+o_p(1),$$
as wanted.
\end{proof}

\begin{proof}[Proof of \Cref{thm:remainder_obs}] We address both results, (i) and (ii), within a single proof, since the only novel element is the censoring component, which is nearly identical for the two influence functions. Let $\psi$ denote either of the two estimands, $\ATTastnev{}$ or $\ATTastny{}$, and similarly let $\widehat{\psi}$ and $\varphi(\C,\F{\C};Q_{P,R},\psi)$ denote the corresponding estimator and observed-data influence function, respectively, as defined in \labelcref{esteq:nevobs,esteq:nyobs,EIFobs:ny,EIFobs:nev}. We will write both observed data influence functions in the representation of \labelcref{Tsiatis:obsIF} with complete data, $C_\tau=1$, following the result of \Cref{lem:obsIFinfo}, such that 
\begin{align*}
    \varphi(\C,\F{\C};Q_{P,R},\psi)=\hspace{1mm}&\frac{C_\tau}{\Kr{\tau}{}}\varphi^*(Z;P,\psi)\\&-\sum_{r=2}^{\tau}\frac{C_r-\E\left[C_r\mid C_{r-1}=1,\F{r}\right]C_{r-1}}{\Kr{r}{}}P\left[\varphi^*(Z;P,\psi)\mid \F{r}\right].
\end{align*}

We will start by stating and proving two claims.\\
\textit{Claim 1.}  For any function $f(Z,\widehat\Q)$, we have \begin{align*}
        &\frac{C_\tau}{\Krhat{\tau}{}}f(Z;\widehat\Q)-\sum_{r=2}^{\tau}\frac{C_r-\widehat\E\left[C_r\mid C_{r-1}=1,\F{r}\right]C_{r-1}}{\Krhat{r}{}}\widehat\P\left[f(Z;\widehat\Q)\mid \F{r}\right]\\
        &=f(Z,\widehat\Q) + \sum_{r=2}^{\tau}\frac{C_r-\widehat\E\left[C_r\mid C_{r-1}=1,\F{r}\right]C_{r-1}}{\Krhat{r}{}}\left(f(Z,\widehat\Q)-\widehat\P\left[f(Z,\widehat\Q)\mid \F{r}\right]\right).
    \end{align*}
\textit{Claim 2.} Under the assumptions stated in the theorem, we have $$\Q_n\left[\frac{C_\tau}{\Krhat{\tau}{}}G_g-\sum_{r=2}^{\tau}\frac{C_r-\widehat\E\left[C_r\mid C_{r-1}=1,\F{r}\right]C_{r-1}}{\Krhat{r}{}}\widehat\P\left[G_g\mid \F{r}\right]\right]-\P\left[G_g\right]=o_p(1).$$
\textit{Proof of Claim 1.} By algebraic manipulation, we obtain
\begin{align*}
    &
    \frac{C_\tau}{\Krhat{\tau}{}}f(Z;\widehat\Q)\\
    &-\sum_{r=2}^{\tau}\frac{C_r-\widehat\E\left[C_r\mid C_{r-1}=1,\F{r}\right]C_{r-1}}{\Krhat{r}{}}\widehat\P\left[f(Z;\widehat\Q)\mid \F{r}\right]\\
    =\hspace{1mm}&f(Z;\widehat\Q)+\frac{C_\tau-\Krhat{\tau}{}}{\Krhat{\tau}{}}f(Z;\widehat\Q)\\
    &-\sum_{r=2}^{\tau}\frac{C_r-\widehat\E\left[C_r\mid C_{r-1}=1,\F{r}\right]C_{r-1}}{\Krhat{\tau}{}}\widehat\P\left[f(Z;\widehat\Q)\mid \F{r}\right],
\end{align*}
where by \Cref{lem:sum},
\begin{align*}
    \sum_{r=2}^{\tau}\frac{C_r-\widehat\E\left[C_r\mid C_{r-1}=1,\F{r}\right]C_{r-1}}{\Krhat{r}{}}&=\frac{C_\tau}{\Krhat{\tau}{}}-\frac{C_1}{\Krhat{1}{}}=\frac{C_\tau-\Krhat{\tau}{}}{\Krhat{\tau}{}},
\end{align*}
since $\frac{C_1}{\Krhat{1}{}}=1$. Thus,
\begin{align*}
    &\frac{C_\tau-\Krhat{\tau}{}}{\Krhat{\tau}{}}f(Z;\widehat\Q)-\sum_{r=2}^{\tau}\frac{C_r-\widehat\E\left[C_r\mid C_{r-1}=1,\F{r}\right]C_{r-1}}{\Krhat{r}{}}\widehat\P\left[f(Z;\widehat\Q)\mid \F{r}\right]\\
    =\hspace{1mm}&\sum_{r=2}^{\tau}\frac{C_r-\widehat\E\left[C_r\mid C_{r-1}=1,\F{r}\right]C_{r-1}}{\Krhat{r}{}}\left(f(Z;\widehat\Q)-\widehat\P\left[f(Z;\widehat\Q)\mid \F{r}\right]\right).
\end{align*}
This concludes the proof of Claim 1.\\
\textit{Proof of Claim 2.} We add and subtract the term which will infer the empirical process term as follows.
\begin{align}
    &\Q_n\left[\frac{C_\tau}{\Krhat{\tau}{}}G_g-\sum_{r=2}^{\tau}\frac{C_r-\widehat\E\left[C_r\mid C_{r-1}=1,\F{r}\right]C_{r-1}}{\Krhat{r}{}}\widehat\P\left[G_g\mid \F{r}\right]\right]-\P\left[G_g\right]\notag\\
    =\hspace{1mm}&\left(\Qn-\Q\right)\left[\frac{C_\tau}{\Krhat{\tau}{}}G_g-\sum_{r=2}^{\tau}\frac{C_r-\widehat\E\left[C_r\mid C_{r-1}=1,\F{r}\right]C_{r-1}}{\Krhat{r}{}}\widehat\P\left[G_g\mid \F{r}\right]\right]\label{claim2_term1}\\
    &+\Q\left[\frac{C_\tau}{\Krhat{\tau}{}}G_g-\sum_{r=2}^{\tau}\frac{C_r-\widehat\E\left[C_r\mid C_{r-1}=1,\F{r}\right]C_{r-1}}{\Krhat{r}{}}\widehat\P\left[G_g\mid \F{r}\right]\right]-\P\left[G_g\right],\label{claim2_term2}
\end{align}
where \eqref{claim2_term1} is the empirical process term which can typically be shown to be $o_p(n^{-1/2})$ using either the $\Q$-Donsker condition or sample splitting, as stated in the conditions of the theorem. Now, we consider $\eqref{claim2_term2}$, for which we by Claim 1 obtain that
\begin{align*}
    \eqref{claim2_term2}=\hspace{1mm}&\Q\left[G_g\right] - \P\left[G_g\right]\\
    &+\Q\left[\sum_{r=2}^{\tau}\frac{C_r-\widehat\E\left[C_r\mid C_{r-1}=1,\F{r}\right]C_{r-1}}{\Krhat{r}{}}\left(G_g-\widehat\P\left[G_g\mid \F{r}\right]\right)\right]\\
    =\hspace{1mm}&\Q\left[\sum_{r=2}^{\tau}\frac{C_r-\widehat\E\left[C_r\mid C_{r-1}=1,\F{r}\right]C_{r-1}}{\Krhat{r}{}}\left(G_g-\widehat\P\left[G_g\mid \F{r}\right]\right)\right].
\end{align*}
Writing $\widehat\E\left[C_r\mid C_{r-1}=1,\F{r}\right]=1-\widehat\lambda(r,\F{r})$ and conditioning on the random vector $(C_{r-1},Z)$ yields
\begin{align*}
\eqref{claim2_term2}=\Q\left[\sum_{r=2}^{\tau}\frac{\E\left[C_r\mid C_{r-1},Z\right]-\left(1-\widehat\lambda(r,\F{r})\right)C_{r-1}}{\Krhat{r}{}}\left(G_g-\widehat\P\left[G_g\mid \F{r}\right]\right)\right],
\end{align*}
where by the assumption of sequential missingness at random,
\begin{align*}
    \E\left[C_r\mid C_{r-1},Z\right]=C_{r-1}\E\left[C_r\mid C_{r-1}=1,Z\right]=C_{r-1}\E\left[C_r\mid C_{r-1}=1,\F{r}\right]=C_{r-1}\left(1-\lambda(r,\F{r})\right),
\end{align*}
hence 
\begin{align*}
\eqref{claim2_term2}=\Q\left[\sum_{r=2}^{\tau}\frac{\left(\widehat\lambda(r,\F{r}-\lambda(r,\F{r})\right)C_{r-1}}{\Krhat{r}{}}\left(G_g-\widehat\P\left[G_g\mid \F{r}\right]\right)\right].
\end{align*}
Now, conditioning on the random vector $(C_{r-1},\F{r})$ yields
\begin{align*}
\eqref{claim2_term2}=\Q\left[\sum_{r=2}^{\tau}\frac{\left(\widehat\lambda(r,\F{r})-\lambda(r,\F{r})\right)C_{r-1}}{\Krhat{r}{}}\left(\P\left[G_g\mid C_{r-1},\F{r}\right]-\widehat\P\left[G_g\mid \F{r}\right]\right)\right],
\end{align*}
where 
\begin{align*}
    C_{r-1}\P\left[G_g\mid C_{r-1},\F{r}\right]&=C_{r-1}\P\left[G_g\mid C_{r-1}=1,\F{r}\right]\\
    &=C_{r-1}\P\left[\frac{C_{r-1}}{\P\left[C_{r-1}\mid\F{r}\right]} G_g\mid\F{r}\right]\\
    &=C_{r-1}\P\left[G_g\mid\F{r}\right],
\end{align*}
by sequential missingness at random, hence
\begin{align*}
\eqref{claim2_term2}=\hspace{1mm}&\Q\left[\sum_{r=2}^{\tau}\frac{\left(\widehat\lambda(r,\F{r}-\lambda(r,\F{r})\right)C_{r-1}}{\Krhat{r}{}}\left(\P\left[G_g\mid\F{r}\right]-\widehat\P\left[G_g\mid \F{r}\right]\right)\right]\\
\leq\hspace{1mm}&\sum_{r=2}^{\tau}\Q\left[\frac{\left(\widehat\lambda(r,\F{r}-\lambda(r,\F{r})\right)^2C_{r-1}}{\Krhat{r}{}^2}\right]^{\tfrac{1}{2}}\Q\left[\left(\P\left[G_g\mid\F{r}\right]-\widehat\P\left[G_g\mid \F{r}\right]\right)^2\right]^{\tfrac{1}{2}},
\end{align*}
by the Cauchy-Schwarz inequality. This concludes the proof of Claim 2, as we observe that the terms \eqref{claim2_term1} and \eqref{claim2_term2} are both $o_p(n^{-1/2})$ under the assumptions of the theorem.
We introduce the following notation.
\begin{align*}
    \IFdaggerobs{Q_{P,R}}{\psi}=\hspace{1mm}&\frac{C_\tau}{\Krhat{\tau}{}}\left(\check\varphi^\ast(Z;P)-G_g\psi\right)\\&-\sum_{r=2}^{\tau}\frac{C_r-\widehat\E\left[C_r\mid C_{r-1}=1,\F{r}\right]C_{r-1}}{\Krhat{r}{}}\widehat\P\left[\check\varphi^\ast(Z;P)-G_g\psi\mid \F{r}\right]\\
    =\hspace{1mm}&\E_P\left[G_g\right]\varphi(\C,\F{\C};Q_{P,R},\psi),
\end{align*}
where $\check\varphi^\ast(Z;P)$ is as defined in \Cref{thm:EIFcensoring}, and $\check\varphi^\ast(Z;\widehat\Q)$ denotes the function where the nuisance functions $\omega(Z)$ and $m(X)$ are estimated using observed data only. We observe that
\begin{align*}
    &\Qn\left[\IFdaggerobs{\widehat\Q}{\psi}\right]\\=\hspace{1mm}&\Qn\left[\frac{C_\tau}{\Krhat{\tau}{}}\check\varphi^{\ast}(Z;\widehat\Q)-\sum_{r=2}^{\tau}\frac{C_r-\left(1-\widehat\lambda(r,\F{r})\right)C_{r-1}}{\Krhat{r}{}}\widehat\P\left[\check\varphi^{\ast}(Z;\widehat\Q)\mid \F{r}\right]\right]\\&-\Qn\left[\frac{C_\tau}{\Krhat{\tau}{}}G_g-\sum_{r=2}^{\tau}\frac{C_r-\left(1-\widehat\lambda(r,\F{r})\right)C_{r-1}}{\Krhat{r}{}}\widehat\P\left[G_g\mid \F{r}\right]\right]\psi\\
    =\hspace{1mm}&\Qn\left[\frac{C_\tau}{\Krhat{\tau}{}}G_g-\sum_{r=2}^{\tau}\frac{C_r-\left(1-\widehat\lambda(r,\F{r})\right)C_{r-1}}{\Krhat{r}{}}\widehat\P\left[G_g\mid \F{r}\right]\right]\left(\widehat\psi-\psi\right),
\end{align*}
by definition of the observed data estimators $\widehat\psi$. Recall also that $\Q\left[\IFdaggerobs{\Q}{\psi}\right]=0$ by mean zero properties of the influence function. Hence, simple manipulation yields the following expansion.
\begin{align}
    \sqrt{n}\left(\widehat\psi-\psi\right)=\hspace{1mm}&\sqrt{n}\Qn\left[\varphi(\C,\F{\C};\Q,\psi)\right]\notag\\
    &+\frac{\sqrt{n}}{\P\left[G_g\right]}\left(\Qn-\Q\right)\left[\IFdaggerobs{\widehat\Q}{\psi}- \IFdaggerobs{\Q}{\psi}\right]\tag{$R_1$}\\
    &+\left(1-\frac{\Qn\left[\frac{C_\tau}{\Krhat{\tau}{}}G_g-\sum_{r=2}^{\tau}\frac{C_r-\left(1-\widehat\lambda(r,\F
    {r})\right)C_{r-1}}{\Krhat{r}{}}\widehat\P\left[G_g\mid \F{r}\right]\right]}{\P\left[G_g\right]}\right)\sqrt{n}\left(\widehat\psi-\psi\right)\tag{$R_2^1$}\\
    &+\frac{\sqrt{n}}{\P\left[G_g\right]}\Q\left[\IFdaggerobs{\widehat\Q}{\psi}\right]\tag{$R^2_2$},
\end{align}
where $R_1$ can be shown to be $o_p(1)$ under either the $\Q$-Donsker conditions stated in the theorem or using sample-splitting. It follows directly by Claim 2 that $R^1_2=o_p(\sqrt{n}|\widehat\psi - \psi|)$, hence we will focus on the conditions needed for $R^2_2$ and to be asymptotically negligible. By Claim 1, we can write $R_2^2$ as follows.
\begin{align}
    &\frac{\sqrt{n}}{\P\left[G_g\right]}\Q\left[\check\varphi^\ast(Z;\widehat\Q)-G_g\psi\right]\label{R22_term1}\\
    &+\frac{\sqrt{n}}{\P\left[G_g\right]}\sum_{r=2}^{\tau}\Q\left[\frac{C_r-\widehat\E\left[C_r\mid C_{r-1}=1,\F{r}\right]C_{r-1}}{\Krhat{\tau}{}}\left(\check\varphi^\ast(Z;\widehat\Q)-G_g\psi-\widehat\P\left[\check\varphi^\ast(Z;\widehat\Q)-G_g\psi\mid \F{r}\right]\right)\right]\label{R22_term2},
\end{align}
where \eqref{R22_term1} corresponds to the second remainder term, $R_2$, arising from remainder calculations with the full data influence functions, except the nuisance functions are now estimated using observed data. The calculations follow analogously to those in the proof of \Cref{thm:remainder_full}, with the estimators $\widehat m(X)$ and $\widehat\omega(Z)$ replaced by $m(X;\widehat\Q)$ and $\omega(Z;\widehat\Q)$, respectively, as defined in \Cref{sec:Qr}. We use that $\omega(Z;\widehat\Q)$ can be expressed as $\kappa(X;\widehat\Q)$ times the indicator of being never-treated, $B$, or not-yet-treated, $1-D_{s+\delta}$, respectively. This representation implies that $\Q\left[\omega(Z;\widehat\Q)\Y\right]=\Q\left[\omega(Z;\widehat\Q)m(X)\right]$ by the same reasoning used in the proof of \Cref{thm:remainder_full}.

We consider the term \eqref{R22_term2}.
It follows analogously to the proof of Claim 2, first conditioning on the random vector $(C_{r-1},Z)$ and realizing that 
    $\E\left[C_r\mid C_{r-1},Z\right]=C_{r-1}\left(1-\lambda(r,\F{r})\right)$ under \cref{ass:indepcensoring}, then conditioning on the random vector $(C_{r-1},\F{r})$ and realizing that
\begin{align*}
    C_{r-1}\P\left[\check\varphi^\ast(Z;\widehat\Q)-G_g\psi\mid C_{r-1},\F{r}\right]
    &=C_{r-1}\P\left[\check\varphi^\ast(Z;\widehat\Q)-G_g\psi\mid\F{r}\right],
\end{align*}
again by \cref{ass:indepcensoring}, that
\begin{align*}
&\eqref{R22_term2}=\\\hspace{1mm}&\sqrt{n}\Q\left[\sum_{r=2}^{\tau}\frac{\left(\widehat\lambda(r,\F{r}-\lambda(r,\F{r})\right)C_{r-1}}{\Krhat{r}{}}\left(\P\left[\check\varphi^\ast(Z;\widehat\Q)-G_g\psi\mid\F{r}\right]-\widehat\P\left[\check\varphi^\ast(Z;\widehat\Q)-G_g\psi\mid \F{r}\right]\right)\right]\\
\leq\hspace{1mm}&\sqrt{n}\sum_{r=2}^{\tau}\Q\left[\frac{\left(\widehat\lambda(r,\F{r}-\lambda(r,\F{r})\right)^2C_{r-1}}{\Krhat{r}{}^2}\right]^{\tfrac{1}{2}}\\&\times\Q\left[\left(\P\left[\check\varphi^\ast(Z;\widehat\Q)-G_g\psi\mid\F{r}\right]-\widehat\P\left[\check\varphi^\ast(Z;\widehat\Q)-G_g\psi\mid \F{r}\right]\right)^2\right]^{\tfrac{1}{2}},
\end{align*}
by the Cauchy-Schwarz inequality, where
$$\widehat\P\left[\check\varphi^\ast(Z;\widehat\Q)-G_g\psi\mid \F{r}\right]=\widehat\P\left[\check\varphi^\ast(Z;\widehat\Q)\mid\F{r}\right]-\widehat\P\left[G_g\mid \F{r}\right]\psi.$$
This combined with the results of \Cref{thm:remainder_full} gives us the conditions needed for $R^2_2=o_p(1)$, which implies that
\begin{align*}
    \sqrt{n}\left(\widehat\psi^i-\psi^i\right)=\hspace{1mm}&\sqrt{n}\Qn\left[\varphi^i(Z;\Q,\psi^i)\right]+o_p(1),
\end{align*}
for $i\in\{nev,ny\}$, as wanted.
\end{proof}

Again, we will state and prove the inference result of the full-data efficient estimator for the exposure-aggregated estimand as this is used in the proof of \Cref{thm:remainder_agg_obs}.

\begin{thm} \label{thm:remainder_agg} Let \cref{ass:positivity} be satisfied. Let $e\in\{0,\dots,\bar g - 2(\delta +1)-1\}$. 
\begin{itemize}
    \item[(i)] Let $$\widehat\theta_e^{\ast,nev}=\sum_{g\in\barG}\frac{\Pn\left[G_g\right]}{\sum_{h\in\barG}\Pn\left[G_h\right]}\widehat\psi_{g+e,g,\delta}^{\ast,nev},$$ where $\widehat\psi_{g+e,g,\delta}^{\ast,nev}$ is as defined in \Cref{thm:remainder_full} with consistent estimators, $\widehat\omega_g^{n e v}(Z)$ and $\widehat m_{g+e,g,\delta}^{n e v}(X)$, for $g\in\barG$. This estimator solves the efficient estimating equation. Suppose that at least one of the following conditions hold for all $g\in\barG$.
    \begin{itemize}
        \item[a.] (Sample-splitting) The estimators, $\widehat\omega_g^{n e v}(Z)$ and $\widehat m_{g+e,g,\delta}^{n e v}(X)$, are obtained from a sample independent of the one used to obtain $\widehat\psi_{g+e,g,\delta}^{\ast,nev}$.
        \item[b.] (Donsker condition) The quantity,
        \begin{align*}
        \check\varphi^{\ast,nev}_{g+e,g,\delta}(Z;\widehat\P)=\left(G_{g}-\widehat\omega_g^{n e v}(Z)\right)\left(Y_{g+e}-Y_{g-\delta-1}-\widehat m_{g+e,g,\delta}^{n e v}(X)\right),
        \end{align*}
        falls within a $\P$-Donsker class with probability approaching one.
    \end{itemize}
    Finally, if the quantity,
    $$\P\left[\left(\omega_g^{n e v}(Z)-\widehat\omega_g^{n e v}(Z)\right)^2\right]^{1/2}\P\left[\left(m_{g+e,g,\delta}^{n e v}(X)-\widehat m_{g+e,g,\delta}^{n e v}(X)\right)^2\right]^{1/2}$$
    is $o_p(n^{-1/2})$, then it follows that
    $$\sqrt{n}\left(\widehat\theta_e^{\ast,nev}-\theta_e^{\ast,nev}\right)=\sqrt{n}\Pn\left[\phi\left(Z;\P,\beta_{e,g}^{\ast},\psi^{\ast,nev}_{g+e,g,\delta}\right)\right]+o_p(1).$$
    
    \item[(ii)] Let $$\widehat\theta_e^{\ast,ny}=\sum_{g\in\barG}\frac{\Pn\left[G_g\right]}{\sum_{h\in\barG}\Pn\left[G_h\right]}\widehat\psi_{g+e,g,\delta}^{\ast,ny},$$ where $\widehat\psi_{g+e,g,\delta}^{\ast,ny}$ is as defined in \Cref{thm:remainder_full} with consistent estimators, $\widehat\omega_{s,g,\delta}^{n y}(Z)$ and $\widehat m_{s,g,\delta}^{n y}(X)$, for $s=g-\delta,\dots,g+e$ and $g\in\barG$. This estimator solves the efficient estimating equation. Suppose that at least one of the following conditions hold for all $g\in\barG$.
    \begin{itemize}
        \item[a.] (Sample-splitting) The estimators, $\widehat\omega_{s,g,\delta}^{n y}(Z)$ and $\widehat m_{s,\delta}^{n y}(X)$, for $s=g-\delta,\dots,g+e$. are obtained from a sample independent of the one used to obtain $\widehat\psi_{g+e,g,\delta}^{\ast,ny}$.
        \item[b.] (Donsker condition) The quantity,
        \begin{align*}
            \check\varphi^{\ast,ny}_{g+e,g,\delta}(Z;\widehat\P)=\sum_{s=g-\delta}^{g+e}\left(G_g-\widehat\omega_{s,g,\delta}^{n y}(Z)\right)\left(\Delta Y_s- \widehat m_{s,\delta}^{n y}(X)\right),
        \end{align*}
        falls within a $\P$-Donsker class with probability approaching one.
    \end{itemize}
    Finally, if the quantities,
    $$\P\left[\left(\omega_{s,g,\delta}^{n y}(Z)-\widehat\omega_{s,g,\delta}^{n y}(Z)\right)^2\right]^{1/2}\P\left[\left(m_{s,\delta}^{n y}(X)-\widehat m_{s,\delta}^{n y}(X)\right)^2\right]^{1/2}  \text{ for }s=g-\delta,\dots,g+e,$$
    are $o_p(n^{-1/2})$, then it follows that
    $$\sqrt{n}\left(\widehat\theta_e^{\ast,ny}-\theta_e^{\ast,ny}\right)=\sqrt{n}\Pn\left[\phi\left(Z;\P,\beta_{e,g}^{\ast},\psi^{\ast,nev}_{g+e,g,\delta}\right)\right]+o_p(1).$$
\end{itemize}
\end{thm}
\begin{proof}[Proof of \Cref{thm:remainder_agg}]
    We will consider both cases simultaneously, considering the estimator
\begin{align*}
    \widehat\theta_e^{\ast,i}=\sum_{g\in\barG}\betaast{(\Pn)}\ATTihat=\sum_{g\in\barG}\frac{\Pn\left[G_g\right]}{\sum_{h\in\barG}\Pn\left[G_h\right]}\ATTihat,
\end{align*}
for $i\in\{nev,ny\}$, as defined in \labelcref{eq:thetahat}. Following the arguments on product estimators in \Cref{sec:inference} of the main text, it suffices to consider the von Mises expansion of $$\sqrt{n}\left(\betaast{(\Pn)}- \betaast(\P)\right)$$ since we have already established under which conditions $$\sqrt{n}\left(\ATTihat-\ATTi\right)=\sqrt{n}\Pn\left[\varphi_{g+e,g,\delta}^{\ast,i}(Z;\P,\ATTi)\right] + o_p(1)$$ for $i\in\{nev,ny\}$ in \Cref{thm:remainder_full}. By algebraic manipulation, we obtain that
\begin{align*}
    \sqrt{n}\left(\betaast{(\Pn)}- \betaast(\P)\right)=\hspace{1mm}&\sqrt{n}\left(\frac{\Pn[G_g]}{\Pn[\A]}- \frac{\P[G_g]}{\P[\A]}\right)\\=\hspace{1mm}&\sqrt{n}\Pn\left[\frac{\A}{\P[\A]}\left(G_g-\frac{\P[G_g]}{\P[\A]}\right)\right]\\&+ \underbrace{\left(1 - \frac{\Pn[\A]}{\P[\A]}\right)}_{o_p(1)}\sqrt{n}\left(\frac{\Pn[G_g]}{\Pn[\A]}- \frac{\P[G_g]}{\P[\A]}\right),
\end{align*}
and thus, rewriting yields that
\begin{align*}
    \left(1 - o_p(1)\right)\sqrt{n}\left(\frac{\Pn[G_g]}{\Pn[\A]}- \frac{\P[G_g]}{\P[\A]}\right)&=\sqrt{n}\Pn\left[\frac{\A}{\P[\A]}\left(G_g-\frac{\P[G_g]}{\P[\A]}\right)\right].
\end{align*}
Since the right-hand side is $O_p(1)$ by the Central Limit Theorem, and $\left(1 - o_p(1)\right)^{-1}=O_p(1)$, we conclude that
\begin{align*}
    \sqrt{n}\left(\frac{\Pn[G_g]}{\Pn[\A]}- \frac{\P[G_g]}{\P[\A]}\right)&=O_p(1),
\end{align*}
hence
\begin{align*}
    \sqrt{n}\left(\betaast{(\Pn)}- \betaast(\P)\right)&=\sqrt{n}\left(\frac{\Pn[G_g]}{\Pn[\A]}- \frac{\P[G_g]}{\P[\A]}\right)\\
    &=\sqrt{n}\Pn\left[\frac{\A}{\P[\A]}\left(G_g-\frac{\P[G_g]}{\P[\A]}\right)\right] + o_p(1).
\end{align*}
These arguments relied on nothing but the positivity of $\P[\A]$, which follows by \cref{ass:positivity}, hence by the arguments of \Cref{sec:inference}, the asymptotic behavior of the product estimand follows under \cref{ass:positivity} and the conditions of \Cref{thm:remainder_full}.
\end{proof}


\begin{proof}[Proof of \Cref{thm:remainder_agg_obs}]
As in \Cref{sec:inference}, we observe by pure manipulation,
\begin{align*}
    \sqrt{n}\left(\widehat\theta_{e}^i- \theta_{e}^i(\Q)\right)=\hspace{1mm}&\sqrt{n}\left(\sum_{g\in\barG}\betahat\ATTiobshat- \sum_{g\in\barG}\betaobs\ATTiobs\right)\\=\hspace{1mm}&\sum_{g\in\barG}\Bigg\{\sqrt{n}\betaobs\left(\ATTiobshat- \ATTiobs\right)+\sqrt{n}\ATTiobs\left(\betahat - \betaobs\right)\\& + \frac{1}{\sqrt{n}}\sqrt{n}\left(\betahat - \betaobs\right)\sqrt{n}\left(\ATTiobshat- \ATTiobs\right)\Bigg\},
\end{align*}
where it follows from \Cref{thm:remainder_obs} that 
\begin{align*}
    \sqrt{n}\left(\ATTiobshat- \ATTiobs\right)=\Qn\left[\varphi^i_{g+e,g,\delta}\left(\C,\F{\C};\Q,\ATTiobs\right)\right] + o_p(1)=O_p(1),
\end{align*}
under the exact conditions listed in the theorem. We will consider $\sqrt{n}\left(\betahat - \betaobs\right)$. Recall that $\betahat$ solves the estimating equation as defined in \labelcref{esteq:betaobs2},
\begin{align*}
    \Qn\left[\IFdaggerobsbeta{\widehat\Q}{\betahat}\right]=0,
\end{align*}
where we recall the notation,
\begin{align*}
    \IFdaggerobsbeta{Q_{P,R}}{\betaobs}=\hspace{1mm}&\frac{C_\tau}{\Kr{\tau}{}}\A\left(G_g-\betaobs\right)\\&-\sum_{r=2}^\tau\frac{C_r-\left(1-\lambda(r,\F{r})\right)C_{r-1}}{\Kr{r}{}}P\left[\A\left(G_g-\betaobs\right)\mid \F{r}\right]\\
    =\hspace{1mm}&\sum_{h\in\barG}\E_P\left[G_h\right]\Phi_{e,g}(\C,\F{\C};Q_{P,R},\betaobs).
\end{align*}
By algebraic manipulation, we obtain that
\begin{align}
    \sqrt{n}\left(\betahat - \betaobs\right)=\hspace{1mm}&\sqrt{n}\Qn\left[\IFobsbeta{\betaobs}\right]\notag\\
    &+\frac{\sqrt{n}}{\sum_{h\in\barG}\P\left[G_h\right]}\left(\Qn-\Q\right)\left[\IFdaggerobsbeta{\widehat\Q}{\betaobs}-\IFdaggerobsbeta{\Q}{\betaobs}\right]\tag{$R_1$}\\
    &+\left(1-\frac{\sum_{h\in\barG}\Qn\left[\frac{C_{\tau}}{\widehat\varpi_R(\tau,\F{\tau})}G_h-\sum_{r=2}^{\tau}\frac{C_r-\left(1-\widehat\lambda(r,\F{r})\right)C_{r-1}}{\widehat\varpi_R(r,\F{r})}\widehat\P\left[G_h\mid \F{r}\right]\right]}{\sum_{h\in\barG}\P\left[G_h\right]}\right)\notag\\&\times\sqrt{n}\left(\betahat - \betaobs\right) \tag{$R^1_2$}\\
&+ \frac{\sqrt{n}}{\sum_{h\in\barG}\P\left[G_h\right]}\Q\left[\IFdaggerobsbeta{\widehat\Q}{\betaobs}\right]
\tag{$R^2_2$}
\end{align}
using that 
\begin{align*}
    &\Qn\left[\IFdaggerobsbeta{\widehat\Q}{\betaobs}\right]\\&=\sum_{h\in\barG}\Qn\left[\frac{C_{\tau}}{\widehat\varpi_R(\tau,\F{\tau})}G_h-\sum_{r=2}^{\tau}\frac{C_r-\left(1-\widehat\lambda(r,\F{r})\right)C_{r-1}}{\widehat\varpi_R(r,\F{r})}\widehat\P\left[G_h\mid \F{r}\right]\right]\left(\betahat - \betaobs\right),
\end{align*}
and $\Q\left[\IFdaggerobsbeta{\Q}{\betaobs}\right]=0$ by mean zero properties of the influence function $\IFobsbeta{\betaobs}$.
It follows directly by Claim 2 from the proof of \Cref{thm:remainder_obs} that under the conditions of the theorem,
\begin{align*}
    R_2^1=o_p(\sqrt{n}|\betahat-\betaobs{}|).
\end{align*}
Now, we consider $R_2^2$, for which it follows by Claim 1 in the proof of \Cref{thm:remainder_obs},
\begin{align}
    &\Q\left[\IFdaggerobsbeta{\widehat\Q}{\betaobs}\right]\notag\\=\hspace{1mm}&\Q\left[\A\left(G_g-\betaobs{}\right)\right]\label{betaobs_R2_1} \\&+ \Q\left[\sum_{r=2}^\tau\frac{C_r-\left(1-\widehat\lambda(r,\F{r})\right)C_{r-1}}{\Krhat{r}{}}\left(\A\left(G_g-\betaobs{}\right)-\widehat\P\left[\A\left(G_g-\betaobs{}\right)\mid \F{r}\right]\right)\right].\label{betaobs_R2_2}
\end{align}
We observe that $\eqref{betaobs_R2_1}=0$,
and it follows that
\begin{align*}
\eqref{betaobs_R2_2}=\sum_{r=2}^\tau\Q\Bigg[&\frac{\left(\lambda(r,\F{r})-\widehat\lambda(r,\F{r})\right)C_{r-1}}{\Krhat{r}{}}\\&\times\left(\P\left[\A\left(G_g-\betaobs{}\right)\mid \F{r}\right]-\widehat\P\left[\A\left(G_g-\betaobs{}\right)\mid \F{r}\right]\right)\Bigg]\\
    =\sum_{r=2}^\tau\Bigg\{\Q\Bigg[&\frac{\left(\lambda(r,\F{r})-\widehat\lambda(r,\F{r})\right)C_{r-1}}{\Krhat{r}{}}\left(\P\left[G_g\mid \F{r}\right]-\widehat\P\left[G_g\mid \F{r}\right]\right)\Bigg]\\
    +\sum_{h\in\barG}&\Q\Bigg[\frac{\left(\lambda(r,\F{r})-\widehat\lambda(r,\F{r})\right)C_{r-1}}{\Krhat{r}{}}\left(\P\left[G_h\mid \F{r}\right]-\widehat\P\left[G_h\mid \F{r}\right]\right)\Bigg]\betaobs{}\Bigg\},
\end{align*}
by arguments similar to those in the proof of \Cref{thm:remainder_obs}, since 
$$\widehat\P\left[\A\left(G_g-\betaobs{}\right)\mid \F{r}\right]=\widehat\P\left[G_g\mid\F{r}\right]-\sum_{h\in\barG}\widehat\P\left[G_h\mid \F{r}\right]\betaobs{}.$$
Again, by the Cauchy-Schwarz inequality,
\begin{align*}
    &\Q\Bigg[\frac{\left(\lambda(r,\F{r})-\widehat\lambda(r,\F{r})\right)C_{r-1}}{\Krhat{r}{}}\left(\P\left[G_g\mid \F{r}\right]-\widehat\P\left[G_g\mid \F{r}\right]\right)\Bigg]\\\leq\hspace{1mm}&\Q\left[\frac{\left(\lambda(r,\F{r})-\widehat\lambda(r,\F{r})\right)^2C_{r-1}}{\Krhat{r}{}^2}\right]^{\tfrac{1}{2}}\Q\left[\left(\P\left[G_g\mid \F{r}\right]-\widehat\P\left[G_g\mid \F{r}\right]\right)^2\right]^{\tfrac{1}{2}},
\end{align*}
which concludes the proof.
\end{proof}
\end{document}

%% file: table_DGP2_ny_t_geq_g_minus_delta.tex
\begin{table}[H]
\fontsize{5.0pt}{6.0pt}\selectfont
\begin{tabular*}{\linewidth}{@{\extracolsep{\fill}}lccccccccccccccc}
\toprule
 &  &  & \multicolumn{10}{c}{{ATT}} & \multicolumn{3}{c}{{Exposure-agg. ATT}} \\ 
\cmidrule(lr){4-13} \cmidrule(lr){14-16}
Time &  &  & \multicolumn{1}{c}{{2}} & \multicolumn{2}{c}{{3}} & \multicolumn{3}{c}{{4}} & \multicolumn{4}{c}{{5}} &  &  &  \\ 
\cmidrule(lr){4-4} \cmidrule(lr){5-6} \cmidrule(lr){7-9} \cmidrule(lr){10-13}
Group / Exposure &  &  & 2 & 2 & 3 & 2 & 3 & 4 & 2 & 3 & 4 & 5 & 0 & 1 & 2 \\ 
\specialrule{1pt}{2pt}{2pt}
\multicolumn{16}{l}{{\bfseries DGP true causal values}} \\[2.5pt] 
\specialrule{1pt}{2pt}{2pt}
True value &   &   & 0.00 & 0.20 & 0.00 & 0.40 & 0.20 & 0.00 & 0.60 & 0.40 & 0.20 & 0.00 & 0.00 & 0.20 & 0.40 \\ 
\specialrule{1pt}{2pt}{2pt}
\multicolumn{16}{l}{{\bfseries Observed data EIF}} \\[2.5pt] 
\specialrule{1pt}{2pt}{2pt}
\rowcolor[HTML]{F2F2F2}
\multicolumn{16}{l}{{\bfseries Statistic \hspace{1.2cm} n \hspace{0.55cm} N}} \\ 
Bias & 1000 & 2000 & 0.00 & 0.01 & -0.01 & 0.01 & -0.01 & 0.00 & -0.02 & -0.02 & -0.01 & -0.01 & -0.01 & -0.01 & -0.01 \\
\bottomrule
\end{tabular*}
\end{table}

%% file: table_DGP2_nev_t_geq_g_minus_delta.tex
\begin{table}[H]
\fontsize{5.0pt}{6.0pt}\selectfont
\begin{tabular*}{\linewidth}{@{\extracolsep{\fill}}lccccccccccccccc}
\toprule
 &  &  & \multicolumn{10}{c}{{ATT}} & \multicolumn{3}{c}{{Exposure-agg. ATT}} \\ 
\cmidrule(lr){4-13} \cmidrule(lr){14-16}
Time &  &  & \multicolumn{1}{c}{{2}} & \multicolumn{2}{c}{{3}} & \multicolumn{3}{c}{{4}} & \multicolumn{4}{c}{{5}} &  &  &  \\ 
\cmidrule(lr){4-4} \cmidrule(lr){5-6} \cmidrule(lr){7-9} \cmidrule(lr){10-13}
Group / Exposure &  &  & 2 & 2 & 3 & 2 & 3 & 4 & 2 & 3 & 4 & 5 & 0 & 1 & 2 \\ 
\specialrule{1pt}{2pt}{2pt}
\multicolumn{16}{l}{{\bfseries DGP true causal values}} \\[2.5pt] 
\specialrule{1pt}{2pt}{2pt}
True value &   &   & 0.00 & 0.20 & 0.00 & 0.40 & 0.20 & 0.00 & 0.60 & 0.40 & 0.20 & 0.00 & 0.00 & 0.20 & 0.40 \\ 
\specialrule{1pt}{2pt}{2pt}
\multicolumn{16}{l}{{\bfseries Observed data EIF}} \\[2.5pt] 
\specialrule{1pt}{2pt}{2pt}
\rowcolor[HTML]{F2F2F2}
\multicolumn{16}{l}{{\bfseries Statistic \hspace{1.2cm} n \hspace{0.55cm} N}} \\ 
Bias & 1000 & 2000 & -0.02 & 0.00 & -0.02 & 0.03 & 0.00 & -0.01 & 0.02 & 0.01 & 0.02 & 0.00 & -0.01 & 0.00 & 0.02 \\
\bottomrule
\end{tabular*}
\end{table}

%% file: table_DGP2_t_less_g_minus_delta.tex
\begin{table}[H]
\fontsize{5.0pt}{6.0pt}\selectfont
\begin{tabular*}{\linewidth}{@{\extracolsep{\fill}}lcccccccccccccc}
\toprule
 &  &  & \multicolumn{6}{c}{{Parallel trends on not-yet-treated}} & \multicolumn{6}{c}{{Parallel trends on never-treated}} \\ 
\cmidrule(lr){4-9} \cmidrule(lr){10-15}
Time &  &  & \multicolumn{3}{c}{{2}} & \multicolumn{2}{c}{{3}} & \multicolumn{1}{c}{{4}} & \multicolumn{3}{c}{{2}} & \multicolumn{2}{c}{{3}} & \multicolumn{1}{c}{{4}} \\ 
\cmidrule(lr){4-6} \cmidrule(lr){7-8} \cmidrule(lr){9-9} \cmidrule(lr){10-12} \cmidrule(lr){13-14} \cmidrule(lr){15-15}
Group / Exposure &  &  & 3 & 4 & 5 & 4 & 5 & 5 & 3 & 4 & 5 & 4 & 5 & 5 \\ 
\specialrule{1pt}{2pt}{2pt}
\multicolumn{15}{l}{{\bfseries DGP true causal values}} \\[2.5pt] 
\specialrule{1pt}{2pt}{2pt}
True value &   &   & 0.00 & 0.00 & 0.00 & 0.00 & 0.00 & 0.00 & 0.00 & 0.00 & 0.00 & 0.00 & 0.00 & 0.00 \\ 
\specialrule{1pt}{2pt}{2pt}
\multicolumn{15}{l}{{\bfseries Observed data EIF}} \\[2.5pt] 
\specialrule{1pt}{2pt}{2pt}
\rowcolor[HTML]{F2F2F2}
\multicolumn{15}{l}{{\bfseries Statistic \hspace{1.2cm} n \hspace{0.55cm} N}} \\ 
Bias & 1000 & 2000 & 0.00 & 0.00 & 0.00 & 0.00 & 0.00 & 0.00 & 0.00 & 0.01 & 0.00 & 0.00 & 0.00 & 0.00 \\
\bottomrule
\end{tabular*}
\end{table}

%% file: table_DGP2_calendar.tex
\begin{table}[H]
\fontsize{5.0pt}{6.0pt}\selectfont
\begin{tabular*}{\linewidth}{@{\extracolsep{\fill}}lccccccccccc}
\toprule
 &  &  & \multicolumn{3}{c}{{Calendar time scale}} & \multicolumn{3}{c}{{Full data EIF}} & \multicolumn{3}{c}{{Obs. data EIF}} \\ 
\cmidrule(lr){4-6} \cmidrule(lr){7-9} \cmidrule(lr){10-12}
Exposure &  &  & 0 & 1 & 2 & 0 & 1 & 2 & 0 & 1 & 2 \\ 
\specialrule{1pt}{2pt}{2pt}
\multicolumn{12}{l}{{\bfseries DGP true causal values}} \\[2.5pt] 
\specialrule{1pt}{2pt}{2pt}
True value &   &   & 0.00 & 0.20 & 0.40 & 0.00 & 0.20 & 0.40 & 0.00 & 0.20 & 0.40 \\ 
\specialrule{1pt}{2pt}{2pt}
\multicolumn{12}{l}{{\bfseries Parallel trends based on never-treated}} \\[2.5pt] 
\specialrule{1pt}{2pt}{2pt}
\rowcolor[HTML]{F2F2F2}
\multicolumn{12}{l}{{\bfseries Statistic \hspace{1.2cm} n \hspace{0.55cm} N}} \\ 
Bias & 1e+05 & 2000 & -0.01 & -0.02 & 0.00 & 0.00 & 0.00 & 0.00 & 0.00 & 0.01 & 0.02 \\ 
Absolute bias & 1e+05 & 2000 & 0.04 & 0.06 & 0.09 & 0.01 & 0.01 & 0.02 & 0.01 & 0.02 & 0.03 \\
\bottomrule
\end{tabular*}
\end{table}

%% file: table_DGP3_ny_t_geq_g_minus_delta.tex
\begin{table}[H]
\fontsize{5.0pt}{6.0pt}\selectfont
\begin{tabular*}{\linewidth}{@{\extracolsep{\fill}}lccccccccccccccc}
\toprule
 &  &  & \multicolumn{10}{c}{{ATT}} & \multicolumn{3}{c}{{Exposure-agg. ATT}} \\ 
\cmidrule(lr){4-13} \cmidrule(lr){14-16}
Time &  &  & \multicolumn{1}{c}{{2}} & \multicolumn{2}{c}{{3}} & \multicolumn{3}{c}{{4}} & \multicolumn{4}{c}{{5}} &  &  &  \\ 
\cmidrule(lr){4-4} \cmidrule(lr){5-6} \cmidrule(lr){7-9} \cmidrule(lr){10-13}
Group / Exposure &  &  & 2 & 2 & 3 & 2 & 3 & 4 & 2 & 3 & 4 & 5 & 0 & 1 & 2 \\ 
\specialrule{1pt}{2pt}{2pt}
\multicolumn{16}{l}{{\bfseries DGP true causal values}} \\[2.5pt] 
\specialrule{1pt}{2pt}{2pt}
True value &   &   & 1.87 & 3.37 & 2.86 & 4.87 & 4.36 & 3.87 & 6.37 & 5.86 & 5.37 & 4.88 & 3.52 & 4.48 & 5.42 \\ 
\specialrule{1pt}{2pt}{2pt}
\multicolumn{16}{l}{{\bfseries Observed data EIF}} \\[2.5pt] 
\specialrule{1pt}{2pt}{2pt}
\rowcolor[HTML]{F2F2F2}
\multicolumn{16}{l}{{\bfseries Statistic \hspace{1.2cm} n \hspace{0.55cm} N}} \\ 
Bias & 1000 & 2000 & -0.01 & 0.00 & 0.00 & 0.01 & 0.00 & -0.01 & -0.02 & -0.01 & -0.01 & -0.01 & -0.01 & -0.01 & 0.00 \\
\bottomrule
\end{tabular*}
\end{table}

%% file: table_DGP3_nev_t_geq_g_minus_delta.tex
\begin{table}[H]
\fontsize{5.0pt}{6.0pt}\selectfont
\begin{tabular*}{\linewidth}{@{\extracolsep{\fill}}lccccccccccccccc}
\toprule
 &  &  & \multicolumn{10}{c}{{ATT}} & \multicolumn{3}{c}{{Exposure-agg. ATT}} \\ 
\cmidrule(lr){4-13} \cmidrule(lr){14-16}
Time &  &  & \multicolumn{1}{c}{{2}} & \multicolumn{2}{c}{{3}} & \multicolumn{3}{c}{{4}} & \multicolumn{4}{c}{{5}} &  &  &  \\ 
\cmidrule(lr){4-4} \cmidrule(lr){5-6} \cmidrule(lr){7-9} \cmidrule(lr){10-13}
Group / Exposure &  &  & 2 & 2 & 3 & 2 & 3 & 4 & 2 & 3 & 4 & 5 & 0 & 1 & 2 \\ 
\specialrule{1pt}{2pt}{2pt}
\multicolumn{16}{l}{{\bfseries DGP true causal values}} \\[2.5pt] 
\specialrule{1pt}{2pt}{2pt}
True value &   &   & 1.87 & 3.37 & 2.86 & 4.87 & 4.36 & 3.87 & 6.37 & 5.86 & 5.37 & 4.88 & 3.52 & 4.48 & 5.42 \\ 
\specialrule{1pt}{2pt}{2pt}
\multicolumn{16}{l}{{\bfseries Observed data EIF}} \\[2.5pt] 
\specialrule{1pt}{2pt}{2pt}
\rowcolor[HTML]{F2F2F2}
\multicolumn{16}{l}{{\bfseries Statistic \hspace{1.2cm} n \hspace{0.55cm} N}} \\ 
Bias & 1000 & 2000 & -0.03 & -0.01 & -0.01 & 0.02 & 0.00 & -0.01 & 0.01 & 0.02 & 0.01 & -0.01 & -0.01 & 0.00 & 0.02 \\
\bottomrule
\end{tabular*}
\end{table}

%% file: table_DGP3_t_less_g_minus_delta.tex
\begin{table}[H]
\fontsize{5.0pt}{6.0pt}\selectfont
\begin{tabular*}{\linewidth}{@{\extracolsep{\fill}}lcccccccccccccc}
\toprule
 &  &  & \multicolumn{6}{c}{{Parallel trends on not-yet-treated}} & \multicolumn{6}{c}{{Parallel trends on never-treated}} \\ 
\cmidrule(lr){4-9} \cmidrule(lr){10-15}
Time &  &  & \multicolumn{3}{c}{{2}} & \multicolumn{2}{c}{{3}} & \multicolumn{1}{c}{{4}} & \multicolumn{3}{c}{{2}} & \multicolumn{2}{c}{{3}} & \multicolumn{1}{c}{{4}} \\ 
\cmidrule(lr){4-6} \cmidrule(lr){7-8} \cmidrule(lr){9-9} \cmidrule(lr){10-12} \cmidrule(lr){13-14} \cmidrule(lr){15-15}
Group / Exposure &  &  & 3 & 4 & 5 & 4 & 5 & 5 & 3 & 4 & 5 & 4 & 5 & 5 \\ 
\specialrule{1pt}{2pt}{2pt}
\multicolumn{15}{l}{{\bfseries DGP true causal values}} \\[2.5pt] 
\specialrule{1pt}{2pt}{2pt}
True value &   &   & 0.00 & 0.00 & 0.00 & 0.00 & 0.00 & 0.00 & 0.00 & 0.00 & 0.00 & 0.00 & 0.00 & 0.00 \\ 
\specialrule{1pt}{2pt}{2pt}
\multicolumn{15}{l}{{\bfseries Observed data EIF}} \\[2.5pt] 
\specialrule{1pt}{2pt}{2pt}
\rowcolor[HTML]{F2F2F2}
\multicolumn{15}{l}{{\bfseries Statistic \hspace{1.2cm} n \hspace{0.55cm} N}} \\ 
Bias & 1000 & 2000 & 0.00 & 0.00 & 0.00 & 0.00 & 0.00 & 0.00 & 0.00 & 0.01 & 0.00 & 0.00 & 0.00 & 0.00 \\
\bottomrule
\end{tabular*}
\end{table}

%% file: table_DGP3_calendar.tex
\begin{table}[H]
\fontsize{5.0pt}{6.0pt}\selectfont
\begin{tabular*}{\linewidth}{@{\extracolsep{\fill}}lccccccccccc}
\toprule
 &  &  & \multicolumn{3}{c}{{Calendar time scale}} & \multicolumn{3}{c}{{Full data EIF}} & \multicolumn{3}{c}{{Obs. data EIF}} \\ 
\cmidrule(lr){4-6} \cmidrule(lr){7-9} \cmidrule(lr){10-12}
Exposure &  &  & 0 & 1 & 2 & 0 & 1 & 2 & 0 & 1 & 2 \\ 
\specialrule{1pt}{2pt}{2pt}
\multicolumn{12}{l}{{\bfseries DGP true causal values}} \\[2.5pt] 
\specialrule{1pt}{2pt}{2pt}
True value &   &   & 3.52 & 4.48 & 5.42 & 3.52 & 4.48 & 5.42 & 3.52 & 4.48 & 5.42 \\ 
\specialrule{1pt}{2pt}{2pt}
\multicolumn{12}{l}{{\bfseries Parallel trends based on never-treated}} \\[2.5pt] 
\specialrule{1pt}{2pt}{2pt}
\rowcolor[HTML]{F2F2F2}
\multicolumn{12}{l}{{\bfseries Statistic \hspace{1.2cm} n \hspace{0.55cm} N}} \\ 
Bias & 1e+05 & 2000 & -0.51 & -0.35 & -0.16 & 0.00 & 0.00 & 0.00 & 0.00 & 0.01 & 0.03 \\ 
Absolute bias & 1e+05 & 2000 & 0.51 & 0.35 & 0.18 & 0.02 & 0.02 & 0.02 & 0.02 & 0.03 & 0.04 \\
\bottomrule
\end{tabular*}
\end{table}

%% file: table_DGP4_ny_t_geq_g_minus_delta.tex
\begin{table}[H]
\fontsize{5.0pt}{6.0pt}\selectfont
\begin{tabular*}{\linewidth}{@{\extracolsep{\fill}}lccccccccccccccc}
\toprule
 &  &  & \multicolumn{10}{c}{{ATT}} & \multicolumn{3}{c}{{Exposure-agg. ATT}} \\ 
\cmidrule(lr){4-13} \cmidrule(lr){14-16}
Time &  &  & \multicolumn{1}{c}{{2}} & \multicolumn{2}{c}{{3}} & \multicolumn{3}{c}{{4}} & \multicolumn{4}{c}{{5}} &  &  &  \\ 
\cmidrule(lr){4-4} \cmidrule(lr){5-6} \cmidrule(lr){7-9} \cmidrule(lr){10-13}
Group / Exposure &  &  & 2 & 2 & 3 & 2 & 3 & 4 & 2 & 3 & 4 & 5 & 0 & 1 & 2 \\ 
\specialrule{1pt}{2pt}{2pt}
\multicolumn{16}{l}{{\bfseries DGP true causal values}} \\[2.5pt] 
\specialrule{1pt}{2pt}{2pt}
True value &   &   & 2.00 & 3.50 & 3.00 & 5.00 & 4.50 & 4.00 & 6.50 & 6.00 & 5.50 & 5.00 & 3.65 & 4.62 & 5.57 \\ 
\specialrule{1pt}{2pt}{2pt}
\multicolumn{16}{l}{{\bfseries Observed data EIF}} \\[2.5pt] 
\specialrule{1pt}{2pt}{2pt}
\rowcolor[HTML]{F2F2F2}
\multicolumn{16}{l}{{\bfseries Statistic \hspace{1.2cm} n \hspace{0.55cm} N}} \\ 
Bias & 1000 & 2000 & 0.00 & 0.01 & -0.01 & 0.01 & -0.01 & -0.01 & -0.02 & -0.02 & -0.01 & -0.01 & -0.01 & -0.01 & -0.01 \\
\bottomrule
\end{tabular*}
\end{table}

%% file: table_DGP4_nev_t_geq_g_minus_delta.tex
\begin{table}[H]
\fontsize{5.0pt}{6.0pt}\selectfont
\begin{tabular*}{\linewidth}{@{\extracolsep{\fill}}lccccccccccccccc}
\toprule
 &  &  & \multicolumn{10}{c}{{ATT}} & \multicolumn{3}{c}{{Exposure-agg. ATT}} \\ 
\cmidrule(lr){4-13} \cmidrule(lr){14-16}
Time &  &  & \multicolumn{1}{c}{{2}} & \multicolumn{2}{c}{{3}} & \multicolumn{3}{c}{{4}} & \multicolumn{4}{c}{{5}} &  &  &  \\ 
\cmidrule(lr){4-4} \cmidrule(lr){5-6} \cmidrule(lr){7-9} \cmidrule(lr){10-13}
Group / Exposure &  &  & 2 & 2 & 3 & 2 & 3 & 4 & 2 & 3 & 4 & 5 & 0 & 1 & 2 \\ 
\specialrule{1pt}{2pt}{2pt}
\multicolumn{16}{l}{{\bfseries DGP true causal values}} \\[2.5pt] 
\specialrule{1pt}{2pt}{2pt}
True value &   &   & 2.00 & 3.50 & 3.00 & 5.00 & 4.50 & 4.00 & 6.50 & 6.00 & 5.50 & 5.00 & 3.65 & 4.62 & 5.57 \\ 
\specialrule{1pt}{2pt}{2pt}
\multicolumn{16}{l}{{\bfseries Observed data EIF}} \\[2.5pt] 
\specialrule{1pt}{2pt}{2pt}
\rowcolor[HTML]{F2F2F2}
\multicolumn{16}{l}{{\bfseries Statistic \hspace{1.2cm} n \hspace{0.55cm} N}} \\ 
Bias & 1000 & 2000 & -0.02 & 0.00 & -0.02 & 0.03 & -0.01 & -0.01 & 0.02 & 0.01 & 0.02 & 0.00 & -0.01 & 0.00 & 0.02 \\
\bottomrule
\end{tabular*}
\end{table}

%% file: table_DGP4_t_less_g_minus_delta.tex
\begin{table}[H]
\fontsize{5.0pt}{6.0pt}\selectfont
\begin{tabular*}{\linewidth}{@{\extracolsep{\fill}}lcccccccccccccc}
\toprule
 &  &  & \multicolumn{6}{c}{{Parallel trends on not-yet-treated}} & \multicolumn{6}{c}{{Parallel trends on never-treated}} \\ 
\cmidrule(lr){4-9} \cmidrule(lr){10-15}
Time &  &  & \multicolumn{3}{c}{{2}} & \multicolumn{2}{c}{{3}} & \multicolumn{1}{c}{{4}} & \multicolumn{3}{c}{{2}} & \multicolumn{2}{c}{{3}} & \multicolumn{1}{c}{{4}} \\ 
\cmidrule(lr){4-6} \cmidrule(lr){7-8} \cmidrule(lr){9-9} \cmidrule(lr){10-12} \cmidrule(lr){13-14} \cmidrule(lr){15-15}
Group / Exposure &  &  & 3 & 4 & 5 & 4 & 5 & 5 & 3 & 4 & 5 & 4 & 5 & 5 \\ 
\specialrule{1pt}{2pt}{2pt}
\multicolumn{15}{l}{{\bfseries DGP true causal values}} \\[2.5pt] 
\specialrule{1pt}{2pt}{2pt}
True value &   &   & 0.00 & 0.00 & 0.00 & 0.00 & 0.00 & 0.00 & 0.00 & 0.00 & 0.00 & 0.00 & 0.00 & 0.00 \\ 
\specialrule{1pt}{2pt}{2pt}
\multicolumn{15}{l}{{\bfseries Observed data EIF}} \\[2.5pt] 
\specialrule{1pt}{2pt}{2pt}
\rowcolor[HTML]{F2F2F2}
\multicolumn{15}{l}{{\bfseries Statistic \hspace{1.2cm} n \hspace{0.55cm} N}} \\ 
Bias & 1000 & 2000 & 0.00 & 0.00 & 0.00 & 0.00 & 0.00 & 0.00 & 0.00 & 0.01 & 0.00 & 0.00 & 0.00 & 0.00 \\
\bottomrule
\end{tabular*}
\end{table}

%% file: table_DGP4_calendar.tex
\begin{table}[H]
\fontsize{5.0pt}{6.0pt}\selectfont
\begin{tabular*}{\linewidth}{@{\extracolsep{\fill}}lccccccccccc}
\toprule
 &  &  & \multicolumn{3}{c}{{Calendar time scale}} & \multicolumn{3}{c}{{Full data EIF}} & \multicolumn{3}{c}{{Obs. data EIF}} \\ 
\cmidrule(lr){4-6} \cmidrule(lr){7-9} \cmidrule(lr){10-12}
Exposure &  &  & 0 & 1 & 2 & 0 & 1 & 2 & 0 & 1 & 2 \\ 
\specialrule{1pt}{2pt}{2pt}
\multicolumn{12}{l}{{\bfseries DGP true causal values}} \\[2.5pt] 
\specialrule{1pt}{2pt}{2pt}
True value &   &   & 3.65 & 4.62 & 5.57 & 3.65 & 4.62 & 5.57 & 3.65 & 4.62 & 5.57 \\ 
\specialrule{1pt}{2pt}{2pt}
\multicolumn{12}{l}{{\bfseries Parallel trends based on never-treated}} \\[2.5pt] 
\specialrule{1pt}{2pt}{2pt}
\rowcolor[HTML]{F2F2F2}
\multicolumn{12}{l}{{\bfseries Statistic \hspace{1.2cm} n \hspace{0.55cm} N}} \\ 
Bias & 1e+05 & 2000 & -0.51 & -0.35 & -0.17 & 0.00 & 0.00 & 0.00 & 0.00 & 0.01 & 0.02 \\ 
Absolute bias & 1e+05 & 2000 & 0.51 & 0.35 & 0.18 & 0.01 & 0.02 & 0.02 & 0.02 & 0.02 & 0.03 \\
\bottomrule
\end{tabular*}
\end{table}